# Single-Molecule Optical Spin Detection at Room Temperature

Julia Zolg[1,2,3], Philipp Neumann[3]*, Tobias A. Schaub[2,3]*, Jens Fuhrmann[4], Lev Kazak[4], Tim R. Eichhorn[3], Paul Mentzel[3], Fedor Jelezko[2,4], Alexander J.C. Kuehne[1,2]*, Ilai Schwartz[3]

**Affiliations:**

[1] Institute of Macromolecular and Organic Chemistry (OC III), Ulm University, 89081 Ulm, Germany.

[2] Center for Integrated Quantum Science and Technology, 89081 Ulm, Germany.

[3] NVision Quantum Technologies, 89081 Ulm, Germany.

[4] Institute for Quantum Optics (IQO), Ulm University, 89081 Ulm, Germany.

*Corresponding authors. Email: philipp.neumann@nvision-quantum.com, tobias.schaub@nvision-quantum.com, alexander.kuehne@uni-ulm.de

**Abstract:** Molecular qubits offer a tunable platform for quantum technologies but remain limited by instability and poor optical spin control under ambient conditions. Here, we report a donor-functionalized, sterically protected carbene that overcomes these limitations. By embedding the reactive spin center within a rigid lattice, we achieve unprecedented room-temperature stability ($t_{1/2}$ = 191 days). The molecule exhibits a long living triplet ground state and bright charge-transfer emission with a photoluminescence quantum yield of 27%. We demonstrate coherent spin control via Rabi oscillations and optically detected magnetic resonance (ODMR) at room temperature with contrasts up to 25% alongside single-molecule control and readout. These results bridge the long-standing gap between synthetic molecular design and solid-state quantum technologies, delivering robust color-center performance at room temperature.

## Main

Molecular spin systems offer a chemically tunable platform to tailor quantum states for advanced sensing, communication, and information processing (*1–3*). Unlike solid-state defect centers, molecules can be synthesized with atomic precision, enabling systematic control over their electronic, optical, and spin-properties through guided molecular design and synthetic chemistry. This flexibility has stimulated intense interest in molecular spin systems as potential building blocks for future quantum technologies (*4*).

Despite these advantages, molecular systems have yet to achieve the level of stability, optical addressability, and spin coherence that underpins the success of solid-state color centers such as nitrogen-vacancy defects (NV) in diamond (*5–8*). An ideal, molecular platform would unite a robust open-shell electronic structure, strong electron-electron correlation, efficient optical initialization and readout of spin states, and long spin coherence times under ambient conditions (*9*). Such a combination remains elusive in molecules.

To date, several classes of molecular spin systems have been explored. Metal-organic complexes provide well-defined spin states through coordination chemistry (*10–12*), photoexcited triplet molecules enable optical spin polarization (*13–16*), and organic radicals permit direct microwave manipulation of ground-state spins (*17–23*). However, these approaches generally satisfy only subsets of the requirements needed for practical quantum technologies. In particular, the simultaneous realization of strong optical response, large spin state splitting, and ambient stability remains a major challenge.

Organic radicals illustrate this challenge well. Their unpaired electrons can be stabilized through steric protection, as demonstrated in *tris*(2,4,6-trichlorophenyl)methyl (TTM) radical derivatives, where *ortho*-halogenation shields the radical center and effectively suppresses chemical degradation under ambient conditions (*24*). Related diradical systems have enabled optically detected magnetic resonance (ODMR) through photoinitialization of the ground-state $|T_0\rangle$ sublevel. However, the weak exchange interactions between the radical electrons result in a small singlet-triplet energy gap ($\Delta E_{ST}$), leading to fast dynamics between the singlet and the triplet states, therefore limiting the degree of spin correlation (*17, 19*).

A fundamentally different situation arises when two strongly correlated unpaired electrons reside on the same carbon center (*25, 26*). In diarylcarbenes, $\Delta E_{ST}$ frequently exceeds 0.4 eV, and is accompanied by sizable zero-field splitting (ZFS) of order 10 GHz, enabling microwave addressability even in the absence of an external magnetic field (*27*). Moreover, spin-selective intersystem crossing (ISC) can generate pronounced ODMR contrast, as demonstrated for 2,2’-dinaphthylcarbene (*21*), and more recently, di([1,1’-biphenyl]-4-yl)carbene where contrasts approaching 95% at the single molecule level have been observed at cryogenic temperatures (*23*). These characteristics make triplet carbenes attractive candidates for molecular quantum technologies.

However, their practical application remains hindered by their intrinsic chemical reactivity. With only few exceptions, triplet carbenes are accessible only at cryogenic conditions (*28–31*). Although the strategy of steric protection via *ortho*-halogenation increases the stability of diarylcarbenes, such as bis(2,4,6-trichlorophenyl)carbene (BTC), the divalent carbene center remains less effectively screened than the trivalent carbon atom in TTM radicals (*32–35*). Moreover, the alternant electronic structure of these diarylcarbenes is expected to entail low photoluminescence quantum yields $\phi$, as inferred from observations on alternant hydrocarbons radicals (*36*). In TTM-based radicals, this limitation can be overcome through functionalization with electron-donating substituents, like carbazoles, which induce an emissive charge-transfer (CT) excited state and increase $\phi$ toward unity (*36–38*).

Strikingly, this powerful molecular design principle has not yet been experimentally realized for triplet carbenes. In this context notable is the theoretically proposed donor-functionalized carbene, bis(4-(*N*-carbazolyl)-2,6-dichlorophenyl)carbene (BTC-$Cz_2$) (*39*), whose predicted linear molecular geometry places the unpaired electrons in orthogonal *p*-orbitals, rendering singlet-triplet ISC formally El-Sayed forbidden and thereby limiting optical spin initialization. By contrast, a bent conformation has been predicted to result in a change of the hybridization of the carbene atom from *sp* to $sp^n$ ($n > 1$), thus allowing ISC between the singlet and triplet states (*40*).

Here, we show coherent spin manipulation, ground-state and excited-state ODMR contrasts of up to 25% and single-molecule ODMR at room temperature in a donor-functionalized BTC-$Cz_2$ carbene. BTC-$Cz_2$ exhibits a large $\Delta E_{ST} = 0.73$ eV, ZFS of approximately 12 GHz, and bright charge-transfer emission with $\phi$ of 27%. To achieve this, we develop a synthetic route to the diazomethane precursor of BTC-$Cz_2$ and embed it within the crystal lattice of an inert and isosteric ketone host (*32, 41*). Photoactivation is performed *in-situ*, generating a bent carbene within a rigid molecular environment that simultaneously stabilizes and screens the reactive spin center enabling room temperature (RT) stability even under light irradiation. These results establish donor-functionalized triplet carbenes as a viable platform for molecular quantum technologies and provide a general strategy for integrating optical functionality, single molecule coherent spin control, and ambient stability within a single organic molecular system.

## Molecular Design, Optical Characterization, and Modeling

Guided by the aforementioned design principles, the donor-functionalized diazo precursor of BTC-Cz$_2$ ($N_2$-BTC-Cz$_2$ in Fig. 1A) is synthesized in eight steps from commercially available starting materials via a previously established carbamate route (*32*). The corresponding ketone serves as the crystalline host (Fig. 1B) and is conveniently prepared from the intermediate alcohol (see fig. S1). We note that the seemingly more direct route to the carbene using the condensation of the host ketone with hydrazine followed by the oxidation to the diazomethane failed, which we ascribed to the substantial steric hindrance imposed by the *ortho*-chloro substituents surrounding the carbonyl carbon. As diazo compounds are often thermally unstable and explosive (*42*), we investigate the thermal stability of $N_2$-BTC-Cz$_2$ and find no decomposition up to a temperature of 110 °C ($\Delta H_D = 123$ kJ mol$^{-1}$, fig. S2).

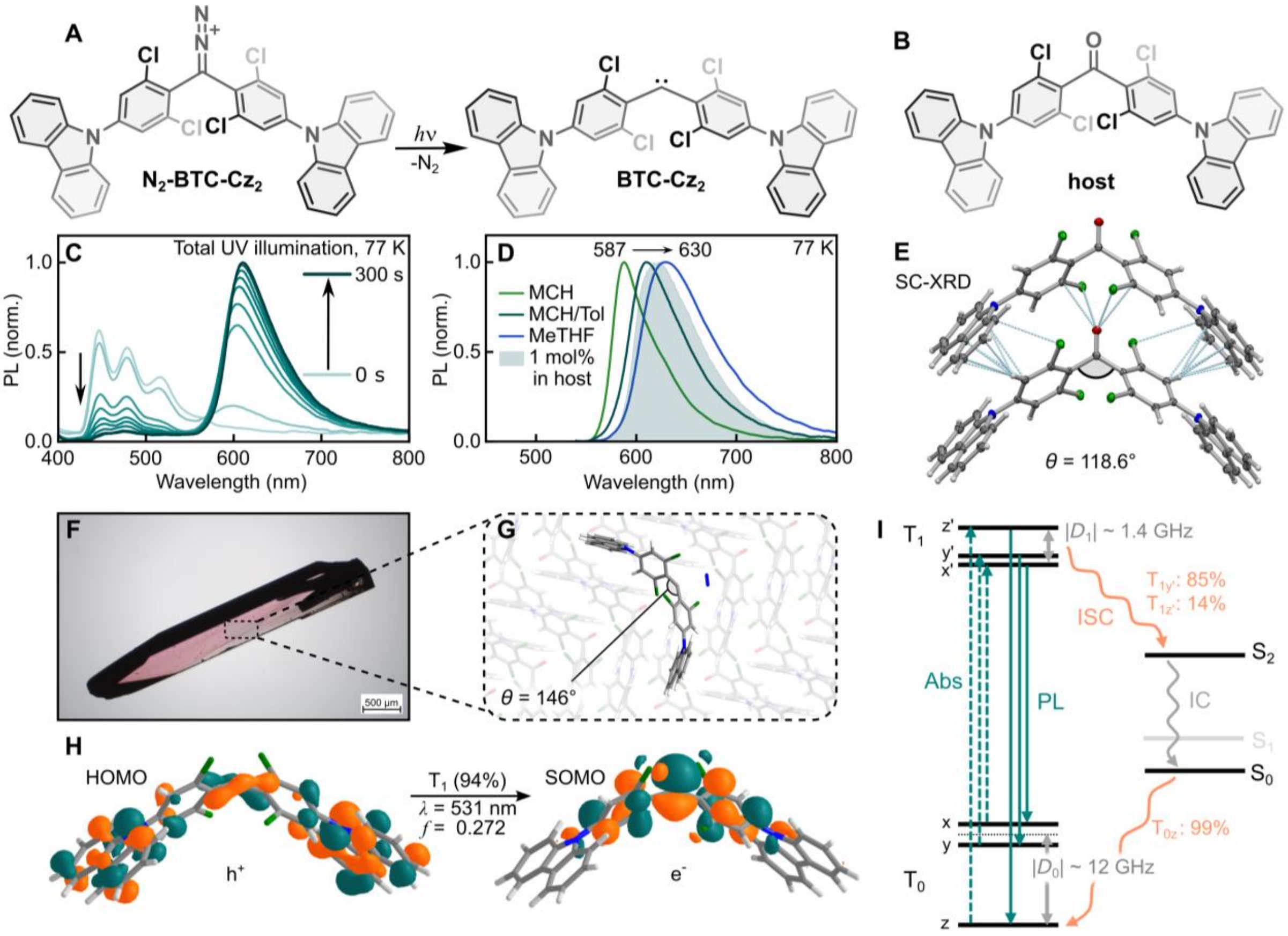

**Fig. 1| Molecular design, crystal structure, and optical characterization.** (**A**) Scheme showing the photoactivation of the diazo precursor ($N_2$-BTC-Cz$_2$) to generate the carbene (BTC-Cz$_2$). (**B**) Molecular structure of the isosteric ketone, used as a crystal host. (**C**) Photoactivation process of BTC-Cz$_2$ in vitrified methylcyclohexane (MCH)/toluene (1:1) solution at 77 K. Emission spectra ($\lambda_{ex}$ = 370 nm) recorded following photoactivation with a UV lamp ($\lambda_{act}$ = 395 nm; 150 mW cm$^{-2}$) during cumulative irradiation times of 0, 1, 6, 16, 31, 51, 90, 180, and 300 s. (**D**) Emission spectra ($\lambda_{ex}$ = 530 nm, $T$ = 77 K) of BTC-Cz$_2$ in vitrified solvents of increasing polarity (MCH, MCH/Tol, MeTHF) and doped into the ketone host at

1 mol%. **(E)** Single-crystal structure of the pure ketone compound determined by X-ray diffraction. (**F**) Micrograph of the 1 mol% doped crystal after photoactivation. (**G**) Predicted geometry of BTC-$Cz_2$ embedded in the ketone host obtained by a multiscale ONIOM geometry optimization. (**H**) Natural transition orbitals of the first triplet transition of BTC-$Cz_2$ (iso value 0.03). (**I**) Jablonski diagram of BTC-$Cz_2$ showing qualitative energy levels of singlet and triplet states and their transitions based on experimental and computational data, illustrating the ODMR mechanism. Numbers denote the ISC selectivity.

The photochemical activation process of $N_2$-BTC-$Cz_2$ to the BTC-$Cz_2$ carbene is monitored by irradiating a frozen solution of $N_2$-BTC-$Cz_2$ in a (1:1) mixture of methylcyclohexane (MCH) and toluene (Tol) at 77 K with UV light. Upon stepwise activation, we observe an increase of the photoluminescence of BTC-$Cz_2$ (photoluminescence maximum: $\lambda_{PL} = 609$ nm) at the expense of the $N_2$-BTC-$Cz_2$ related emission bands ($\lambda_{PL} = 447$ nm), which saturates at an activation dose of ca. 45 kJ $mm^{-2}$ (Fig. 1C). To further elucidate the excited-state characteristics, the absorption and photoluminescence spectra are recorded in frozen solvents of varying polarity at 77 K. Similar to TTM-Cz derivatives (*36*), we observe a pronounced bathochromic shift with increasing solvent polarity. We ascribe this positive fluorosolvatochromism to a charge-transfer (CT) excited-state and a vitrified solvent cage that organizes around the ground-state dipole prior to freezing. As in the liquid phase, albeit to a lesser extent, polar solvents stabilize the excited state more effectively than non-polar ones (Fig. 1D; for TTM-Cz reference measurements, see fig. S4). Remarkably, BTC-$Cz_2$ exhibits high $\phi$ of 27% in frozen MCH/toluene, which is among the highest reported values for luminescent triplet carbenes (*43*).

To tame the intrinsic reactivity of the carbene and provide a static, well-defined environment, the $N_2$-BTC-$Cz_2$ precursor is doped into an isosteric ketone host, where it 1:1 replaces individual host molecules. Single-crystal X-ray diffraction (SC-XRD) reveals that this host crystallizes in the monoclinic space group $I2/a$, with a central carbonyl bond angle of $\theta = 118.6°$. The resulting crystal lattice is tightly packed, stabilized by short-contact interactions between the carbonyl oxygen and surrounding chlorine atoms, alongside C–H···π interactions between the carbazole moiety and an adjacent C–H donor (Fig. 1E, fig. S8).

We modeled the *in-situ* geometry of BTC-$Cz_2$ using multiscale geometry optimizations to understand how this rigid host environment accommodates and protects the resulting carbene after photoactivation. Employing a 1345-atom cluster derived from the host's SC-XRD structure, the high-level region containing BTC-$Cz_2$ was treated with DFT, while the surrounding host environment was described using the semiempirical GFN2-xTB method. The optimized molecular geometry reveals a bent carbene angle of $\theta = 146°$ at the central carbon atom. Crucially, by conforming to the crystal packing of the host, the reactive carbene center is effectively sterically protected by the chlorine atoms of both the BTC-$Cz_2$ molecule and its nearest ketone neighbor, while the photocleaved nitrogen molecule is likely to remain trapped within the lattice (Fig. 1G and fig. S11).

The above indicated formation of a CT excited state in BTC-$Cz_2$ is further supported by time-dependent DFT (TD-DFT) calculations of the natural transition orbitals (NTOs). These calculations reveal that the $T_0 \rightarrow T_1$ excitation is dominated (94%) by a HOMO-to-SOMO (highest occupied molecular orbital to singly occupied molecular orbital) contribution. The hole orbital ($h^+$) is distributed across the conjugated molecular framework, including the carbazole (Cz) donor units, whereas the electron orbital ($e^-$) resides on the diphenyl carbene acceptor and exhibits distinct σ-character at the carbene center (Fig. 1H). To investigate the spin-selective intersystem crossing pathways, we perform multiconfigurational calculations within the complete active space self-consistent field (CASSCF) framework. These calculations predict efficient ISC from the photoexcited triplet state $T_{1y'}$ and $T_{1z'}$ into the singlet manifold with a spin selectivity of 85% and 14%, respectively, followed by ground-state ISC from $S_1$ to the $T_{0z}$ sublevel with a spin selectivity of 99% (fig. S15).

At 77 K $BTC\text{-}Cz_2$ doped crystals (1 mol% in the ketone host) exhibit a photoluminescence spectrum with a maximum at $\lambda_{PL} = 622$ nm (FWHM = 1911 $cm^{-1}$) after photoactivation at $\lambda_{act} = 395$ nm (Fig. 1D). Neither the $N_2\text{-}BTC\text{-}Cz_2$ precursor nor the ketone host exhibit absorption above 520 nm (fig. S3), ensuring selective photoexcitation of $BTC\text{-}Cz_2$ at $\lambda_{ex} \geq 520$ nm. We elucidate the underlying excited-state dynamics and measure the fluorescence lifetime using time-correlated single photon counting (TCSPC) at $\lambda_{ex} = 520$ nm and 77 K (fig. S7). The photoluminescence decay of the $BTC\text{-}Cz_2$ doped crystals is well described by a triexponential model with lifetimes $\tau_1 = 2.4$ ns, $\tau_2 = 8.3$ ns, and $\tau_3 = 23.4$ ns. The dominant components ($A_1 = 0.52$, $A_2 = 0.48$) account for nearly the entire decay, whereas the amplitude associated with $\tau_3$ is of order $10^{-3}$, indicating negligible contribution of this longer-lived process. This multi-exponential decay is consistent with emission from an excited triplet state wherein different spin sublevels exhibit distinct decay rates. Notably, the observed lifetimes are comparable to those reported for NV centers (8–23 ns), where the different decay components have been assigned to distinct triplet sublevels (*39*, *40*).

From the optical spectroscopy data together with computational predictions, we can assemble the Jablonski energy level diagram and propose an ODMR mechanism for $BTC\text{-}Cz_2$ (Fig. 1I). Spin-conserving excitation from the triplet ground state ($T_0$) promotes the system to the triplet excited state ($T_1$). Whereas the $T_{1x'}$ sublevel relaxes radiatively to the $T_{0x}$ ground-state sublevel, the $T_{1y'}$ and $T_{1z'}$ sublevels predominantly undergo non-radiative spin-selective ISC into the singlet manifold. Following internal conversion (IC) within the singlet manifold, a second highly selective ISC pathway allows returning to the thus initialized $T_{0z}$ sublevel. Quantum chemical calculations predict a $\Delta E_{ST} = 0.73$ eV, rendering the lowest singlet state thermally inaccessible and the final ISC effectively irreversible (see ‘Computational Chemistry’ in the Supplementary Materials). This initialization of the spin population in the $T_{0z}$ sublevel provides the requisite conditions for high ODMR contrast. Notably, this optical driving cycle closely resembles the spin-initialization mechanism in NV color centers in diamond.

## Electron Paramagnetic Resonance Spectroscopy

Large ZFS ensures well-separated spin sublevels, even in the absence of an external magnetic field providing discrete energy gaps for resonant microwave manipulation. To quantify the ZFS parameters and characterize the spin properties of $BTC\text{-}Cz_2$, we perform electron paramagnetic resonance (EPR) spectroscopy.

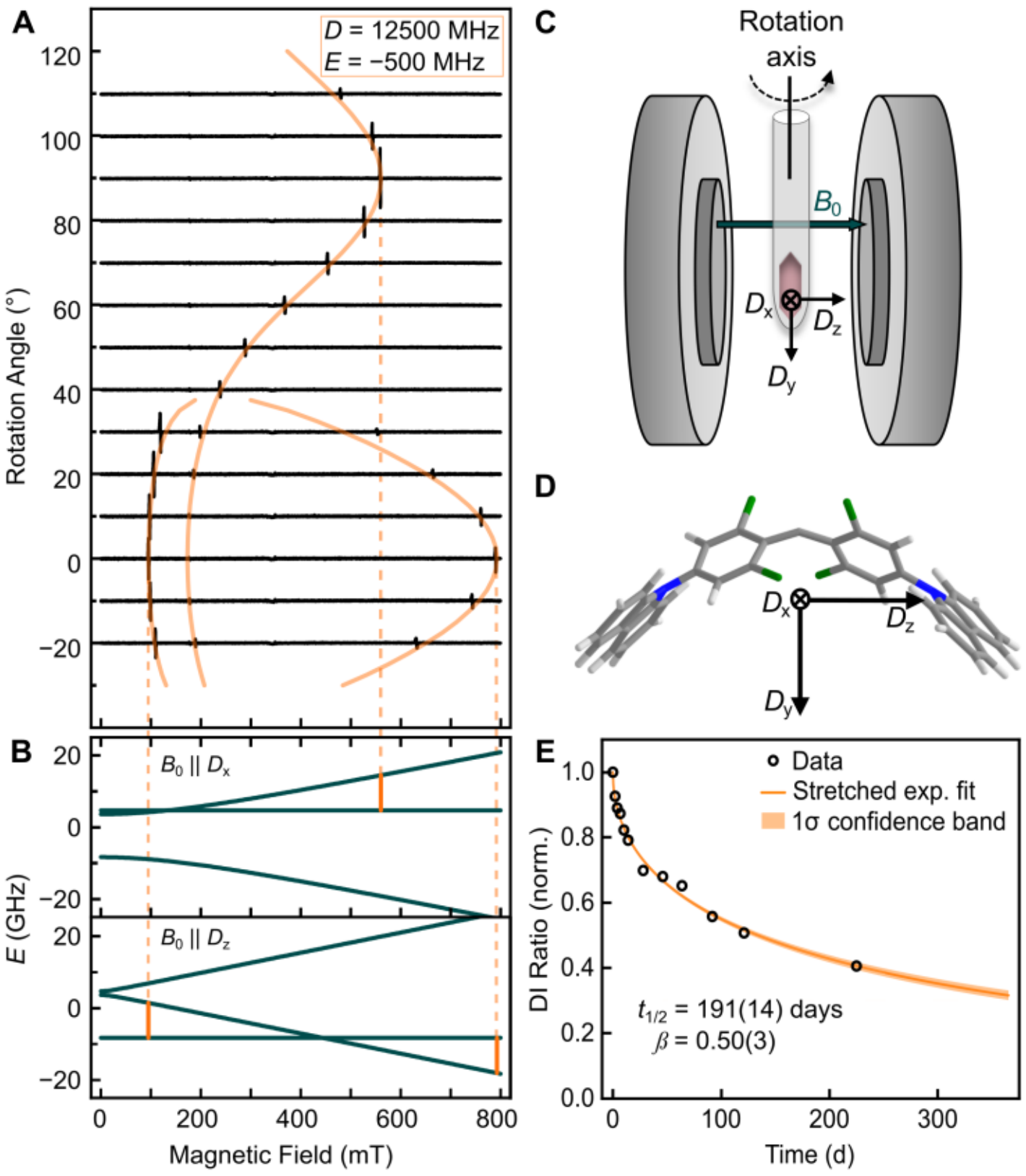

**Fig. 2| EPR spectroscopy and thermal stability.** (**A**) Angular-dependent X-band CW-EPR spectrum of an annealed single-crystal of 1 mol% BTC-$Cz_2$ doped into the ketone host, rotated about its $D_y$ axis, showing pronounced ZFS anisotropy. The orange line plots show the simulation of the resonance transitions with $(D, E) = (12500, -500)$ MHz. (**B**) Simulation of the triplet transitions in an external magnetic field $B_0$ parallel to $D_x$ and $D_z$. All simulations were performed using EasySpin (*44*). (**C**) Sketch of the EPR setup used for recording the angular-dependent spectrum. (**D**) Orientation of the ZFS tensor axes in BTC-$Cz_2$ obtained from CASSCF/NEVPT2 calculations. (**E**) Evolution and projection of the double integral (*DI*) ratio between the signal of BTC-$Cz_2$ of the transition at ~ 556 mT and a P1 center in diamond with recorded data over a period of 225 days.

We record angular-dependent CW-EPR spectra at 25 K by rotating a doped single-crystal (1 mol% of BTC-$Cz_2$) about its $D_y$ axis within the external magnetic field $B_0$ following photoactivation and annealing of the crystal at 140 K. The resulting EPR spectra display pronounced ZFS anisotropy of the triplet ground state and can be accurately simulated using $(D, E)^{\text{annealed}}$ values of $(12500, -500)$ MHz (Fig. 2A and 2B). The large rhombic ZFS parameter $E$ is consistent with our CASSCF/NEVPT2 predictions for the bent conformation of BTC-$Cz_2$ within the crystalline host ($(D, E)^{\text{theo}} = (16520, -526)$ MHz). By combining the ZFS tensor axes extracted from these calculations with the spectral simulations, we can determine the molecule's orientation within the crystal (Figs. 2C and 2D).

Pulsed EPR measurements are performed on the resonance transition at ~549 mT to characterize the spin dynamics of the triplet state. Stretched exponential fits of inversion-recovery data yielded a spin-lattice relaxation time of $T_1$ ~0.1 ms at 50 K, which increases to $T_1$ ~31 ms at 5 K. Additionally, a phase memory time $T_2$ ~2 µs was determined at 25 K from Hahn-echo decay measurements (fig. S22). Because the spin $T_1$ time significantly exceeds the fluorescence lifetimes ($\tau_{1–3}$ = 2–23 ns), the system fulfills the criteria for efficient optical pumping and spin initialization, enabling rapid, spin-selective polarization cycles prior to dephasing.

Temperature-dependent EPR monitoring demonstrates that the triplet signature remains remarkably robust up to room temperature. This stands in stark contrast to the rapid decomposition observed upon warming frozen solution samples, substantiating that the rigid host lattice provides a protective environment that suppresses the intrinsic reactivity of the carbene. Under ambient conditions and in the absence of light, long-term EPR monitoring revealed a room temperature degradation half-life of $t_{1/2}$ = 191(14) days, highlighting the exceptional stability of $\text{BTC-Cz}_2$ within the host lattice (Fig. 2E and fig. S20).

## Optically Detected Magnetic Resonance

This exceptional kinetic stability allows optical characterization of the $\text{BTC-Cz}_2$ doped crystals at room temperature. Under ambient conditions, the emission wavelength is slightly blue-shifted to $\lambda_{\text{PL}}$ = 613 nm (FWHM = 1871 $\text{cm}^{-1}$), while the $\phi$ = 27% is retained, indicating subtle thermally induced geometry relaxation of the emitter within the crystal upon warming (fig. S5). Moreover, the photoluminescence lifetimes and amplitudes remain of the same order of magnitude compared to those at cryogenic temperatures (298 K: $\tau_1$ = 2.7 ns and $\tau_2$ = 7.8 ns and $\tau_3$ = 23.4 ns).

To evaluate the ODMR properties of $\text{BTC-Cz}_2$ in the crystalline host environment, we prepare single crystals containing the $\text{N}_2\text{-BTC-Cz}_2$ precursor at 0.5 mol% doping concentration. Individual crystals are mounted on a printed circuit board (PCB) with a microwave transmission wire to enable simultaneous optical excitation and coherent spin manipulation. The carbenes are produced by locally focusing a laser (2–200 µW) on the crystal for the activation ($\lambda_{\text{act}}$ = 520 nm) using a confocal microscopy setup (Figs. 3A and 3B). The photoactivation process is selective, with only the irradiated area showing bright photoluminescence (Fig. 3C). We continuously irradiate the crystal at different laser powers and find different kinetics for the activation and photodegradation. While the activation process is a single-photon process, the photodegradation appears to follow a two-photon process, as indicated by the power law fits and the respective exponential values ($p_{\text{act}}$ = 1.3 versus $p_{\text{deg}}$ = 1.7, fig. S23). This underscores the high stability of the carbene (degradation after ~1 h at 2 µW vs. ~1 s at 200 µW of laser illumination), which can be further improved in excitation regimes of lower light intensities.

Under off-resonant laser excitation at $\lambda_{\text{ex}}$ = 520 nm with ~40 µW, ground-state ODMR is observed for the XY microwave transition at $\nu$ = 0.949 GHz with a negative ODMR contrast $\mathscr{C}$ of 3%. The remaining transitions are addressed at $\nu$ = 11.664 GHz and 12.611 GHz for the ZY and ZX transitions, respectively, in agreement with the experimentally determined ZFS parameters $|D|$ and $|E|$. Interestingly, excitation of the ZX transition yields a negative ODMR contrast only under a three-pulse microwave sequence (see ‘Optically Detected Magnetic Resonance Measurements’ in the Supplementary Materials). This behavior indicates distinct spin-dependent optical cycling pathways and population dynamics among the triplet sublevels, consistent with the hierarchy of intersystem crossing selectivities determined by CASSCF (cf. Fig. 1I). Coherent spin control is demonstrated through Rabi oscillations (inset of Fig. 3D), while Ramsey and Hahn-echo measurements yield room-temperature dephasing times $T_2^* = 67(15)$ ns and $T_2 = 1.07(4)$ µs (Fig. 3E). Spin-lattice relaxation measurements further reveal $T_1 = 2.22(8)$ µs. While the spin density might affect $T_2^*$ and $T_2$, EPR measurements suggest temperature as one limiting factor for $T_1$. The latter time scale sets a limit for temporal separation of consecutive optical spin initialization and detection events per molecule to achieve a reasonable ODMR contrast in the ground state and thus a lower limit on optical excitation rate, respectively laser power.

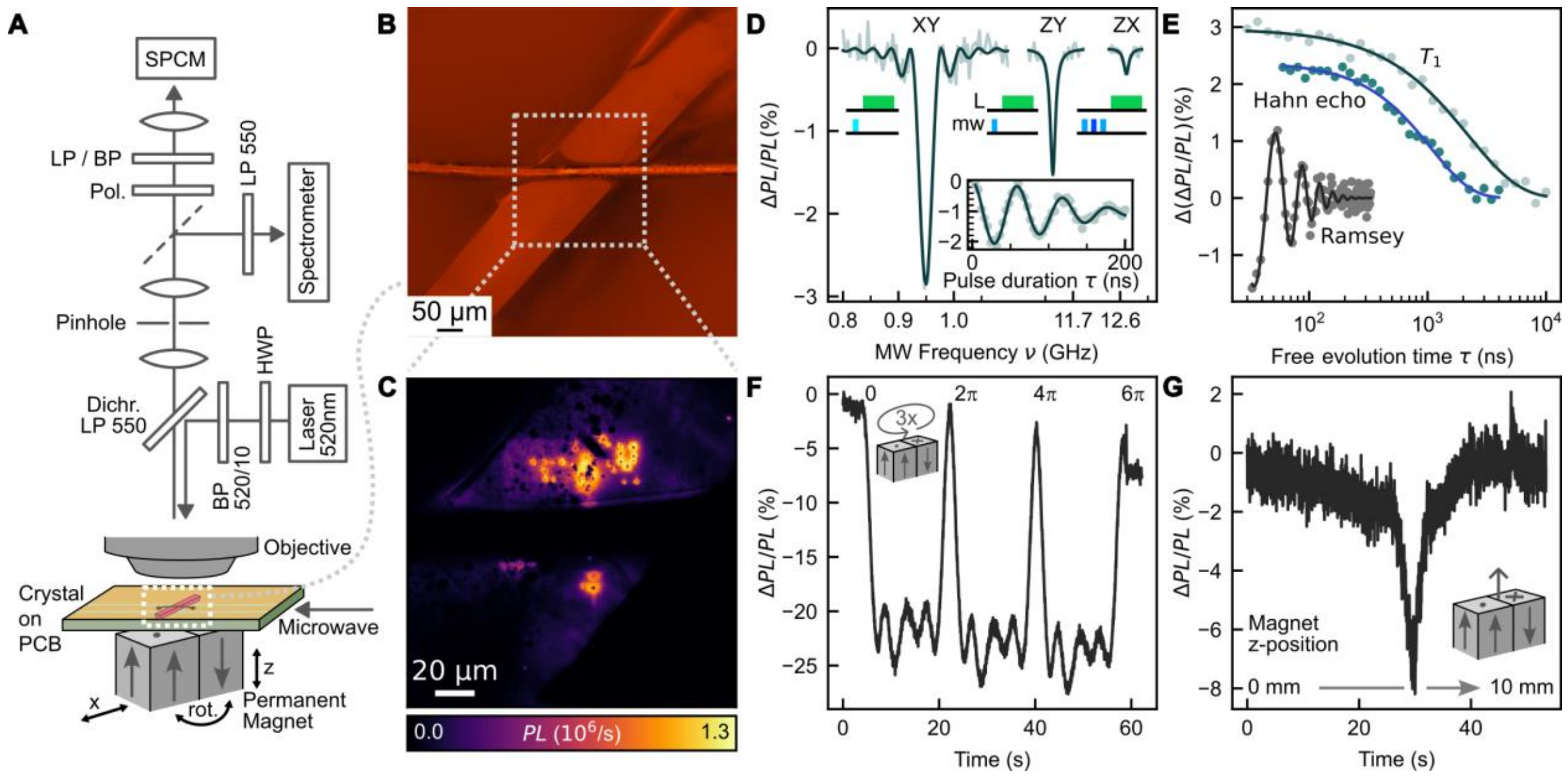

**Fig. 3| Spin response to magnetic fields and microwaves in the ground state.** (**A**) Sketch of the room temperature confocal microscopy setup capable of single spin ODMR. The microscope objective images a $N_2$-BTC-$Cz_2$-doped (0.5 mol%) crystal mounted on a printed circuit board (PCB) with a wire on top for microwave delivery. An adjustable permanent magnet underneath the PCB allows for spin level control. 520 nm laser light photoactivates and excites BTC-$Cz_2$ molecules. The emitted fluorescence is filtered spatially, spectrally, and by polarization and then detected by a single photon detector (see Methods). (**B** and **C**) Widefield- and laser-scanning-fluorescence-microscopy image of the crystal on the PCB with the wire across. Regions with photoactivated BTC-$Cz_2$ molecules show high fluorescence levels. Some of these bright areas feature central dark spots where activated carbenes have finally been photobleached. (**D**) Ground-state ODMR spectrum at zero magnetic field showing spin transitions XY, ZY and ZX (see Methods). The inset shows Rabi-oscillations on the XY spin transition. (**E**) Measurements of $T_1$, $T_2$ (Hahn-echo) and $T_2$* coherence times (see Methods). (**F** and **G)** show fluorescence time traces of a carbene ensemble while the permanent magnet (see panel **A**) is rotated (**F**) or translated (**G**) close to the crystal, thus changing field orientation at ~300 mT (**F**) or changing field strength from ~25 mT to ~160 mT with only small changes of direction (**G**). The fluorescence is affected by altering spin states in the triplet excited state of the carbene molecules. The dip in fluorescence in **G** is due to the avoided crossing of spin states Z’ and Y’.

Rotation of an external magnetic field beneath the sample induces pronounced modulations ($\mathscr{C} > 25\%$) in the photoluminescence intensity (Fig. 3F). Likewise, varying the sample-magnet distance produces a characteristic magnetoluminescence response (Fig. 3G). These observations suggest the involvement of spin-dependent processes in the excited state and motivated further investigation for excited-state ODMR.

Under continuous optical excitation, application of resonant microwave pulses produces a pronounced decrease in photoluminescence intensity. ODMR resonances are observed at $\nu = 0.33$ GHz, 1.21 GHz, and 1.53 GHz (Fig. 4A). The ODMR response follows the microwave pulses on nanosecond timescales, both during signal quenching and recovery, with negative ODMR contrasts reaching $\mathscr{C} = 17\%$ (Fig. 4C). Such a fast response enables measurement bandwidths up to ~100 MHz utilized here for fast sampling of the spin resonance at different microwave frequencies. The coherence time and bandwidth are ultimately limited by the involved excited-state lifetimes (2.7 ns, 7.8 ns), which also limit the linewidth of ODMR resonances and require microwave fields large enough for comparably fast spin transitions (see ‘Optically Detected Magnetic Resonance Measurements’ in the Supplementary Materials). The application of different magnetic field strengths along the z-axis of the ZFS-tensor shifts the ODMR resonances from the magnetically insensitive zero-field case into the linear response regime including an avoided crossing of levels Z’ and Y’ (Figs. 4B and 3G).

Remarkably, the excited-state ODMR signal $\Delta PL/PL$ is insensitive to excitation laser power in the observed range and thus resulted from only ~2 µW as compared to ~40 µW of laser power required for ground-state ODMR. Moreover, lowering the laser power does not affect the high measurement bandwidth, in stark contrast to ground-state ODMR measurements for example using NV center spins (*7, 45*). Eventually, the broad spectral range for efficient optical excitation of $BTC\text{-}Cz_2$ and the lack of a lower bound on illumination intensity for excited-state ODMR and related sensing applications allow for much less complex light sources than lasers.

At lower precursor doping concentration (~1 ppb), the same measurements can be performed on an individual $BTC\text{-}Cz_2$ emitter (Figs. 4D and 4E). Interestingly, not all emitters in Fig. 4D and 4E show ODMR signals. Fluorescence lifetime imaging (FLIM) allows identification of single $BTC\text{-}Cz_2$ emitters, but also reveals other, yet unidentified, single emitters that become observable at these low doping concentrations. These exhibit different excited-state lifetimes insensitive to the magnetic field (fig. S31). The sensitivity of the fluorescence lifetime to an applied magnetic field is a distinctive hallmark of molecules with a photoluminescent triplet excited state, enabling a straightforward discrimination between the $BTC\text{-}Cz_2$ and background emission – establishing fluorescence lifetime as a useful, contrast-based sensing modality that enables background subtraction. To further verify the molecular origin of the ODMR signal, we intentionally photobleach individual emitters to measure the residual background response (Figs. 4D–F). Following bleaching, the apparent spin resonance vanishes, confirming that the observed ODMR response originates from individual $BTC\text{-}Cz_2$ molecules.

Single-molecule ODMR spectra of $BTC\text{-}Cz_2$ exhibit contrasts of $\mathscr{C} = 5–7\%$, comparable to those observed in ensemble measurements (cf. Figs. 3D and 4F). This finding is particularly important because excited-state ODMR can be accessed at substantially lower optical excitation powers than ground-state ODMR. Combined with the exceptional stability of $BTC\text{-}Cz_2$ within the crystalline host and its predominantly two-photon degradation pathway, this provides a promising route toward robust single-molecule spin systems with around $10^8$ excited-state

ODMR cycles at 2 µW and count rates of ~2 kHz (i.e. up to an hour of continuous illumination before degradation, see fig S23).

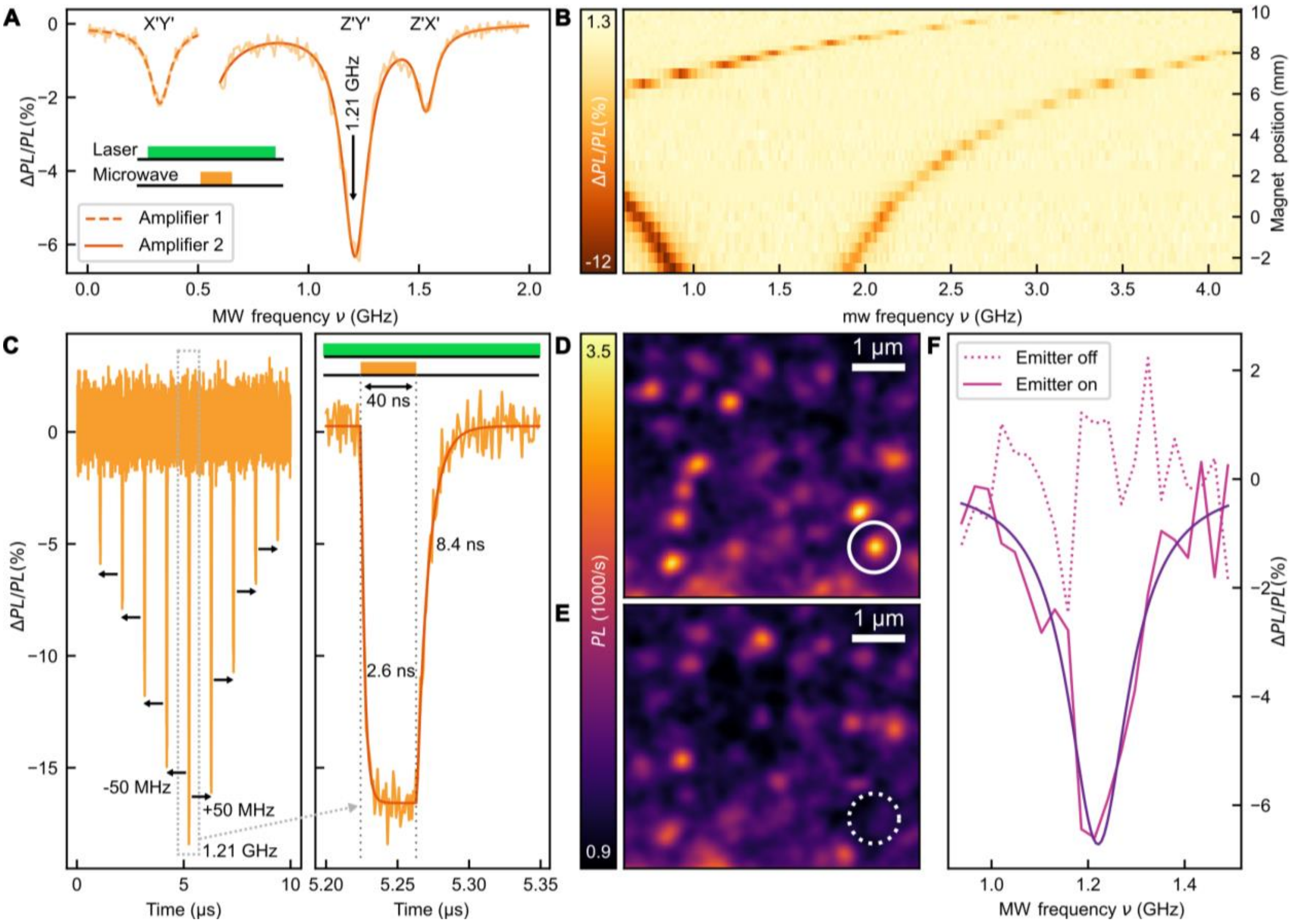

**Fig. 4| Excited-state spin response and single-molecule ODMR.** (**A**) Excited-state ODMR spectrum of a BTC-$Cz_2$-ensemble at zero magnetic field showing transitions X’Y’, Z’Y’ and Z’X’ (from low to high frequencies). Different amplifiers were required for different frequency regions. (**B**) Excited-state ODMR spectra for different magnet positions (−2 mm: ~17 mT, 10 mm: 160 mT) show evolution of excited-state spin transitions Z’Y’ (left) and Z’X’ (right). Around 4 mm (~49 mT) the former Z’Y’ resonance approaches zero frequency, the avoided crossing in Fig. 3G. (**C**) Time resolved ODMR response to train of 40-ns-long microwave pulses with growing frequency ($\nu = 1.01$ GHz + n·50 MHz) during laser illumination. The zoom-in shows the fast photoluminescence drop (2.6 ns) and recovery (8.4 ns) to a single microwave pulse at 1.21 GHz (see ‘Optically Detected Magnetic Resonance Measurements’ in the Supplementary Materials). (**D** and **E**) show confocal photoluminescence microscopy images of single BTC-$Cz_2$ emitters in a low-doped (1 ppb) ketone matrix under ~2 µW of 520 nm laser illumination. In **D** the emitter (solid circle) is “on”, in **E** the emitter was overexposed and therefore bleached (dotted circle, “off”). (**F**) Excited-state ODMR spectra of the Z’Y’ transition of the single emitter’s spin. The resonance vanished when the emitter bleached.

## Conclusions

The donor-functionalized carbene introduced in this study represents a critical leap forward in the development of molecular quantum technologies. By coupling steric protection with a rigid, isosteric crystalline host, we have tamed the notorious reactivity traditionally associated with strongly correlated triplet carbenes. Donor-induced charge-transfer emission ultimately enables bright photoluminescence, kinetic stability at room temperature, and coherent spin control at the single-molecule level. While recent advancements in organic radicals and purely cryogenic carbenes have rapidly pushed the boundaries of molecular qubits, ambient single-molecule operation has remained a persistent bottleneck. This work demonstrates a clear paradigm shift, proving that purely organic spin systems can finally rival the ambient performance and optical addressability of inorganic solid-state color centers, such as the nitrogen-vacancy center in diamond, while retaining the decisive advantage of atomic-level chemical programmability.

This breakthrough unlocks new frontiers for the deployment of scalable quantum technologies. Because these molecular qubits can be initialized, manipulated, and read out at the single-molecule level at room temperature, they provide a bottom-up architecture for sensors capable of nanoscale spatial resolution. Moving forward, key spin and optical properties can be systematically optimized through rational molecular design. Spin coherence can be enhanced by reducing dopant concentrations and employing deuteration to suppress nuclear spin-bath decoherence. Similarly, prolonging the room-temperature ground-state $T_1$ (~2.2 µs) can be targeted by increasing molecular and host-lattice rigidity to suppress spin–phonon coupling to low-frequency torsional modes. In parallel, optical readout brightness and emission wavelength can be predictively tuned by selecting tailored *N*-heterocyclic donors, alongside replacing *ortho*-chlorine atoms with other steric substituents to tune spin–orbit-mediated relaxation.

## Acknowledgements

This work was carried out within the framework of the Center for Integrated Quantum Science and Technology (IQST). J. Z. acknowledges IQST for a PhD program within the IQST GraduateSchool@QuantumBW supported by the Baden-Württemberg Ministry of Science, Research, and Arts.

The authors thank Yong Rui Poh (at NVision) for discussion on intersystem crossing and Philippe Tamarat and Brahim Lounis (at University of Bordeaux) for early discussions on carbene ensemble spectroscopy. Furthermore, the authors thank Dr. Markus Lamla for performing mass spectrometry (Ulm University).

## Funding

This work was supported by the Deutsche Forschungsgemeinschaft (DFG, German Research Foundation) – Project numbers 500226157 445470598, 445471097, 445471845, 585306471 (A.J.C.K.).

This project was also supported by the Ministry of Science, Research and the Arts Baden-Württemberg (MWK) through the funding scheme ‘BEGIN – Participation in major European research projects and initiatives’ (MolQuant).

The authors acknowledge further support by the state of Baden-Württemberg through bwHPC and the DFG through grant number INST 40/575-1 FUGG (JUSTUS 2 cluster).

This work was financed in part by the Baden-Württemberg Stiftung within the research program 'Quantum Science of Molecular Systems' (Grant Nos. QmS-1, QmS-3, QmS-5).

## Author contributions

Conceptualization: A.J.C.K., P.N., T.A.S.

Methodology: T.R.E., P.N., T.A.S.

Investigation: J.Z., J.F., L.K., T.R.E., P.M., P.N., T.A.S.

Visualization: J.Z., P.N.

Funding acquisition: F.J., A.J.C.K., I.S.

Project administration: P.N., T.A.S., A.J.C.K.

Writing – original draft: J.Z., P.N., T.A.S., A.J.C.K.

Writing – review & editing: J.Z., P.N., T.A.S., J.F., L.K., T.R.E., P.M., F.J., A.J.C.K.

## Competing interests

The authors declare the following competing financial interest(s): P.M., T.R.E., T.A.S., P.N. and I.S. are employees of NVision Quantum Technologies GmbH (NVision). F.J. and I.S. are shareholders of NVision. NVision is commercializing products in the field of quantum information technology. J.Z., T.A.S., A.J.C.K. and I.S. have filed a patent application on halogenated carbenes in crystalline matrices.

## Data, code, and materials availability

Crystallographic data for $N_2$-BTC-$Cz_2$ and the ketone host have been deposited at the CCDC under 2601705 and 2601813 and can be obtained from https://www.ccdc.cam.ac.uk/structures/. Computational results, including geometries are available at Zenodo at https://doi.org/10.5281/zenodo.24313722.

# Supplementary Materials for

## Single-Molecule Optical Spin Detection at Room Temperature

Julia Zolg[1,2,3], Philipp Neumann[3]*, Tobias A. Schaub[2,3]*, Jens Fuhrmann[4], Lev Kazak[4], Tim R. Eichhorn[3], Paul Mentzel[3], Fedor Jelezko[2,4], Alexander J.C. Kuehne[1,2]*, Ilai Schwartz[2]

**Affiliations:**
[1] Institute of Macromolecular and Organic Chemistry (OC III), Ulm University; 89081 Ulm, Germany.
[2] Center for Integrated Quantum Science and Technology, 89081 Ulm, Germany.
[3] NVision Quantum Technologies, 89081 Ulm, Germany.
[4] Institute for Quantum Optics (IQO), Ulm University, 89081 Ulm, Germany.

*Corresponding authors: philipp.neumann@nvision-quantum.com, tobias.schaub@nvision-quantum.com, alexander.kuehne@uni-ulm.de

**The PDF file includes:**

Materials and Methods
Supplementary Text
Figs. S1 to S55
Tables S1 to S10
References (*46–61*)

# Content

# Materials and Methods

## General Information

All chemicals were purchased from chemical suppliers without any further purification unless otherwise stated. All reactions were carried out under argon atmosphere, using flame-dried glassware. Thin-layer chromatography (TLC) was carried out on aluminum plates coated with silica gel 60, $F_{254}$ and on Aluminum oxide 60, neutral, $F_{254}$ TLC plates. For manual column chromatography silica 60 (40–64 μm) was used as the stationary phase. Flash-column chromatography was performed on a Büchi Pure C-810 Flash system, using FlashPure EcoFlex Silica cartridges. Recycling Preparative GPC was performed on a LaboAce LC-5060 Plus II system using an organic GPC column (JAIGEL-2.5HR Plus) together with a UV-detector (UV-VIS 4ch 800 LA). **$^{1}$H-NMR** and **$^{13}$C-NMR** spectra were recorded on a Bruker Avance NEO 400 and on a Bruker Avance NEO 600 using the solvent peak as internal standard. All chemical shifts ($\delta$) are given in ppm, coupling constants ($J$) are given in Hz and peaks are denoted as singlet (s), doublet (d), triplet (t), doublet of doublets (dd), doublet of doublet of doublets (ddd) doublet of triplets (dt), and multiplet (m). The samples were measured in $CDCl_3$, $CD_2Cl_2$ or $DMSO\text{-}d_6$. **High resolution mass MALDI spectra** were recorded on a Bruker SolariX Fourier transform ion cyclotron resonance (FTICR) mass spectrometer. DCTB (trans-2-[3-(4-*tert*-butylphenyl)-2-methyl-2-propenylidene]-malo- nonitrile) and dithranol (1,8-dihydroxy-9-anthrone) (only for compound **7**) were used as matrices. **FT-IR spectra** were recorded on pure powders using a Spectrum Two FT-IR spectrometer (PerkinElmer, USA) equipped with a GladiATR™ ATR accessory (Pike Technologies, USA). **UV-vis absorption** spectra for room temperature stable substances were recorded on a Perkin Elmer Lamda 365 spectrophotometer using methylcyclohexane (MCH)/toluene (1:1) solvent mixture in 1 cm quartz glass cuvettes at room temperature. The extinction coefficient $\varepsilon$ was determined by measuring the absorbance at different concentrations. The absolute **photoluminescence quantum yield** ($\phi$), **absorption** and **fluorescence spectra** were determined in triplicates at 77 K with a Hamamatsu Quantaurus-QY (C11347) equipped with a cryo module after excitation at 530 nm. The diazo precursor was dissolved in the respective solvent (optical density OD < 0.1) using quartz tube cuvettes, sparged with Argon for three minutes, and was rapidly frozen using liquid nitrogen. Afterwards, quantitative photoactivation was performed using a Tattu U1 UV lamp (395 nm, 150 mW $cm^{-2}$) within 3–5 minutes. The absorption spectra were reconstructed across 390–650 nm in 10 nm increments, determining the absorbance at each excitation wavelength. For determination of the $\phi$ of the doped crystals at room temperature, the crystals were placed into quartz cells suitable for powder samples. **Fluorescence spectroscopy** of doped crystals was performed using a home-built laser setup with an LP450-SF25 laser diode (Thorlabs 452 nm) and a QEPro spectrometer (OceanOptics) with a 475 nm long pass filter to remove the excitation light. **Fluorescence Lifetime measurements** were conducted using a home-built laser setup featuring a pulsed DLNsec laser (LABS electronics) with an excitation wavelength of either 452 nm or 520 nm. The emission was passed through a corresponding long-pass filter (475 nm or 550 nm, respectively) before detection by an SPCM-AQRH avalanche photodiode (Excelitas). Pulse triggering and precise photon time-tagging were managed via an OPX1000 unit (Quantum Machines). **Electron paramagnetic resonance (EPR) spectra** were recorded on a Bruker Elexsys II X-band spectrometer. Low-temperature measurements were conducted using a dielectric ring resonator (Bruker ER 4118X-MD5) equipped with a helium-flow cryostat (Oxford Instruments CF935). For room-temperature measurements, a Bruker ER 4122SHQE Super High Q cylindrical resonator was used. **Differential Scanning Calorimetry (DSC)** analysis was conducted using a DSC2 Star System from Mettler Toledo. After equilibration at 25 °C the sample was heated at 10 K $min^{-1}$ to a maximum temperature of 350 °C using nitrogen as a purge gas with a flow rate of 20 mL $min^{-1}$. For the **thermogravimetric analysis (TGA)** a Perkin Elmer TGA 8000 was used. The sample was weighed into a crucible and equilibrated at 25 °C. The sample as well as an empty reference crucible were heated with a heating rate of 10 K $min^{-1}$. **Microscopy images** were recorded on a Zeiss Axio Imager microscope that can be operated with polarized, transmitted light. The **fluorescence lifetime imaging (FLIM) measurements** were performed on the same optical microscopy setup used for the ODMR measurements as described above. For the measurements, the

continuous- wave laser excitation was exchanged by a pulsed 532 nm diode laser source from PicoQuant (LDH-D-FA-530L laser head with PDL 800-D driver). FLIM images were acquired using a laser repetition rate of 10 MHz with pulse widths of around 100 ps and 5 µW average laser power in front of the objective. Photon arrival times were measured using a TCSPC card from Becker & Hickl (SPC-QC-104) operated with the Becker & Hickl SPCM acquisition software. The pixel dwell time for the FLIM images was set to 50 ms.

# Synthesis and Characterization

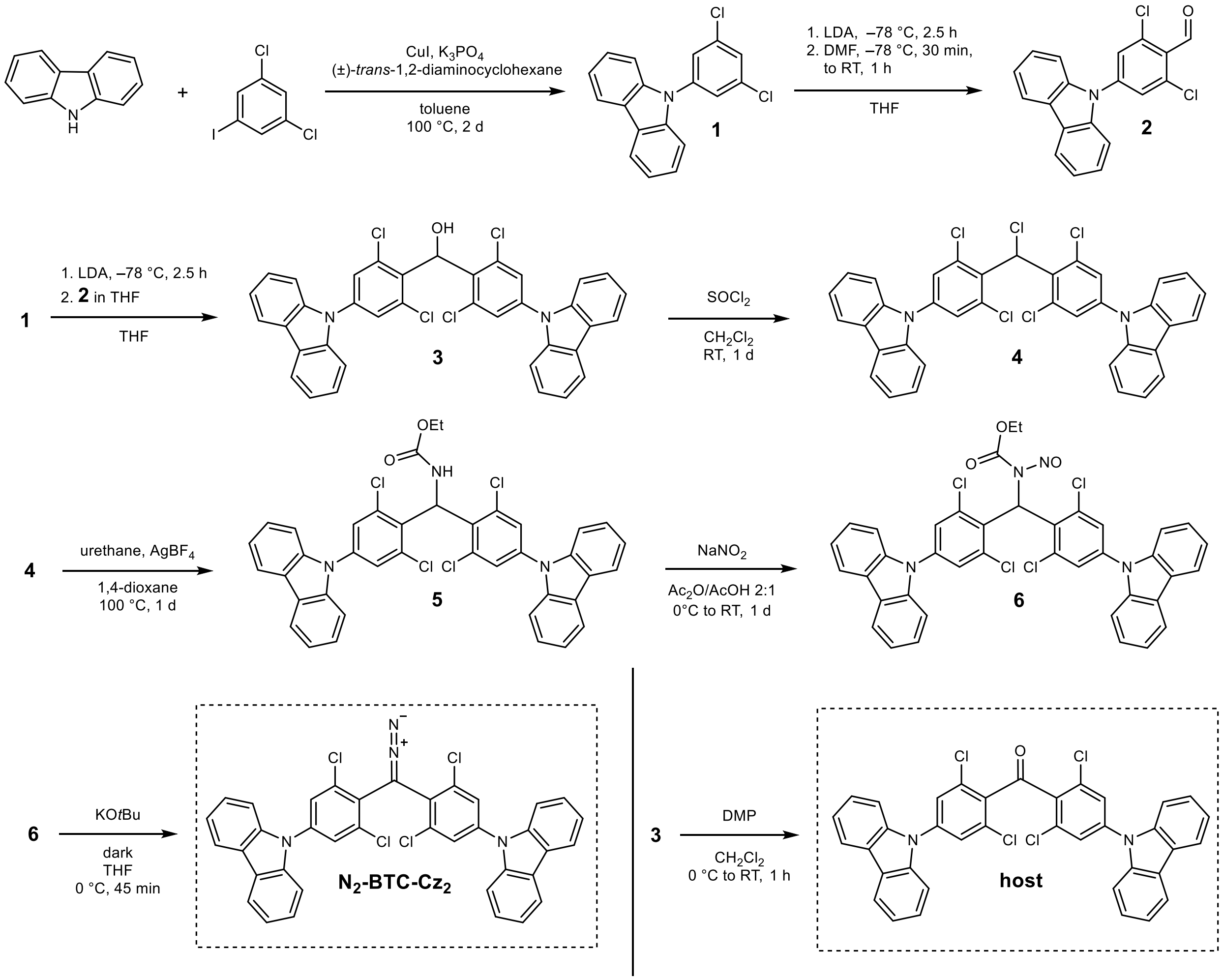

**Fig. S1.** Synthetic route to the host and carbene precursor $N_2$-BTC-$Cz_2$.

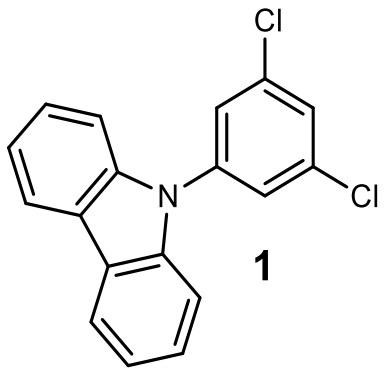

**1**

**3,5-dichlorophenyl-*N*-carbazole (1)**: To a mixture of 2.45 g carbazole (14.7 mmol, 1.0 equiv.), 4.00 g 1,3-dichloro-5-iodobenzene (14.7 mmol, 1.0 equiv.), 0.279 g CuI (1.46 mmol, 0.1 equiv.) and 6.22 g $K_3PO_4$ (29.3 mmol, 2.0 equiv.) in 100 mL of degassed toluene was added 0.352 mL (±)-*trans*-1,2-diaminocyclohexane (2.93 mmol, 0.2 equiv.). The mixture was stirred at 100 °C for two days. The mixture was cooled down to ambient temperature and filtered through a plug of silica. The solvent was removed under vacuum, and the crude product was purified by flash column chromatography ($SiO_2$, petroleum ether/$CH_2Cl_2$ 0%→40%) yielding target compound **1** as a colorless solid (3.32 g, 73%). $^1H$-NMR (600 MHz, $CD_2Cl_2$): $\delta$ 8.15 (dt, $J$ = 7.8, 1.0 Hz, 2H), 7.55 (d, $J$ = 1.9 Hz, 2H), 7.50 (t, $J$ = 1.9 Hz, 1H), 7.45 (dt, $J$ = 4.2, 1.0 Hz, 4H), 7.36 – 7.29 (m, 2H) ppm; $^{13}C$-NMR (151 MHz, $CD_2Cl_2$): δ 140.6, 140.2, 136.4, 127.9, 126.7, 125.9, 124.1, 121.1, 120.8, 110.0 ppm; HRMS (MALDI-FTICR) (m/z): calc. for $C_{18}H_{11}Cl_2N$ $[M]^+$: 311.02631; found: 311.02651.

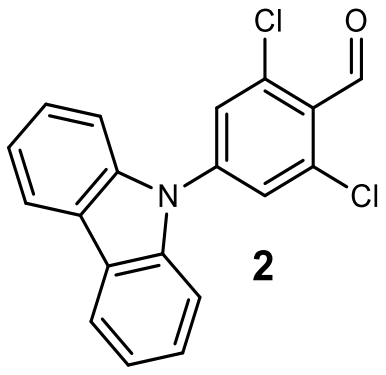

**2**

**4-(*N*-carbazolyl)-2,6-dichlorobenzaldehyde (2)**: A solution of 3.00 g of **1** (9.61 mmol, 1.0 equiv.) in anhydrous THF (40 mL) was cooled down to –78 °C and 4.95 mL of lithium diisopropylamide (LDA) (2 M in THF/heptane/ethylbenzene, 9.90 mmol, 1.03 equiv.) was added dropwise. The solution was stirred for 2.5 hours at –78 °C. To the resulting orange mixture was added 1.11 mL of DMF (14.4 mmol, 1.5 equiv.) dropwise. After the addition was completed, the mixture was stirred for 30 min at -78 °C and was then allowed to warm up to room temperature within 1 hour. The reaction was quenched by addition of saturated aqueous $NH_4Cl$ solution, and the aqueous phase was extracted twice with $CH_2Cl_2$. The organic phases were washed with brine, dried over $MgSO_4$ and the solvent was removed under reduced pressure. The crude product was purified by flash column chromatography ($SiO_2$, petroleum ether/$CH_2Cl_2$ 10%→50%) yielding target compound **2** as a pale yellow solid (2.10 g, 64%). $^1H$-NMR (600 MHz, $CD_2Cl_2$): δ 10.55 (s, 1H), 8.15 (dt, $J$ = 7.8, 1.0 Hz, 2H), 7.73 (s, 2H), 7.56 (dd, $J$ = 8.3, 1.0 Hz, 2H), 7.48 (ddd, $J$ = 8.2, 7.1, 1.2 Hz, 2H), 7.36 (ddd, $J$ = 7.9, 7.1, 1.0 Hz, 2H) ppm; $^{13}C$-NMR (151 MHz, $CD_2Cl_2$) δ 188.1, 142.9, 140.0, 138.7, 128.5, 127.5, 127.0, 124.6, 121.9, 121.0, 110.3, 110.14 ppm; HRMS (MALDI-FTICR) (m/z): calc. for $[M]^+$: 339.02122; found: 339.02145.

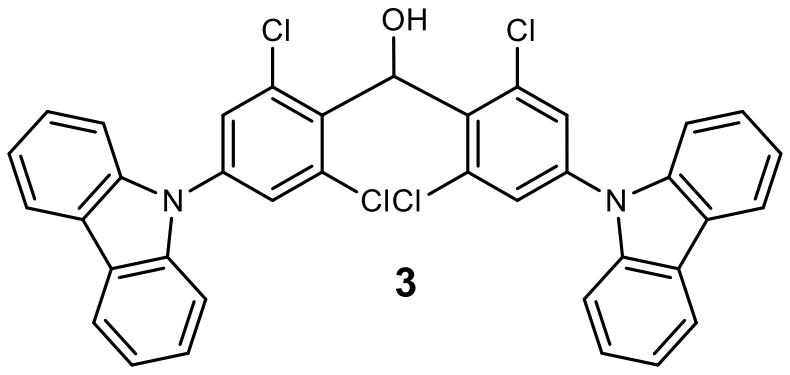

**3**

**Bis(4-(*N*-carbazolyl)-2,6-dichlorophenyl)methanol (3)**: A solution of 1.85 g of **1** (5.88 mmol, 1.0 equiv.) in dry THF (30 mL) was cooled down to –78 °C and 3.17 mL of lithium diisopropylamide (LDA) (2.0 M in THF/heptane/ethylbenzene, 6.35 mmol, 1.08 equiv.) was added dropwise. The solution was stirred for 2.5 hours at –78 °C. To the resulting orange mixture was added a solution of 2.00 g of **2** (5.88 mmol, 1.0 equiv.) dissolved in 7 mL of THF dropwise. After the addition was completed, the mixture was stirred for 10 min at –78 °C and was then allowed to warm up to room temperature within 1 hour. The reaction was quenched by addition of saturated aqueous $NH_4Cl$ solution, and the aqueous phase was extracted twice with $CH_2Cl_2$. The organic phases were washed with brine, dried over $MgSO_4$, and the solvent was removed under reduced pressure. The crude product was purified by flash column chromatography ($SiO_2$, petroleum ether/$CH_2Cl_2$ 40%→60%) yielding target compound **3** as a white solid (2.29 g, 60%). $^1H$-NMR (600 MHz, $CD_2Cl_2$): δ 8.15 (dt, $J$ = 7.7, 1.0 Hz, 4H), 7.67 (s, 4H), 7.51 (dt, $J$ = 8.2, 0.9 Hz, 4H), 7.47 (ddd, $J$ = 8.2, 7.0, 1.2 Hz, 4H), 7.34 (ddd, $J$ = 8.0, 7.0, 1.1 Hz, 4H), 7.03 (d, $J$ = 10.4 Hz, 1H), 3.60 (d, $J$ = 10.4 Hz, 1H) ppm; $^{13}C$-NMR (151 MHz, $CD_2Cl_2$): δ 140.5, 138.8, 136.8, 135.0, 128.1, 126.7, 124.1, 121.20 120.8, 110.0, 73.6 ppm; HRMS (MALDI-FTICR) (m/z): calc. for $[M]^+$: 652.04571; found: 652.04486.

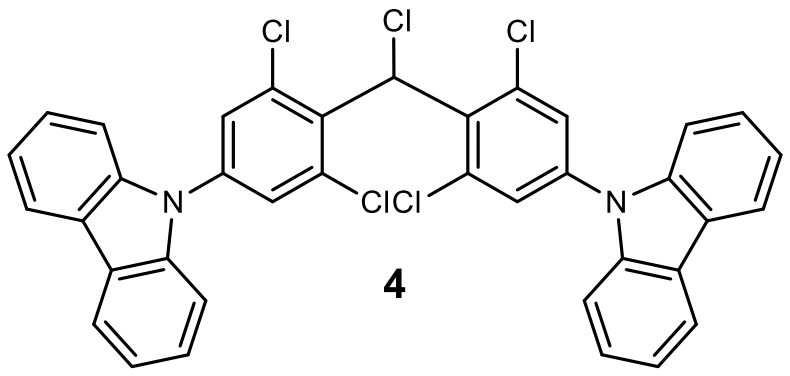

**4**

**Bis(4-(*N*-carbazolyl)-2,6-dichlorophenyl)chloromethane (4)**: To a cooled (0 °C) solution of **3** (0.75 g, 1.15 mmol, 1.0 equiv.) in anhydrous $CH_2Cl_2$ (8 mL), 0.42 mL of $SOCl_2$ (5.75 mmol, 5.0 equiv.) is added. The mixture was stirred overnight at room temperature. After completion, the reaction is slowly quenched by the dropwise addition of water. Then, $CH_2Cl_2$ was added and the mixture was neutralized by the addition of saturated sodium bicarbonate solution. After extraction with $CH_2Cl_2$, the organic phase was washed with brine and dried over $MgSO_4$. The solvent was removed under reduced pressure and the crude product was purified by flash column chromatography ($SiO_2$, petroleum ether/$CH_2Cl_2$ 40%→60%) yielding target compound **4** as a white solid (0.55 g, 71%). $^1H$-NMR (600 MHz, $CD_2Cl_2$): δ 8.15 (dt, $J$ = 7.8, 1.0 Hz, 4H), 7.71 (s, 4H), 7.53 (dd, $J$ = 8.4, 1.0 Hz, 4H), 7.47 (ddd, $J$ = 8.2, 7.1, 1.2 Hz, 4H), 7.39 (s, 1H), 7.34 (ddd, $J$ = 7.9, 7.1, 1.0 Hz, 4H) ppm. $^{13}C$-NMR (151 MHz, $CD_2Cl_2$): δ 140.4, 139.2, 137.7, 132.3, 128.2, 126.8, 124.2, 121.3, 120.9, 110.1, 56.5 ppm; HRMS (MALDI-FTICR) (m/z): calc. for $[M]^+$: 670.01169; found: 670.01114; calc. for $[M^+–Cl]$: 635.04295; found: 635.04212.

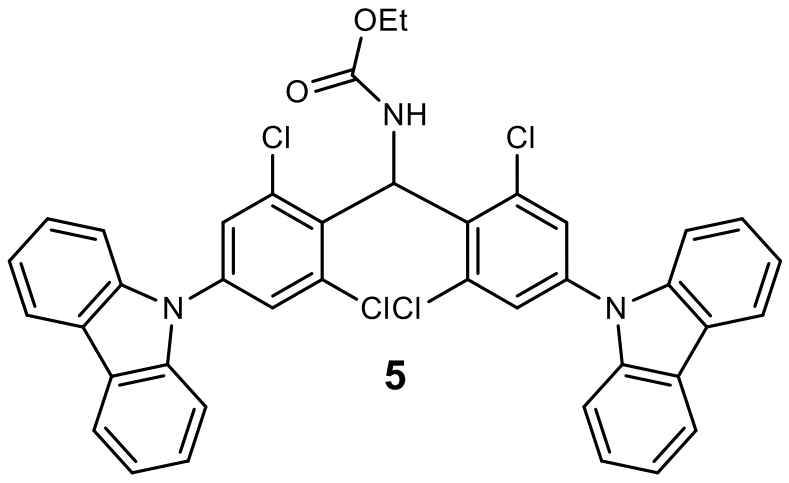

**5**

**Ethyl(bis(4-(*N*-carbazolyl)-2,6-dichlorophenyl)methyl)carbamate (5)**: To a stirred solution of 0.20 g of $AgBF_4$ (1.01 mmol, 1.5 equiv.) and 1.79 g of urethane (20.1 mmol, 30 equiv.) in dry 1,4-dioxane (7 mL) at 60 °C was added a solution of **4** (0.45 g, 0.67 mmol, 1.0 equiv.) dissolved in dry 1,4-dioxane (7 mL). The resulting mixture was stirred at 95 °C overnight. After cooling to room temperature, the mixture was filtered through a plug of silica, and $CH_2Cl_2$ was added to the filtrate. The organic phase was thoroughly washed with water to remove remaining urethane and dried over $MgSO_4$. The solvent was removed under reduced pressure and the crude product was purified by flash column chromatography ($SiO_2$, hexane/$CH_2Cl_2$ 50%) yielding target compound **5** as a white solid (0.36 g, 75%). $^1H$-NMR (600 MHz, $CD_2Cl_2$): δ 8.15 (d, *J* = 7.7 Hz, 4H), 7.66 (s, 4H), 7.51 (dt, *J* = 8.3, 0.9 Hz, 4H), 7.46 (ddd, *J* = 8.3, 7.0, 1.2 Hz, 4H), 7.33 (ddd, *J* = 7.9, 7.0, 1.1 Hz, 4H), 7.22 (d, *J* = 10.0 Hz, 1H), 5.75 (d, *J* = 9.9 Hz, 1H), 4.26 (q, *J* = 7.1 Hz, 2H), 1.33 (t, *J* = 7.1 Hz, 3H) ppm; $^{13}C$-NMR (151 MHz, $CD_2Cl_2$): δ 155.5, 140.5, 138.7, 137.2, 133.6, 128.1, 126.7, 124.1, 121.2, 120.8, 110.0, 62.0, 55.4, 15.0 ppm; HRMS (MALDI-FTICR) (m/z): calc. for $[M]^+$: 723.08292; found: 723.08244.

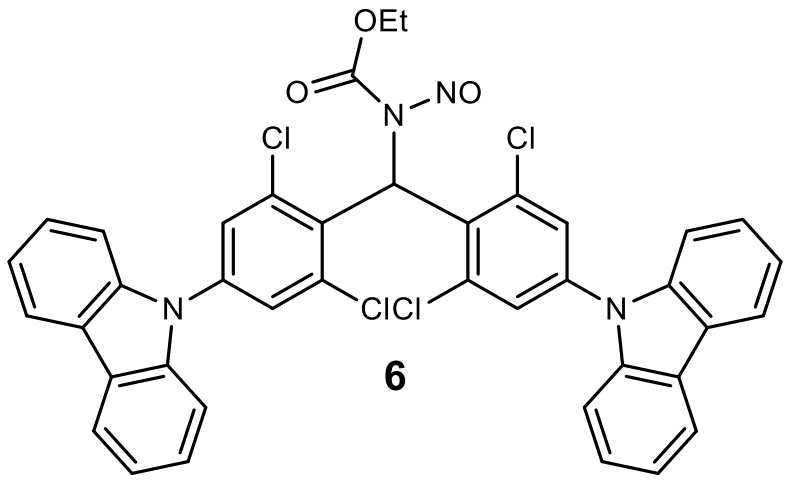

**6**

**Ethyl-*N*-(bis(4-(*N*-carbazolyl)-2,6-dichlorophenyl)-methyl)-*N*-nitroso-glycinate) (6)**: Into a cooled (0 °C) solution of 0.26 g of **5** (0.36 mmol, 1.0 equiv.) in a mixture of acetic anhydride and acetic acid (2:1, 12 mL) was added 0.75 g $NaNO_2$ (10.9 mmol, 30.0 equiv.) in small portions. After the addition was completed, the blueish mixture was kept at this temperature for additional 30 min and was then stirred overnight at room temperature. The resulting yellow suspension was added into ice water, and slowly adjusted to pH = 7, with saturated sodium bicarbonate solution. After pH = 7 was reached, the mixture was extracted using $CH_2Cl_2$ and dried over $MgSO_4$. The solvent was removed under reduced pressure at max. 30 °C to avoid thermal decomposition and the crude product was purified by flash column chromatography ($SiO_2$, petroleum ether/$CH_2Cl_2$ 40%→60%) yielding target compound **6** as a light- and heat-sensitive pale yellow solid (0.25 g, 91%). $^1H$-NMR (600 MHz, $CD_2Cl_2$): δ 8.15 (dt, *J* = 7.7, 1.0 Hz, 4H), 7.65 (s, 4H), 7.62 (s, 1H), 7.51 (d, *J* = 8.2 Hz, 4H), 7.47 (ddd, *J* = 8.24, 6.9, 1.2 Hz, 4H), 7.34 (ddd, *J* = 8.0, 6.9, 1.1 Hz, 4H), 4.53 (q, *J* = 7.1 Hz, 2H), 1.39 (t, *J* = 7.1 Hz, 3H) ppm; $^{13}C$-NMR (151 MHz, $CD_2Cl_2$): δ 153.3, 140.4, 139.1, 137.2, 130.3, 128.1, 128.0, 126.8, 124.2, 121.3, 120.9, 110.0, 65.2, 55.4, 14.4 ppm; HRMS (MALDI-FTICR) (m/z): calc. for $[M–NO]^+$: 722.07510; found: 722.07451.

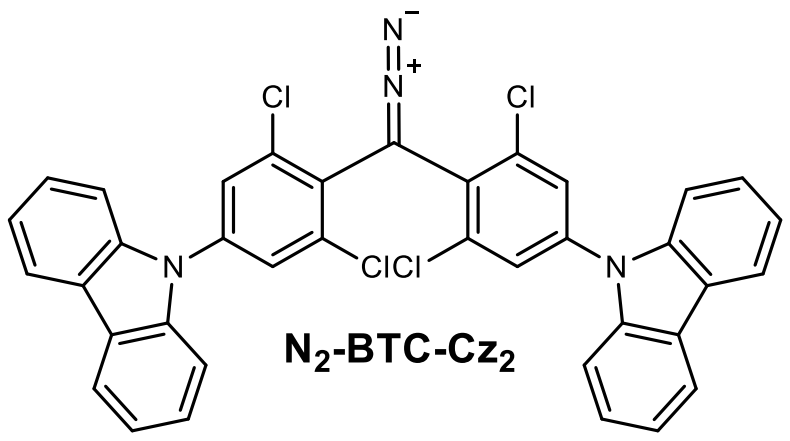

**$N_2$-BTC-$Cz_2$**

**Bis(4-(*N*-carbazolyl)-2,6-dichlorophenyl)diazomethane ($N_2$-BTC-$Cz_2$)**: The reaction was carried out under the exclusion of daylight. To a cooled (0 °C) solution of 0.21 g of **6** (0.28 mmol, 1.0 equiv.) in THF (25 mL) potassium *tert*-butoxide (0.09 g, 0.84 mmol, 3.0 equiv.) was added. The mixture was stirred for 45 min, then ice water was added and the yellow-orange mixture was extracted using $CH_2Cl_2$ until the aqueous phase was colorless. The organic phases were washed with brine and dried over $MgSO_4$. The solvent was removed under reduced pressure at max. 30 °C to avoid thermal decomposition and the residue was purified by column chromatography on neutral aluminum oxide using an ice-cold mixture of hexane and $CH_2Cl_2$ (3:1). The resulting orange solid was further purified by recycling GPC ($CH_2Cl_2$, 41 cycles) and subsequent precipitation in hexane, yielding analytically pure target compound $N_2$-BTC-$Cz_2$ as a light-sensitive orange solid (0.09 g, 47%). $^1H$-NMR (600 MHz, $CD_2Cl_2$): δ 8.16 (dt, *J* = 7.7, 1.0 Hz, 4H), 7.72 (s, 4H), 7.51 (dt, *J* = 8.2, 1.2 Hz, 4H), 7.47 (ddd, *J* = 8.2, 6.8, 1.2 Hz, 4H), 7.34 (ddd, *J* = 8.0, 6.8, 1.3 Hz, 4H) ppm; $^{13}C$-NMR

(151 MHz, $CD_2Cl_2$): δ 140.6, 138.9, 137.2, 127.6, 127.1, 126.7, 124.1, 121.2, 120.8, 110.0, 60.5 ppm; IR (neat): 2071 ($\nu_{C=N2}$) $cm^{-1}$; HRMS (MALDI-FTICR) (m/z): calc. for $[M+H^+–N_2]$: 635.04295; found: 635.04249.

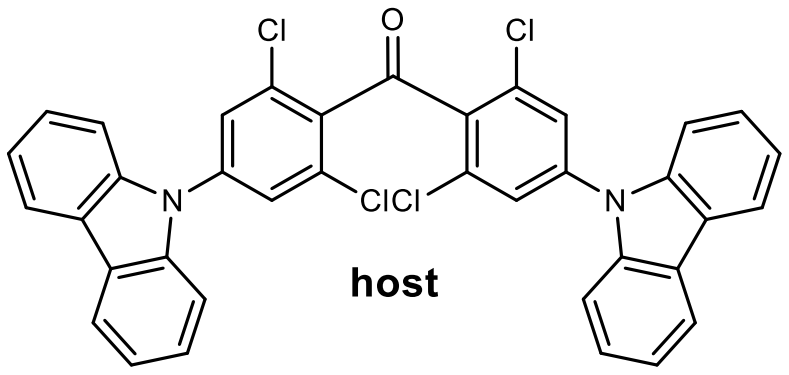

**host**

**Bis(4-(*N*-carbazolyl)-2,6-dichlorophenyl)methanone (host)**: A solution of 0.89 g of **3** (1.36 mmol, 1.0 equiv.) was cooled to 0 °C. After the portion wise addition of 0.82 g Dess-Martin periodinane (DMP, 1.93 mmol, 1.4 equiv.), the solution was allowed to warm to room temperature and stirred for 1 hour. Then, the reaction was quenched using $NaHCO_3/Na_2S_2O_3$ (1:1) solution, stirred overnight and extracted using $CH_2Cl_2$. The organic layers were dried over $MgSO_4$, and the crude product was purified by column chromatography ($SiO_2$, petroleum ether/$CH_2Cl_2$ 2:1) yielding the host target compound as a pale yellow solid (0.88 g, 1.35 mmol, 99%). Analytically pure material was obtained by vacuum sublimation. $^1H$-NMR (400 MHz, $CD_2Cl_2$): δ 8.16 (dt, $J$ = 7.7, 1.0 Hz, 4H), 7.74 (s, 4H), 7.57 (dt, $J$ = 8.1, 0.9 Hz, 4H), 7.49 (ddd, $J$ = 8.3, 7.1, 1.3 Hz, 4H), 7.36 (ddd, $J$ = 8.0, 7.2, 1.0 Hz, 4H) ppm; $^{13}C$-NMR (151 MHz, $CD_2Cl_2$): δ 188.4, 141.4, 140.2, 135.8, 135.3, 127.3, 126.9, 124.4, 121.6, 120.9, 110.1 ppm; IR (neat): 1695 ($\nu_{C=O}$) $cm^{-1}$; HRMS (MALDI-FTICR) (m/z): calc. for $[M]^+$: 650.03005; found: 650.02966.

# Differential Scanning Calorimetry Analysis and Thermogravimetric Analysis

Differential Scanning Calorimetry (DSC) analysis was conducted using 1.905 mg of $N_2$-BTC-$Cz_2$. Since the melting point overlaps with the decomposition, both peaks were fitted individually to accurately determine the initiation temperature ($T_{\text{init}} = 138.1$ °C), the extrapolated onset temperature ($T_{\text{onset}} = 146.7$ °C), the enthalpy of decomposition ($\Delta H_{\text{D}} = 123$ kJ $mol^{-1}$) and the melting temperature ($T_{\text{m}} = 150.7$ °C, Fig. S2).

For the TGA measurement, 1.412 mg of $N_2$-BTC-$Cz_2$ was used. The mass loss of 4.2% initiating at 110 °C corresponds to the dissociation of $N_2$ (28.01 g $mol^{-1}$ of a total molecular mass of 662.4 g $mol^{-1}$).

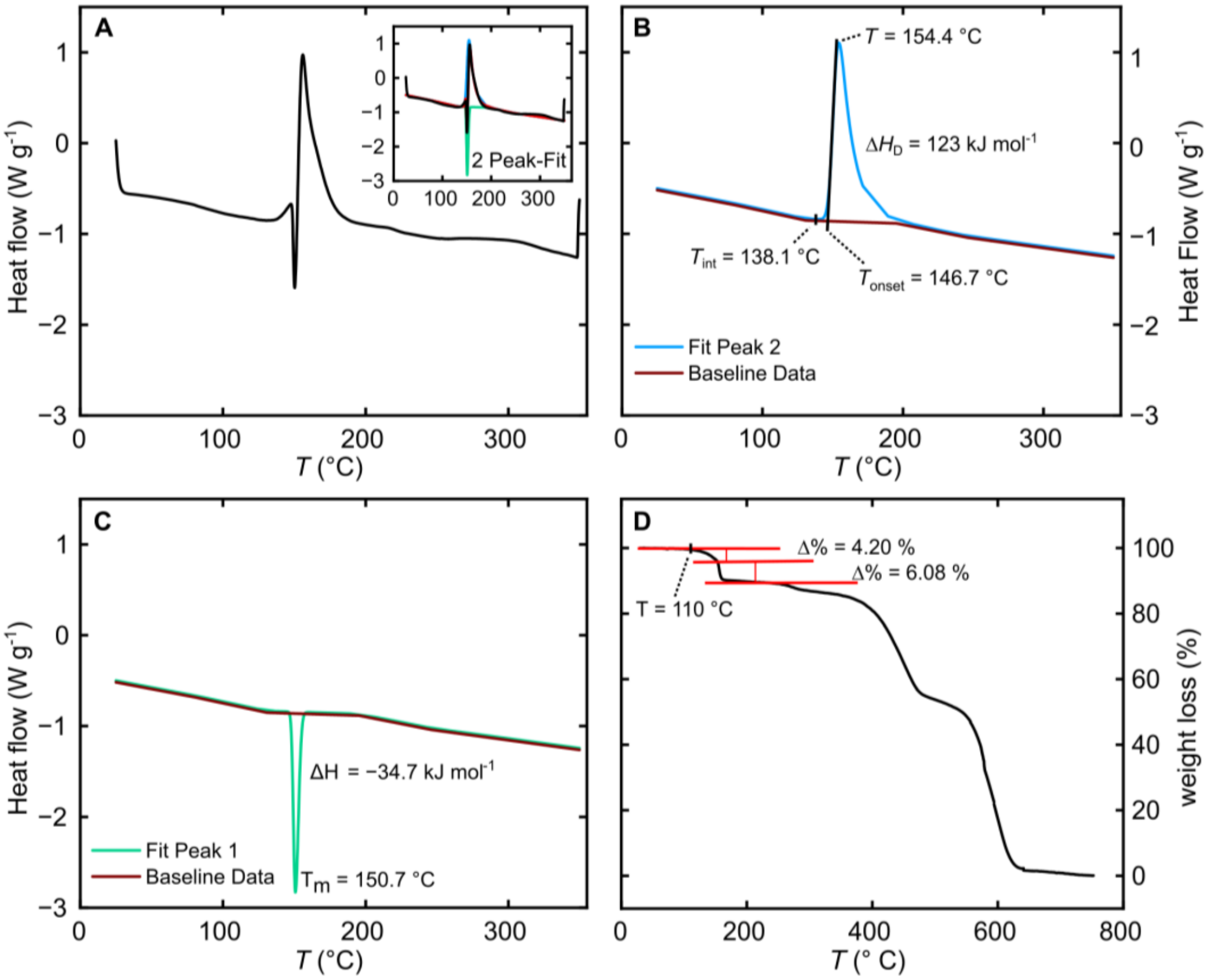

**Fig. S2.** (**A**) DSC curve of $N_2$-BTC-$Cz_2$ showing an endothermic process (melting) coincide with an exothermic process (decomposition). (**B**) Fit peak of the endothermic process for determination of the melting temperature $T_{\text{m}}$. (**C**) Fit peak of the exothermic process for determination of the decomposition temperature and the corresponding enthalpy of decomposition $\Delta H_{\text{D}}$. (**D**) TGA curve of $N_2$-BTC-$Cz_2$.

# Transient and Steady-State Optical Spectroscopy

## Absorption Spectra

The absorption spectrum of $N_2$-BTC-$Cz_2$ (Fig. S3A) shows the characteristic weak absorption band of the $n \rightarrow \pi^*$ transition of the diazo moiety at 453 nm (*46*). Unlike the photoluminescence of BTC-$Cz_2$, which exhibits solvatochromism (Fig. S4B), its absorption spectra show negligible solvent dependence (Fig. S3C), conforming the excited-state stabilization by polar solvents. This behavior is in agreement with observations reported for the radical analogue TTM-Cz (37).

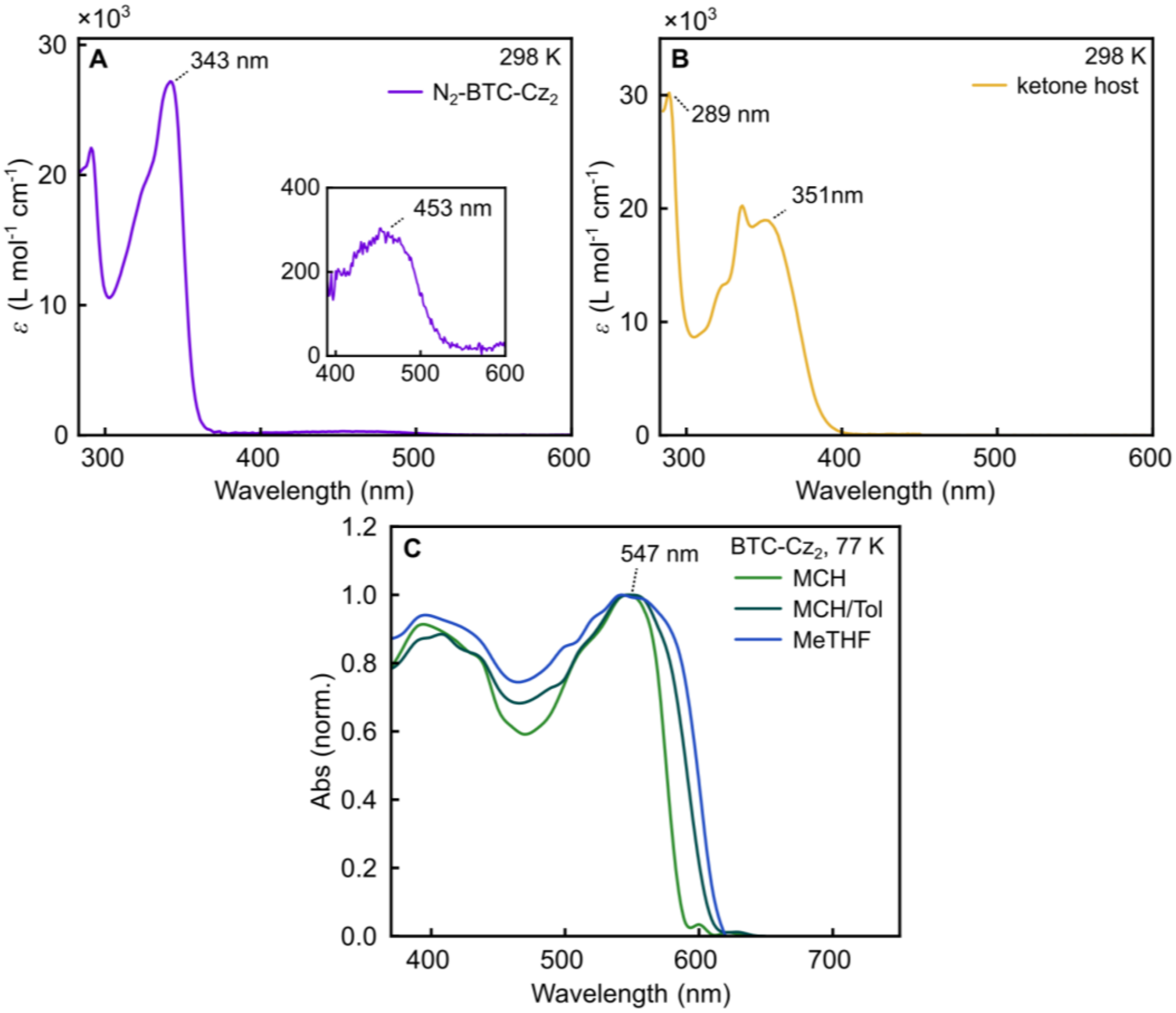

**Fig. S3.** Absorption spectra of $N_2$-BTC-$Cz_2$ (**A**) and the ketone host (**B**) recorded in methylcyclohexane (MCH)/toluene (1:1) at room temperature. (**C**) Absorption spectra of BTC-$Cz_2$ in different solvents at 77 K.

# Solvatochromism

For the investigation of solvatochromic effects in frozen solution, the photoluminescence spectra of BTC-$Cz_2$ were recorded in vitrified solvents of different polarity (methylcyclohexane (MCH), MCH/toluene (1:1), and 2-methyltetrahydrofuran (MeTHF) at 77 K. Because BTC-$Cz_2$ readily decomposes around the melting point of the solvent upon warming, its solvatochromic properties were investigated at 77 K.

For comparison we chose the related donor-substituted open-shell compound TTM-Cz and recorded its emission spectra in various solvent at RT and in frozen solution (Fig. S4A). At room temperature, TTM-Cz exhibits pronounced positive fluorosolvatochromism when going from MCH to MeTHF ($\Delta\lambda$ = 138 nm, 2852 $cm^{-1}$), attributed to a charge-transfer excited state (*37, 38*). This solvatochromic effect is preserved upon vitrification at 77 K, although it is significantly reduced ($\Delta\lambda$ = 27 nm, 790 $cm^{-1}$). Under similar conditions BTC-$Cz_2$ exhibits an even larger bathochromic shift of 43 nm (1163 $cm^{-1}$, Fig. S4B) confirming its charge-transfer nature.

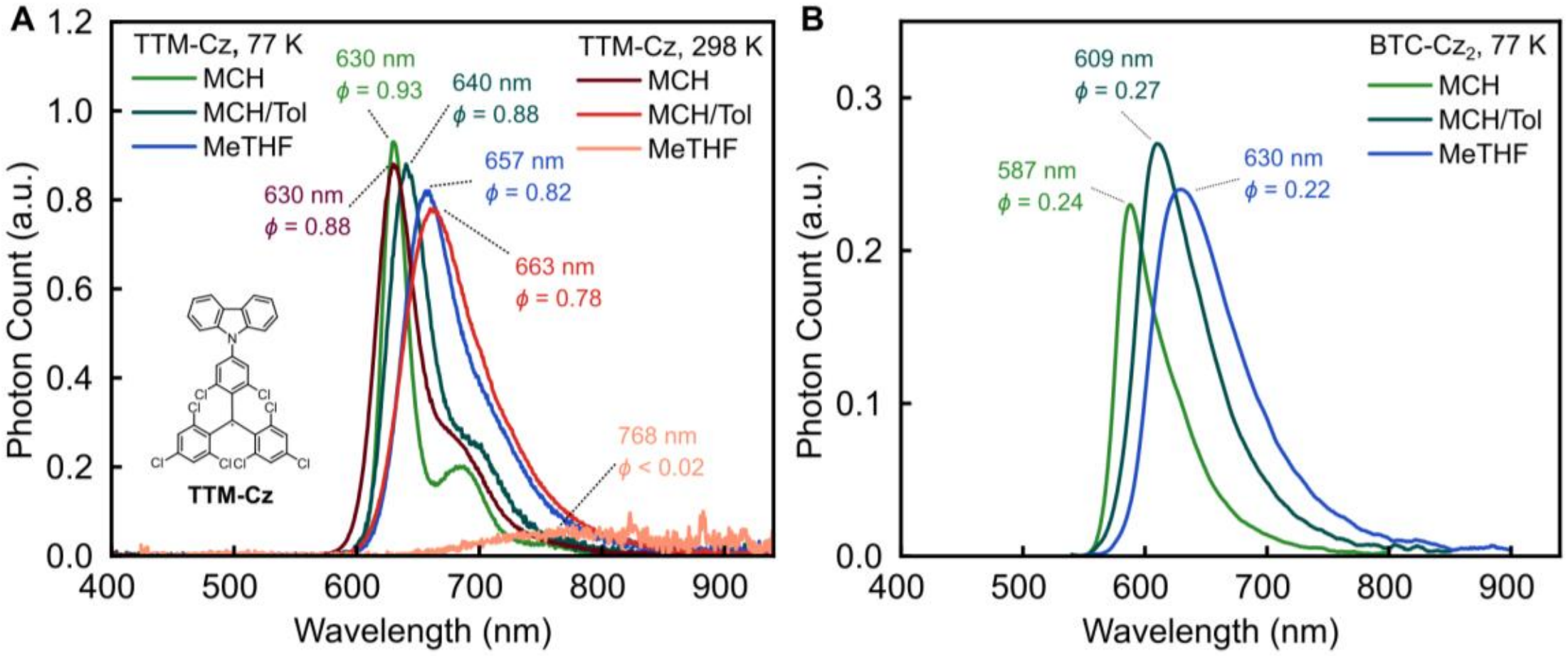

**Fig. S4.** Photoluminescence spectra of TTM-Cz at room temperature and 77 K (**A**) and of BTC-$Cz_2$ at 77 K (**B**) in methylcyclohexane (MCH), methylcyclohexane/toluene (Tol) (1:1), and 2-methyltetrahydrofuran (MeTHF) showing fluorosolvatochromism, demonstrating emission from a charge-transfer excited state.

## Photoluminescence Spectra

A sample tube containing crystals of $N_2$-BTC-$Cz_2$ doped in the host was cooled in liquid nitrogen and photoactivated for 5 minutes at 452 nm. Photoluminescence spectra were recorded immediately at 77 K, and a second time after removing the dewar to warm the sample to room temperature.

At room temperature, a hypsochromic shift of the emission maximum was observed ($\Delta\lambda = -9$ nm, $-236$ $cm^{-1}$) which we assign to structural relaxation of the carbene and the photo-cleaved nitrogen species within the crystalline matrix during thermal annealing (Fig. S5).

This relaxation is suggested to involve an increase of the central bond angle $\theta$ and changes in the dihedral angles of the phenyl substituents, thereby modulating the CT excited state. Notably, this spectral shift is not reversible upon re-cooling the sample to 77 K.

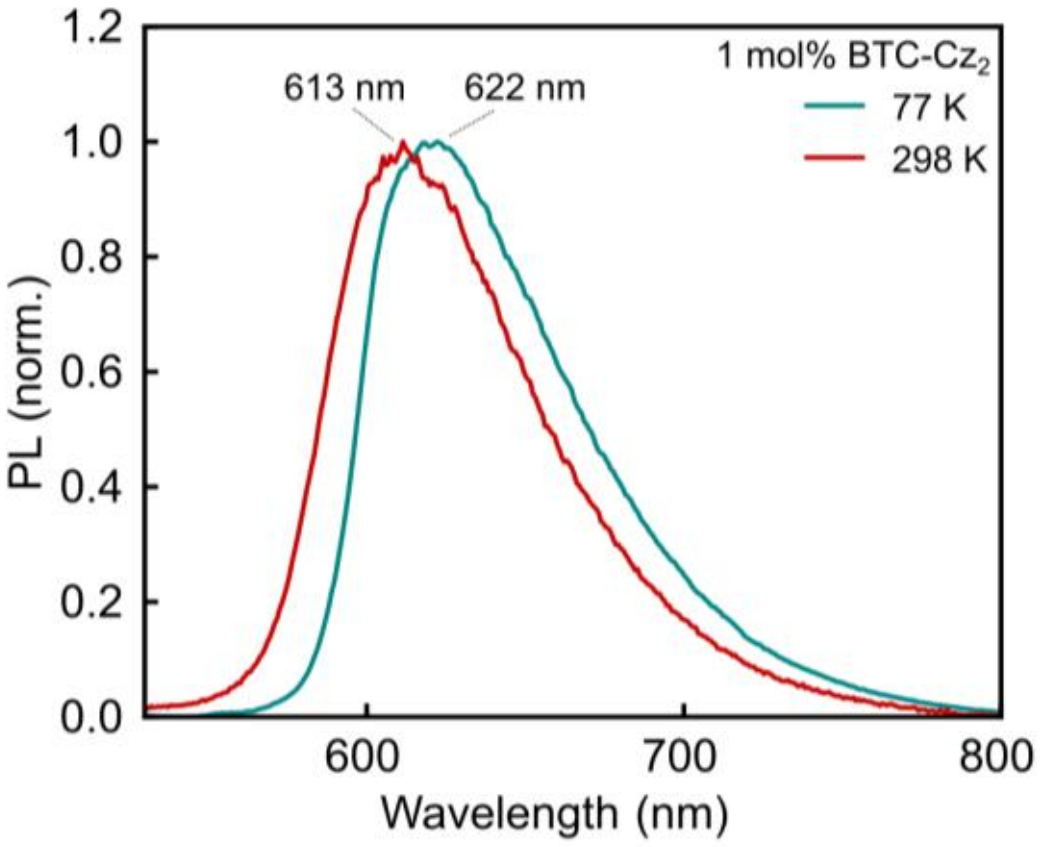

**Fig. S5.** Photoluminescence spectra ($\lambda_{exc} = 452$ nm) of doped crystals of 1 mol% BTC-$Cz_2$ in the ketone host recorded at 77 K and at room temperature.

# Photostability

To assess the photostability of $BTC\text{-}Cz_2$ in the ketone host and place their performance in context with previously reported di([1,1’-biphenyl]-4-yl)carbene embedded within di([1,1’-biphenyl]-4-yl)ketone (*23*), the decay of photoluminescence intensity post-photoactivation was recorded. Monitoring was conducted during constant irradiation with a collimated 452 nm laser (ca. 74 mW $cm^{-2}$) at room temperature (Fig. S6). We find $BTC\text{-}Cz_2$ to maintain 96% of its maximum photoluminescence upon photoactivation and continued illumination after 19 h, whereas di([1,1’-biphenyl]-4-yl)carbene is photobleaching to ca. 5% initial photoluminescence under the same conditions. Photobleaching is generally accompanied by thermal decomposition of the carbenes at RT. The contribution to this process was assessed by monitoring the loss of the CW-EPR of activated carbenes in the dark (see section EPR).

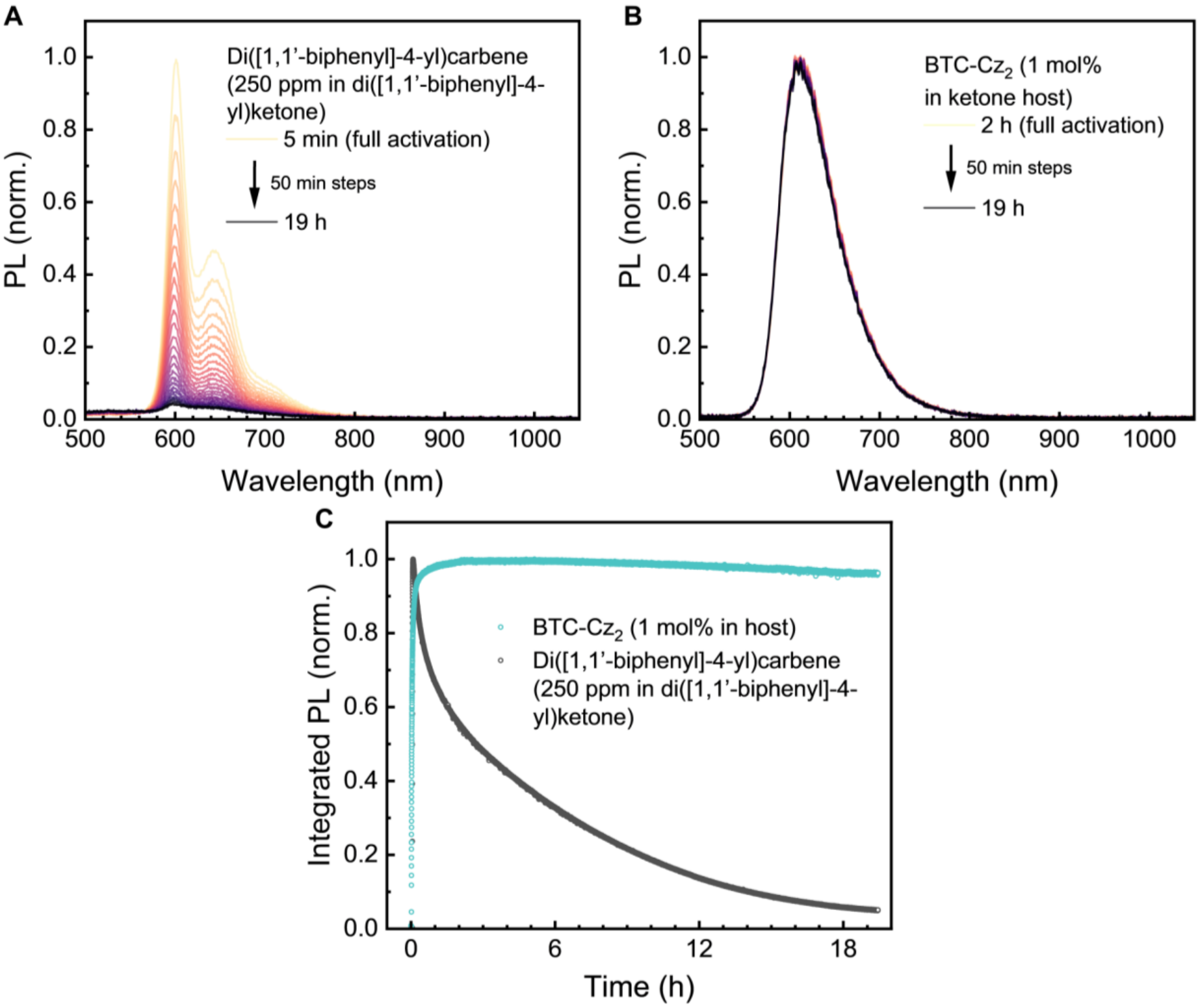

**Fig. S6**. (**A**) PL spectra at recorded at different times under continued irradiation ($\lambda_{exc}$ = 452 nm, ca. 74 mW $cm^{-2}$) of previously reported 250 ppm di([1,1’-biphenyl]-4-yl)carbene embedded within di([1,1’-biphenyl]-4-yl)ketone (**B**) and of doped crystals of 1 mol% $BTC\text{-}Cz_2$ in the ketone host recorded at RT; (**C**) Integrated normalized photoluminescence spectra showing a fast decay for di([1,1’-biphenyl]-4-yl)carbene and high photostability for $BTC\text{-}Cz_2$.

# Fluorescence Lifetime Measurements

The samples were placed in a 5 mm NMR tube, dipped into a quartz dewar filled with liquid nitrogen and photoactivated using a UV LED curing lamp (Jupitertech, 12.0 W $cm^{-2}$, distance ca. 3 cm) with a central wavelength of 395 nm within 30 seconds. Measurements were performed on a degassed solution of $BTC\text{-}Cz_2$ dissolved in MCH/toluene 1:1 as well as $BTC\text{-}Cz_2$ doped crystals at a doping rate of 1 mol%. A triexponential model was used to extract the excited state lifetimes. Although the third lifetime has only a negligible contribution, we note that a biexponential model fails to adequately describe the experimental decay profile (Fig. S7, Tab. S1).

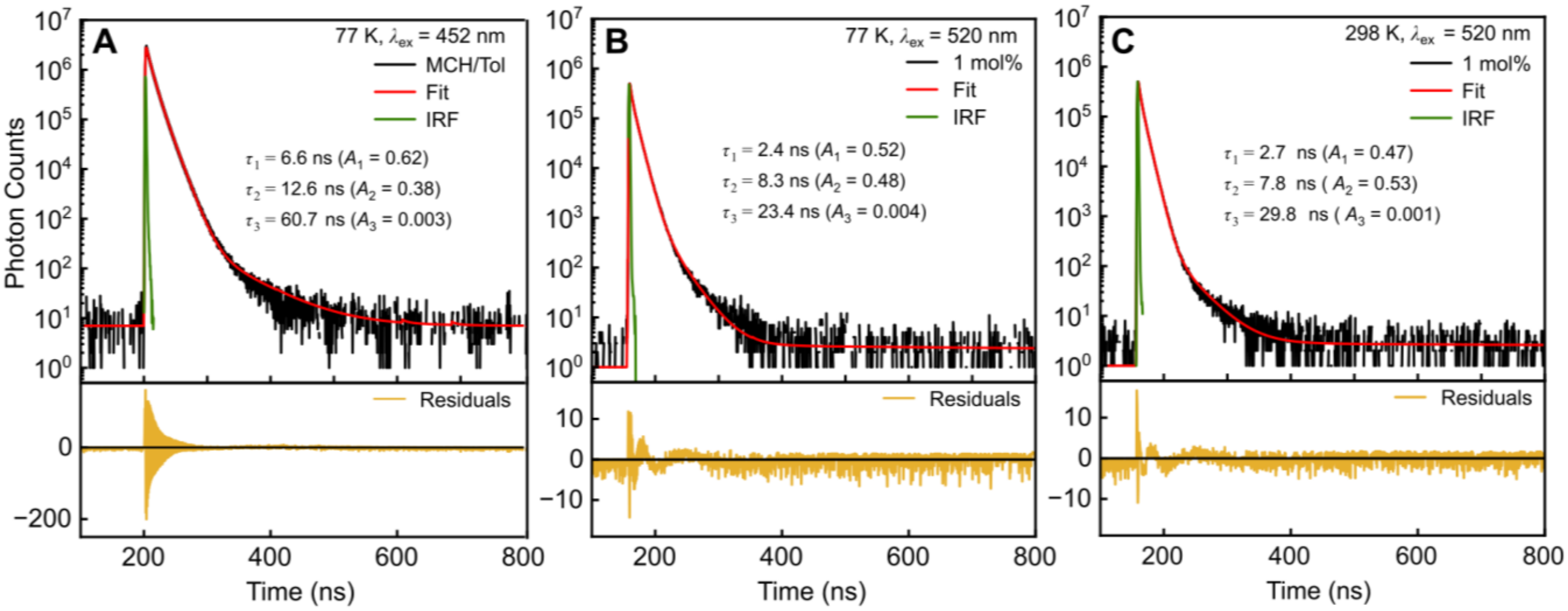

**Fig. S7.** Fluorescence lifetime data of $BTC\text{-}Cz_2$ (**A**) in MCH/Tol (1:1) solvent glass at 77 K, (**B**) as 1 mol% doped crystal at 77 K, and (**C**) as 1 mol% doped crystal at room temperature.

**Table S1.** Summary of the optical spectroscopy data of BTC-$Cz_2$.

| $T$<br>(K) | Solvent/<br>doping concentration | $\lambda_{max}$<br>(nm) | $\lambda_{PL}$<br>(nm) | $FWHM_{PL}$<br>($cm^{-1}$) | $\phi$<br>(%) | $\tau_1$<br>(ns)<br>[$A_1$] | $\tau_2$<br>(ns)<br>[$A_2$] | $\tau_3$<br>(ns)<br>[$A_3$] |
|---|---|---|---|---|---|---|---|---|
| 77 | MCH | 547 | 587 | 1403 | 23 | - | - | - |
| | MCH/Tol<br>1:1 | 547 | 609 | 1702 | 27 | 6.6<br>[0.62] | 12.6<br>[0.38] | 60.7<br>[0.003] |
| | MeTHF | 547 | 630 | 2016 | 24 | - | - | - |
| | 1 mol% | - | 622 | 1911 | - | 2.4<br>[0.52] | 8.3<br>[0.48] | 23.4<br>[0.004] |
| 298 | 1 mol% | - | 613 | 1871 | 27 | 2.7<br>[0.47] | 7.8<br>[0.53] | 29.8<br>[0.001] |

# Single Crystal X-Ray Diffraction

## Crystal Growth

Single crystals of the ketone host and pure $N_2$-BTC-$Cz_2$ were obtained by slow evaporation of a $CH_2Cl_2$/hexane 1:1 solution (0.015 M) of the host at room temperature and by slow vapor diffusion crystallization of *n*-pentane into a solution of $N_2$-BTC-$Cz_2$ in $CH_2Cl_2$ (0.022 M) at 5 °C, respectively. Single crystals of both compounds were obtained within five days.

Doped single crystals with varying doping rates were obtained by slow vapor diffusion of *n*-pentane into a solution of $N_2$-BTC-$Cz_2$ and the host dissolved in $CH_2Cl_2$ at 5 °C in the dark. As an example, for the preparation of 1 mol% doped crystals, 0.100 g of the ketone and 0.001 g of $N_2$-BTC-$Cz_2$ were dissolved in 10 mL of distilled $CH_2Cl_2$ (0.015 M) using an ultrasonic bath. Using a syringe filter, aliquots of this solution were transferred into small glass vials which were subsequently placed into larger vials containing *n*-pentane. For the crystallization at lower doping levels, a dilution series of the stock solution was prepared. After several days, the resulting mm-sized, needle-like crystals were collected and washed with *n*-hexane. To estimate the average distance between dopant molecules at different doping levels, the unit cell volume of the host crystal ($V_{\text{cell}} = 2806$ Å$^3$), and the number of molecules per unit cell ($Z = 4$) were used (cf. Tab. S3), assuming an isotropic distribution of dopants to first approximation (Tab. S2). The average dopant-dopant distance $d$ was calculated as follows where $x$ is the doping rate in the crystal.

$$d \approx \left(\frac{V_{cell}}{Z\,x}\right)^{\frac{1}{3}}$$

**Table S2.** Exemplary doping rates and the resulting average distance.

| Doping rate | Avg. distance (nm) |
| --- | --- |
| 1 mol% | 4.1 |
| 0.5 mol% | 5.2 |
| 500 ppm | 11 |
| 10 ppm | 41 |
| 100 ppb | 190 |
| 1 ppb | 890 |
| 10 ppt | 4100 |

## X-Ray Crystallography Data Collection

Data of the single crystals were collected on a Rigaku/Oxford Diffraction SuperNova diffractometer, utilizing Cu Kα ($\lambda = 1.54184$ Å) from a microfocus source and an Atlas CCD detector under a stream of nitrogen at 150 K and at 100 K, respectively. The structures were solved by direct methods and refined by full-matrix least-squares on $F^2$ using the SHELXL package in Olex2 (*47*, *48*). All non-hydrogen atoms were refined anisotropically. Hydrogen atoms were placed in geometrically calculated positions and refined using a riding model. For visualization of structures, Mercury was used (*49*). Crystallographic data have been deposited with the Cambridge Crystallographic Data Centre (CCDC) and can be obtained free of charge via https://www.ccdc.cam.ac.uk/structures/ (CCDC numbers 2601705 and 2601813).

## SC-XRD Structures and Substitutional Doping

The ketone host crystallizes in the monoclinic space group *I2/a*. The crystal is predominantly stabilized by short-contact interactions of neighboring molecules which include O···C (2.97 Å) and O···Cl (3.11 Å) contacts centered around the polar carbonyl oxygen. The framework is further stabilized by an intermolecular C–H···π hydrogen bonding (H···centroid = 2.60 Å) between the carbazole moiety and a subjacent C–H donor (see Fig. S8, Tab. S3), resulting in a tight molecular packing.

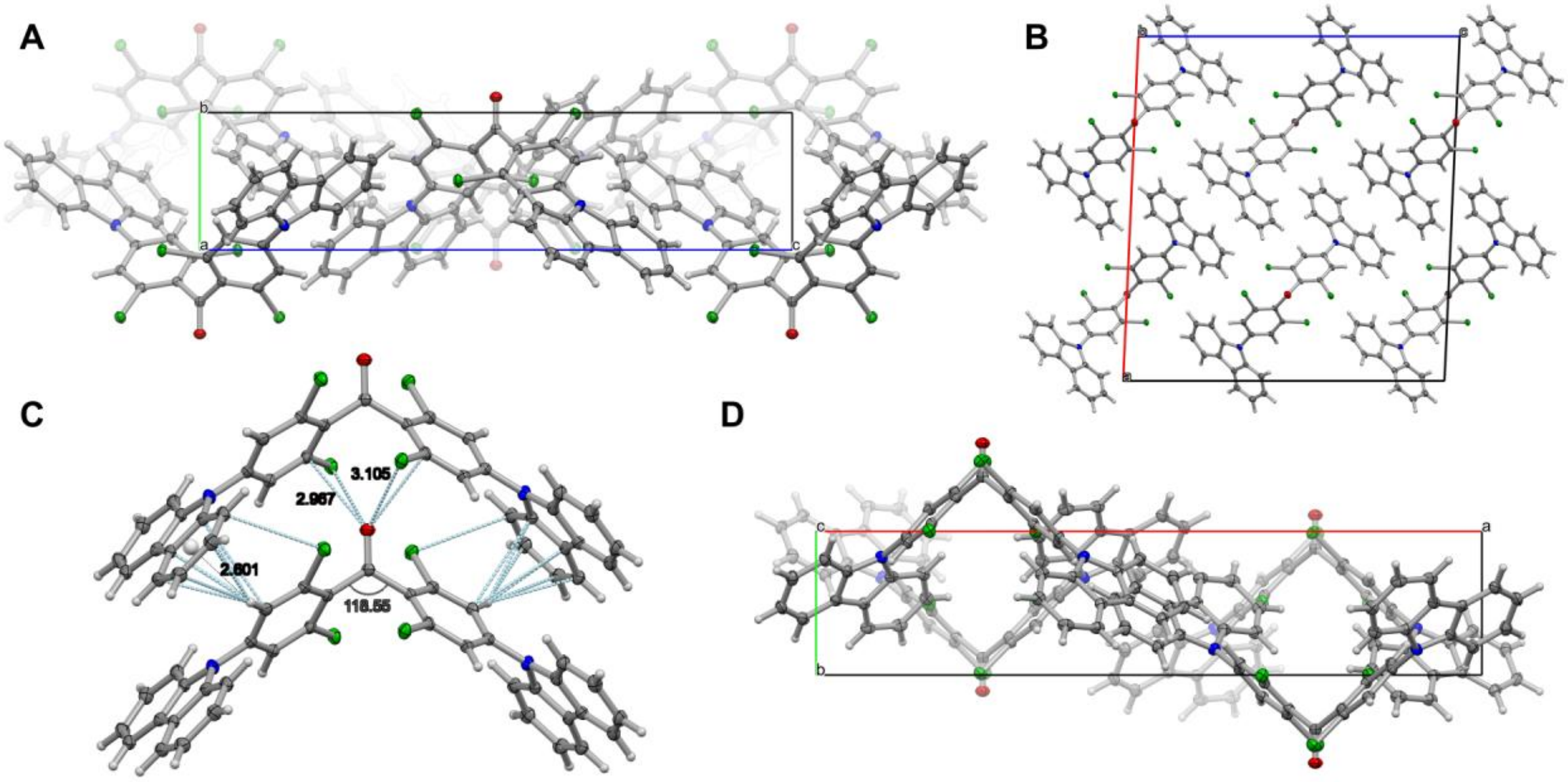

**Fig. S8.** Single crystal packing of the ketone host viewed along the *a*-axis (**A**), the *b*-axis (**B**) and the *c*-axis (**D**). Molecular structure with central bond angle ($\theta = 118.55°$) and short-contact interactions, drawn at the 50% probability level (**C**). (Color code: red–oxygen; blue–nitrogen; green–chlorine.)

**Table S3.** Crystallographic data for CDCC 2601705 (host).

| Parameter | Value |
| --- | --- |
| **CCDC number** | 2601705 |
| **Empirical formula** | $C_{37}H_{20}Cl_4N_2O$ |
| **Formula weight** | 650.35 |
| **Temperature (K)** | 100.01(10) |
| **Crystal system** | monoclinic |
| **Space group** | $I2/a$ |
| ***a* (Å)** | 24.0955(13) |
| ***b* (Å)** | 5.1937(3) |
| ***c* (Å)** | 22.4448(14) |
| **$\alpha$ (°)** | 90 |
| **$\beta$ (°)** | 92.532(5) |
| **$\gamma$ (°)** | 90 |
| **Volume ($Å^3$)** | 2806.1(3) |
| ***Z*** | 4 |
| **$\rho_{calc}$ (g $cm^{-3}$)** | 1.539 |
| **$\mu$ ($mm^{-1}$)** | 4.127 |
| ***F*(000)** | 1328.0 |
| **Crystal size ($mm^3$)** | 0.41 × 0.11 × 0.06 |
| **Radiation** | Cu Kα ($\lambda$ = 1.54184) |
| **2Θ range for data collection (°)** | 7.344 to 145.782 |
| **Index ranges** | $-29 \leq h \leq 29$, $-6 \leq k \leq 3$, $-27 \leq l \leq 26$ |
| **Reflections collected** | 11578 |
| **Independent reflections** | 2762 [$R_{int}$ = 0.0516, $R_{sigma}$ = 0.0369] |
| **Data/restraints/parameters** | 2762/0/200 |
| **Goodness-of-fit on $F^2$** | 1.101 |
| **Final *R* indexes [$I \geq 2\sigma (I)$]** | $R_1$ = 0.0563, $wR_2$ = 0.1616 |
| **Final *R* indexes [all data]** | $R_1$ = 0.0668, $wR_2$ = 0.1736 |
| **Largest diff. peak/hole (e $Å^{-3}$)** | 0.69/-0.82 |

$N_2$-BTC-$Cz_2$ crystallizes in the monoclinic space group $P2_1/c$. The crystal structure is stabilized by dipolar interactions between positively charged nitrogen atoms of the diazo group and negatively charged chlorine atoms, with an N⋯Cl distance of 3.43 Å. The central C–C–C bond angle at the diazo group is 126.4 ° (see Fig. S9). Both the observed dipolar interactions and the bond angle at the diazo group are in good agreement with values previously reported for related halogenated diphenyl diazo derivatives (*35*, *50*). Unlike the crystal structure of the host material and the related systems, no significant C–H⋯π interactions or π–π stacking are observed in the $N_2$-BTC-$Cz_2$ crystal.

Despite the differences in the corresponding crystal structures, the high structural similarity between the ketone host material and $N_2$-BTC-$Cz_2$ enables the dopant to substitute host molecules at low doping concentrations with minimal lattice distortion. Owing to this isosteric substitution, the dopant can participate in the same short-contact and C–H⋯π interactions that stabilize the host lattice, thereby adapting to the host crystal packing.

Following photoactivation, the resulting carbene BTC-$Cz_2$ preserves this local environment and remains embedded within the host lattice, closely resembling the geometry of the diazo precursor. The reactive carbene center is effectively shielded by the surrounding chlorine atoms, contributing to the high stability and persistence of the BTC-$Cz_2$-doped crystal (see section ‘Multiscale ONIOM Geometry Optimization’ on the geometry of $N_2$-BTC-$Cz_2$ and BTC-$Cz_2$ + $N_2$ within the host lattice).

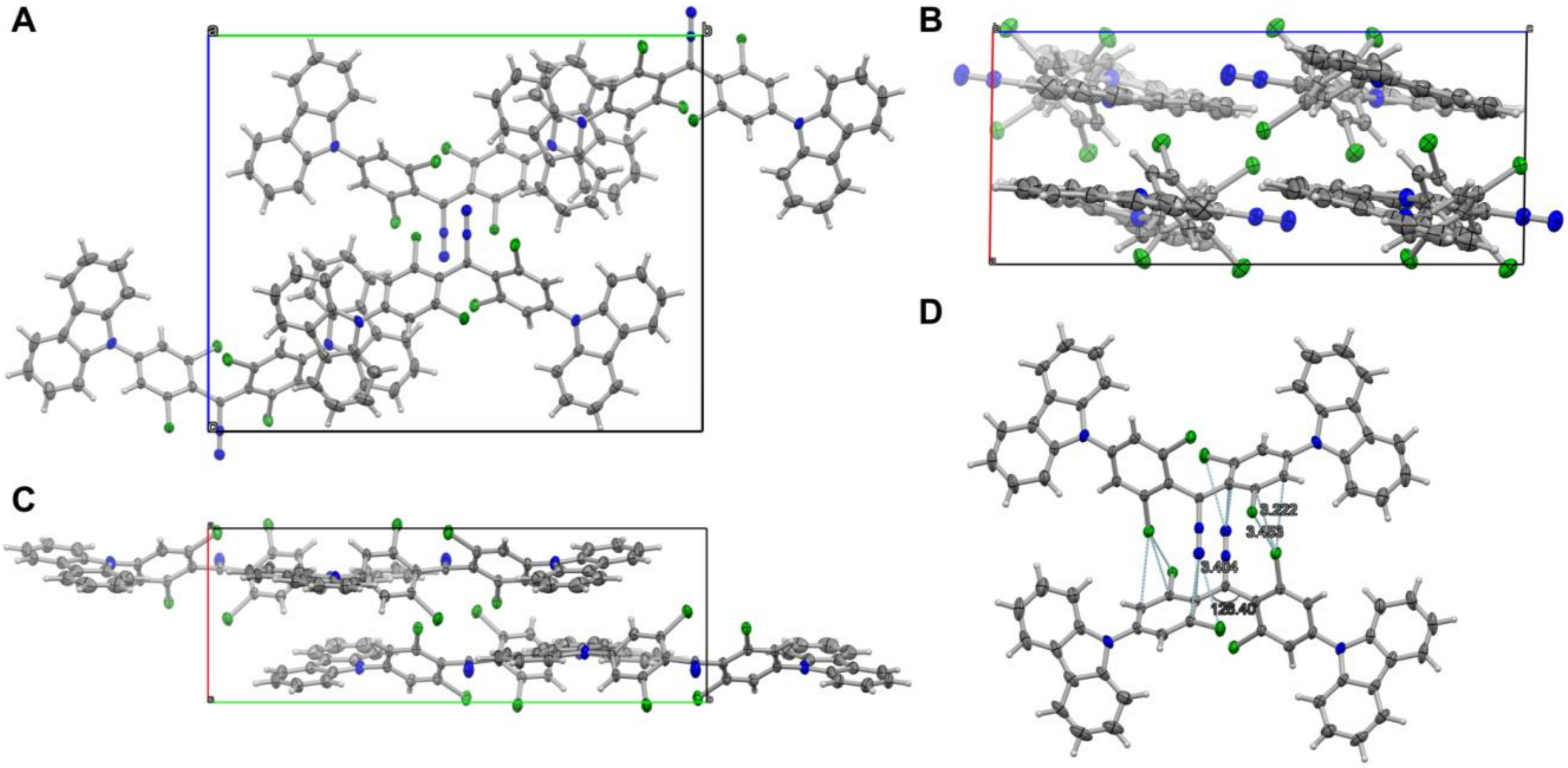

**Fig. S9.** Single crystal packing of pure $N_2$-BTC-$Cz_2$ viewed along the *a*-axis (**A**), the *b*-axis (**B**) and the *c*-axis (**C**). Molecular structure with central bond angle ($\theta = 126.40°$) and short-contact interactions, drawn at the 50% probability level (**D**). The presence of significant residual electron density, which could not be confidently modeled as discrete solvent molecules, was addressed using a solvent mask. The mask identified a solvent-accessible void of 570 $Å^3$ containing 148 electrons per unit cell. This is consistent with the presence of 0.9 $CH_2Cl_2$ per asymmetric unit which account for 151 electrons per unit cell ($Z = 4$). (Color code: red–oxygen; blue–nitrogen; green–chlorine.)

**Table S4.** Crystallographic data for CDCC 2601813 ($N_2$-BTC-$Cz_2$).

| Parameter | Value |
| --- | --- |
| **CCDC number** | 2601813 |
| **Empirical formula** | $C_{37}H_{20}Cl_4N_4$ |
| **Formula weight** | 662.37 |
| **Temperature (K)** | 150.00 |
| **Crystal system** | monoclinic |
| **Space group** | $P2_1/c$ |
| ***a* (Å)** | 7.98330(10) |
| ***b* (Å)** | 22.9086(3) |
| ***c* (Å)** | 18.3471(2) |
| **$\alpha$ (°)** | 90 |
| **$\beta$ (°)** | 90.8150(10) |
| **$\gamma$ (°)** | 90 |
| **Volume ($Å^3$)** | 3355.09(7) |
| ***Z*** | 4 |
| **$\rho_{calc}$ (g $cm^{-3}$)** | 1.311 |
| **$\mu$ ($mm^{-1}$)** | 3.456 |
| ***F*(000)** | 1352.0 |
| **Crystal size ($mm^3$)** | 0.51 × 0.35 × 0.29 |
| **Radiation** | CuKα (λ = 1.54184) |
| **2Θ range for data collection (°)** | 7.718 to 153.278 |
| **Index ranges** | $-9 \leq h \leq 10$, $-28 \leq k \leq 28$, $-22 \leq l \leq 23$ |
| **Reflections collected** | 72637 |
| **Independent reflections** | 7005 [$R_{int}$ = 0.0889, $R_{sigma}$ = 0.0301] |
| **Data/restraints/parameters** | 7005/0/406 |
| **Goodness-of-fit on $F^2$** | 1.060 |
| **Final *R* indexes [$I \geq 2\sigma(I)$]** | $R_1$ = 0.0912, $wR_2$ = 0.2599 |
| **Final *R* indexes [all data]** | $R_1$ = 0.0929, $wR_2$ = 0.2612 |
| **Largest diff. peak/hole (e $Å^{-3}$)** | 1.40/-0.73 |

# Computational Chemistry

## Computational Methods

All calculations were performed with the ORCA 6.0.0 and 6.1.0 codes (*51*). Visualization of the results was generated using ChemCraft 1.8 (*52*). Geometry optimization and single point calculations of the molecular structure of $BTC\text{-}Cz_2$ in vacuum was performed using density functional theory (DFT) with the unrestricted B3LYP functional and the def2-TZVP basis set, together with dispersion correction from the Becke-Johnson damping scheme (D3BJ). Vertical excitation energies were computed of the first 30 excited states using time-dependent (TD)-DFT on the triplet geometries at the unrestricted B3LYP/def2-TZVP level of theory. Complete active space self-consistent field (CASSCF) computations were performed on the ONIOM-optimized triplet geometry ($C_2$-symmetry) with the def2-TZVPP basis set in conjunction with the def2-TZVPP/C auxiliary basis set and the RIJCOSX approximation (*53*). To accurately capture dynamic electron correlation, the zeroth-order energies were corrected using N-electron valence state perturbation theory (NEVPT2) (*54*) together with the van Vleck quasi-degenerate perturbation theory (QDPT) (*55*). The active space consisted of 10 electrons and 8 orbitals, and the energy was state-averaged over the lowest 5 triplet and the lowest 7 singlet roots (i.e. SA12-CASSCF(10,8)/QD-SC-NEVPT2/def2-TZVPP). Computational results, including geometries are available at Zenodo at https://doi.org/10.5281/zenodo.24313722.

## Multiscale ONIOM Geometry Optimization

The ketone host crystal structure served as the starting geometry for optimizations. A cluster comprising 21 molecules was used, with the central molecule replaced by $N_2\text{-}BTC\text{-}Cz_2$, summing up to a total of 1345 atoms. Geometry optimization was performed within an ONIOM framework, treating the central $N_2\text{-}BTC\text{-}Cz_2$ molecule at the high-level theory using B3LYP/def2-TZVP-D3BJ, while the surrounding molecules were described using a low-level semiempirical extended tight-binding method GFN2-xTB (*56*) (xTB2, Fig. S10).

The optimized $N_2\text{-}BTC\text{-}Cz_2$ structure was subsequently used to model the system after photoactivation, resulting in the triple carbene. The nitrogen molecule was cleaved-off manually to generate the initial geometry of $BTC\text{-}Cz_2$ together with a nearby nitrogen molecule ($N_2$), consistent with recent *in-situ* X-ray crystallographic analyses of halogenated diphenyl carbenes which suggest that the cleaved nitrogen remains trapped in the crystal lattice after photoactivation (*35*, *50*).

A second ONIOM geometry optimization was then performed, in which the central $BTC\text{-}Cz_2$ was optimized in its triplet ground state ($T_0$) at the B97-3c level, while the six nearest-neighbor ketone molecules were relaxed at the GFN2-xTB level. The remaining ketone molecules were frozen in their earlier geometries with the electronic structure being treated at the GFN2-xTB level. The optimized $T_0$ geometry of $BTC\text{-}Cz_2$ was extracted from the resulting cluster, re-optimized under $C_2$-symmetry (RMSD = 0.006 Å), and used for subsequent analysis (Fig. S11).

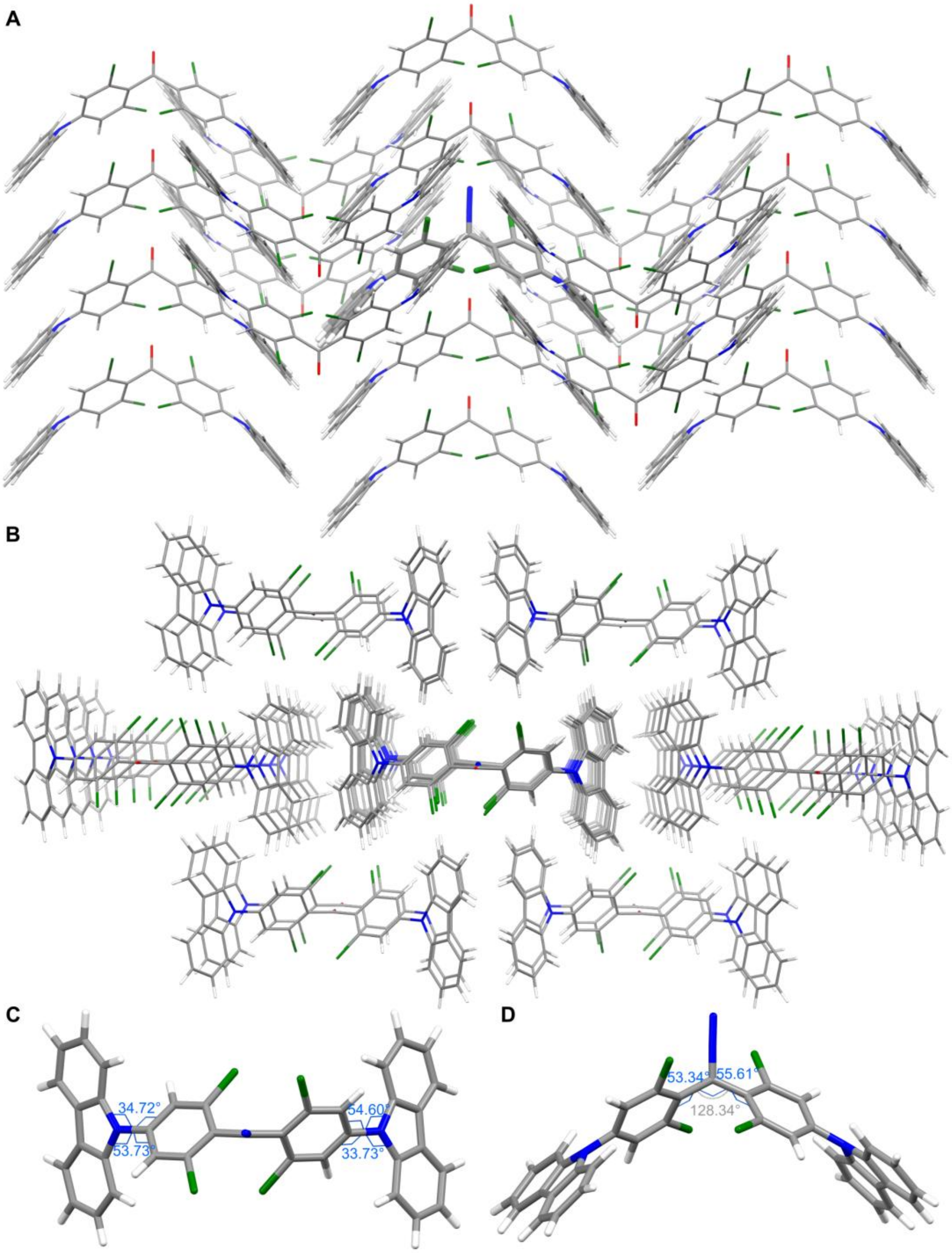

**Fig. S10.** Illustration of the multiscale ONIOM model for $N_2$-BTC-$Cz_2$ within the ketone host crystal consisting of 1345 atoms (21 molecules). The diazo precursor was treated at the B3LYP level, and the host molecules were treated at the GFN2-xTB level. (**A**) Front view, (**B**) top view of the cluster. (**C**) Geometry of $N_2$-BTC-$Cz_2$ including selected bond and dihedral angles.

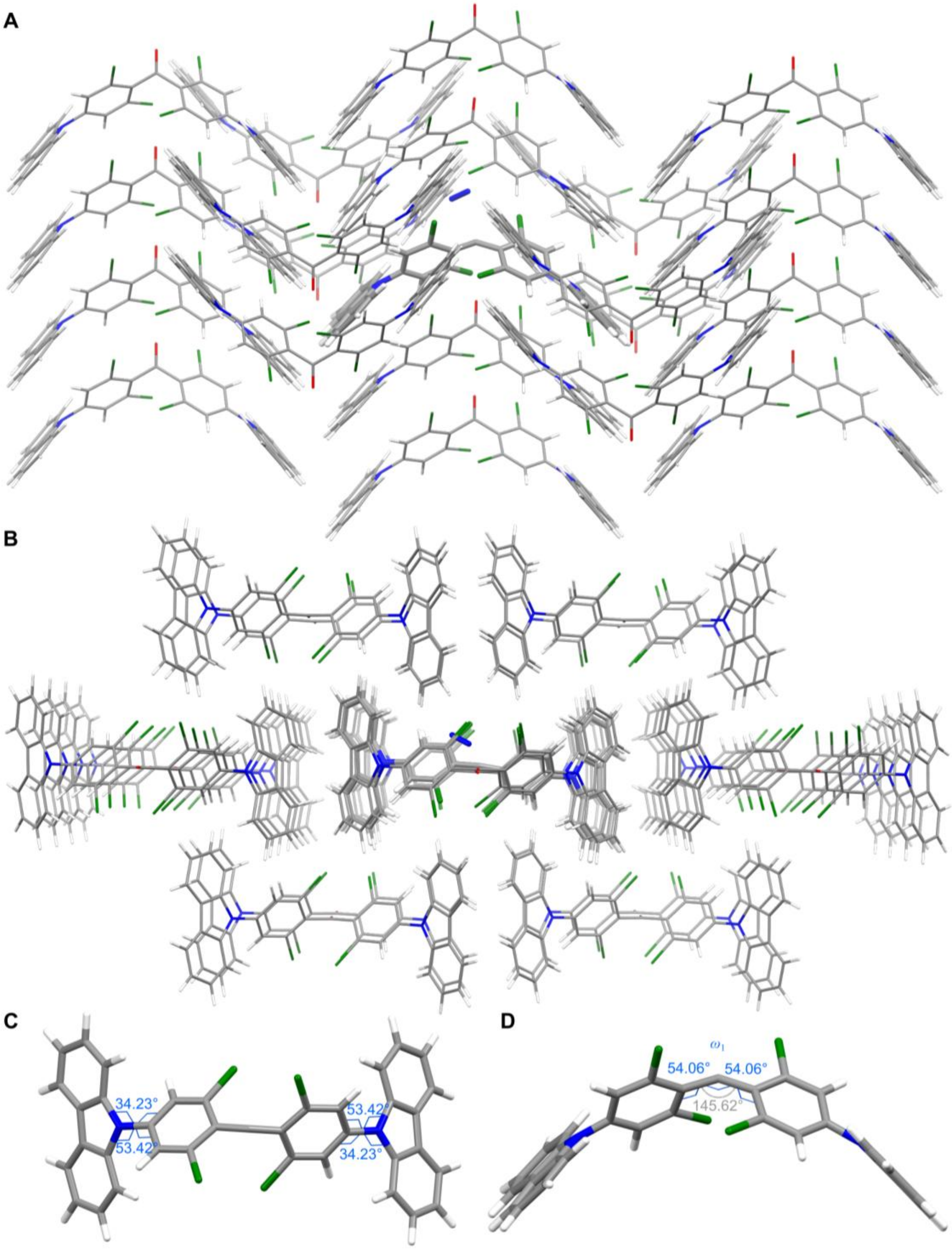

**Fig. S11.** Illustration of the multiscale ONIOM model for BTC-$Cz_2$ + $N_2$ within the ketone host crystal consisting of 1345 atoms (21 molecules). The carbene was treated at the B3LYP level, and the surrounding six host molecules were treated at the GFN2-xTB level. (**A**) Front view, (**B**) top view of the cluster. (**C**) Geometry of $C_2$-reoptimized BTC-$Cz_2$ including selected bond and dihedral angles.

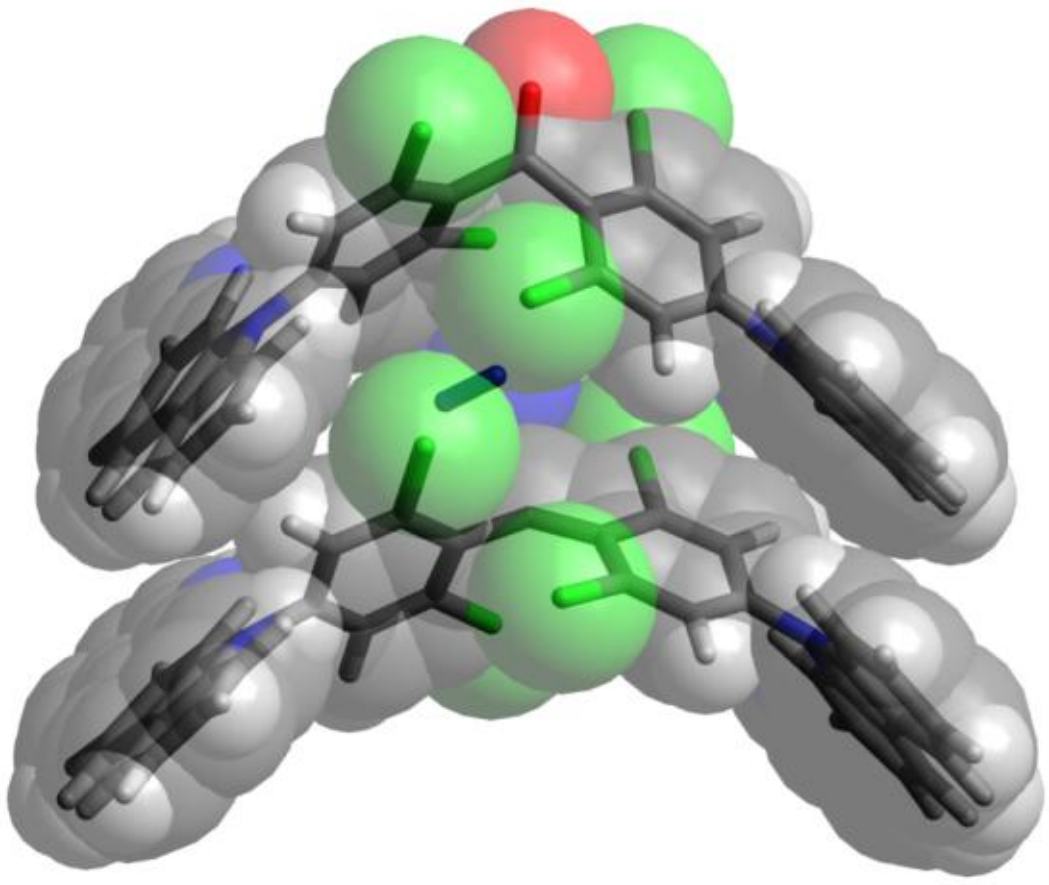

**Fig. S12.** Excerpt of the ONIOM model showing BTC-$Cz_2$ and a neighboring host molecule represented as van der Waals spheres, illustrating the steric protection of the carbene center and the confinement of the nitrogen molecule within the crystal lattice.

## Comparison of Vacuum- and *in-situ* Structures

To quantify the energetic penalty associated with the host lattice-induced structural distortion of the dopant $N_2$-BTC-$Cz_2$, the electronic energies of the vacuum- and the ONIOM-optimized geometries were compared. The vacuum structure is lower in energy by 18.4 kJ $mol^{-1}$, indicating that only a moderate energetic penalty is required to accommodate the dopant within the host lattice. This energy difference is readily compensated for by favorable intermolecular packing and electrostatic interactions between $N_2$-BTC-$Cz_2$ and host molecules within the doped crystal.

The vacuum-optimized molecular geometry of BTC-$Cz_2$ exhibits a more relaxed central bond angle of $\theta = 153.6°$ compared to the ONIOM-optimized structure ($\theta = 145.6°$), indicating that the expansion of the central bond angle is partially restricted by the surrounding crystal environment (Fig. S13).

A more pronounced difference is observed for the dihedral angle $\omega_1$ between the carbene plane and the phenyl ring, which governs the overlap between the phenyl $\pi$-system and the carbene centered orbitals ($\sigma$ and $p$ character). In the vacuum-optimized structure, a dihedral angle of $\omega_1 = 41.0°$ (and 39.3°) is observed, favoring conjugation with the carbene $p$-orbital. Planarization ($\omega_1 \rightarrow 0°$) optimizes spatial overlap between the phenyl $\pi$-system and the carbene $p$-orbital, whereas a dihedral angle of $\omega_1$ toward orthogonality (90°) optimizes conjugation with the in-plane $\sigma$-orbital. In contrast, the ONIOM-optimized geometry exhibits a dihedral angle of $\omega_1 = 54.1°$, shifting the conjugation towards the carbene $\sigma$-orbital and thereby stabilizing this orbital relative to the $p$-orbital.

## Time-dependent DFT: Implications to the Electronic Structure

These geometric differences are directly reflected in the electronic structure obtained from the TD-DFT calculations. The $T_0 \rightarrow T_1$ transition involves a CT excitation from the carbazole HOMO to one of the two carbene SOMOs with $\sigma$ and $p$ characters. Because the two SOMOs have similar orbital energies, the lower-energy excitation would involve the SOMO that incurs the smaller Coulomb penalty from hosting paired electrons. Consequently, excitation preferentially populates the SOMO that is more spatially delocalized across the aryl scaffold, thereby reducing Coulomb repulsions. In the vacuum geometry, the more delocalized $p$-type SOMO serves as primary acceptor yielding a mixed $T_0 \rightarrow T_1$ transition comprising 72% HOMO-to-SOMO($p$) and 27% HOMO−1-to-SOMO+1($\sigma$) character (Fig. S13, Tables S5–S7). In the ONIOM-optimized geometry, however, torsional twisting delocalized the $\sigma$-orbital into the phenyl $\pi$-system, switching the preferred acceptor to the $\sigma$-type SOMO and yielding an almost pure (94%) HOMO-to-SOMO($\sigma$) CT transition (Fig. 1H). Thus, host-enforced conformational control directly dictates the electronic character of the emissive triplet state of BTC-$Cz_2$.

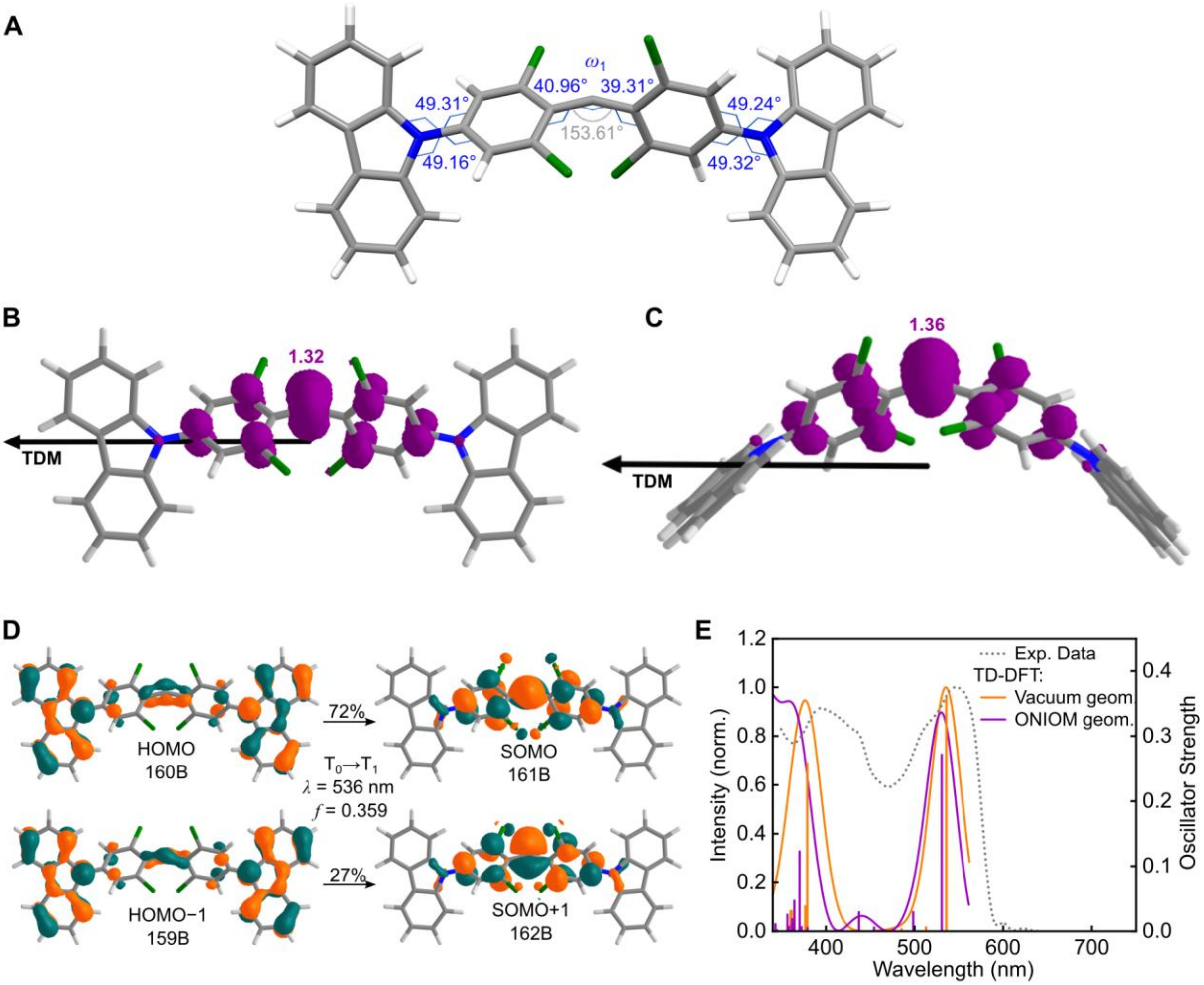

**Fig. S13.** (**A**) DFT-optimized vacuum triplet geometry of BTC-$Cz_2$ (B3LYP/def2-TZVP) including selected bond and dihedral angles. (**B**), (**C**) Spin density plots (iso value = 0.005) and the transition dipole moment (TDM) from (TD-)DFT calculations of the vacuum- and the ONIOM-optimized geometry, respectively. (**D**) Natural transition orbitals (iso value = 0.03) of the first triplet transition of the vacuum-optimized geometry. (**E**) Experimental (in frozen methylcyclohexane) and computed UV-vis absorption spectra (UB3LYP/def2-TZVP, Gaussian broadening: 40 nm at FWHM) including oscillator strengths.

**Table S5.** First five triplet excited states of $BTC\text{-}Cz_2$ at the vacuum-optimized geometry (UB3LYP/def2-TZVP/D3BJ)

```
STATE  1:  E=   0.085024 au   2.314 eV    18660.5 cm**-1 <S**2> =   2.141446 Mult 3
   159b -> 162b  :     0.263542 (c= -0.51336373)
   160b -> 161b  :     0.707306 (c=  0.84101492)

STATE  2:  E=   0.088841 au   2.417 eV    19498.2 cm**-1 <S**2> =   2.162899 Mult 3
   161a -> 167a  :     0.020771 (c=  0.14412020)
   162a -> 168a  :     0.017002 (c= -0.13039190)
   159b -> 161b  :     0.485517 (c= -0.69679061)
   160b -> 162b  :     0.456867 (c=  0.67591950)

STATE  3:  E=   0.092885 au   2.528 eV    20385.8 cm**-1 <S**2> =   2.097116 Mult 3
   159b -> 161b  :     0.477030 (c= -0.69067329)
   160b -> 162b  :     0.494623 (c= -0.70329410)

STATE  4:  E=   0.093874 au   2.554 eV    20602.9 cm**-1 <S**2> =   2.106837 Mult 3
   159b -> 162b  :     0.715212 (c=  0.84570180)
   160b -> 161b  :     0.263463 (c=  0.51328622)

STATE  5:  E=   0.098287 au   2.675 eV    21571.4 cm**-1 <S**2> =   2.149240 Mult 3
   157b -> 161b  :     0.696238 (c= -0.83440890)
   157b -> 162b  :     0.293208 (c=  0.54148730
```

ABSORPTION SPECTRUM VIA TRANSITION ELECTRIC DIPOLE MOMENTS

| Transition | Energy (eV) | Energy (cm-1) | Wavelength (nm) | fosc(D2) | D2 (au**2) | DX (au) | DY (au) | DZ (au) |
| --- | --- | --- | --- | --- | --- | --- | --- | --- |
| 0-3A -> 1-3A | 2.313613 | 18660.5 | 535.9 | 0.359473475 | 6.34188 | 2.06648 | -1.43869 | -0.04129 |
| 0-3A -> 2-3A | 2.417473 | 19498.2 | 512.9 | 0.007165876 | 0.12099 | 0.21597 | 0.27264 | -0.00417 |
| 0-3A -> 3-3A | 2.527521 | 20385.8 | 490.5 | 0.000086513 | 0.00140 | -0.03182 | 0.01960 | -0.00052 |
| 0-3A -> 4-3A | 2.554438 | 20602.9 | 485.4 | 0.004417592 | 0.07059 | -0.21855 | 0.15107 | -0.00033 |
| 0-3A -> 5-3A | 2.674512 | 21571.4 | 463.6 | 0.000043785 | 0.00067 | 0.01724 | 0.01848 | -0.00543 |

**Table S6.** First five triplet excited states of BTC-$Cz_2$ at the ONIOM-optimized geometry (UB3LYP/def2-TZVP/D3BJ)

```
STATE  1:  E=   0.085878 au      2.337 eV    18848.1 cm**-1 <S**2> =   2.136373 Mult 3
   152b -> 161b  :     0.010223 (c= -0.10111050)
   159b -> 162b  :     0.042275 (c=  0.20560938)
   160b -> 161b  :     0.923420 (c=  0.96094754)

STATE  2:  E=   0.091405 au      2.487 eV    20061.1 cm**-1 <S**2> =   2.144731 Mult 3
   162a -> 167a  :     0.016398 (c= -0.12805364)
   159b -> 161b  :     0.900296 (c=  0.94883920)
   160b -> 162b  :     0.038057 (c=  0.19508133)

STATE  3:  E=   0.099232 au      2.700 eV    21778.8 cm**-1 <S**2> =   2.148095 Mult 3
   158b -> 161b  :     0.944740 (c=  0.97197749)
   158b -> 162b  :     0.045096 (c=  0.21235802)

STATE  4:  E=   0.100224 au      2.727 eV    21996.6 cm**-1 <S**2> =   2.144230 Mult 3
   157b -> 161b  :     0.553736 (c=  0.74413463)
   157b -> 162b  :     0.038673 (c= -0.19665413)
   159b -> 161b  :     0.021640 (c=  0.14710499)
   159b -> 162b  :     0.021310 (c=  0.14597886)
   160b -> 162b  :     0.333672 (c= -0.57764385)

STATE  5:  E=   0.100288 au      2.729 eV    22010.8 cm**-1 <S**2> =   2.151200 Mult 3
   152b -> 162b  :     0.010777 (c=  0.10381095)
   157b -> 161b  :     0.369057 (c= -0.60750084)
   157b -> 162b  :     0.028117 (c=  0.16768192)
   159b -> 161b  :     0.031699 (c=  0.17804094)
   159b -> 162b  :     0.024561 (c=  0.15671974)
   160b -> 162b  :     0.500097 (c= -0.70717519)
```

ABSORPTION SPECTRUM VIA TRANSITION ELECTRIC DIPOLE MOMENTS

| Transition | Energy (eV) | Energy (cm-1) | Wavelength (nm) | fosc(D2) | D2 (au**2) | DX (au) | DY (au) | DZ (au) |
|---|---|---|---|---|---|---|---|---|
| 0-3A -> 1-3A | 2.336866 | 18848.1 | 530.6 | 0.272338593 | 4.75683 | 1.71562 | -0.06384 | -1.34514 |
| 0-3A -> 2-3A | 2.487265 | 20061.1 | 498.5 | 0.030805509 | 0.50553 | -0.07551 | -0.70698 | 0.00157 |
| 0-3A -> 3-3A | 2.700228 | 21778.8 | 459.2 | 0.000521911 | 0.00789 | 0.03453 | -0.04933 | -0.06530 |
| 0-3A -> 4-3A | 2.727233 | 21996.6 | 454.6 | 0.002759955 | 0.04131 | 0.12455 | 0.14704 | -0.06460 |
| 0-3A -> 5-3A | 2.728988 | 22010.8 | 454.3 | 0.006988812 | 0.10453 | 0.17281 | 0.23421 | -0.14077 |

## Complete Active Space Self-Consistent Field

In the following, all calculations were performed on the ONIOM-optimized triplet geometry ($C_2$-symmetry) of BTC-$Cz_2$ (see Fig. S11C). The singly occupied molecular orbitals (SOMOs) are primarily localized on the carbene center and the adjacent phenyl rings, whereas the occupied orbitals below the SOMOs and the virtual orbitals above them are predominantly localized on the carbazole moieties (Fig. S14). The triplet ground state $T_0$ is essentially single-configurational with a dominant weight of 90% (Tab. S7). The first excited triplet state $T_1$ is primarily described by the 158 → 161 (49%) and 157 → 163 (14%) transitions, corresponding to a CT excitation with partial LE (local excitation) contribution (Tab. S8). The vertical singlet-triplet gap ($\Delta E_{ST}$) between $T_0$ and $S_0$ electronic states was calculated to be $\Delta E_{ST} = 0.73$ eV, in good agreement with values reported for related diphenyl carbenes (*21*, *23*, *39*, *57*).

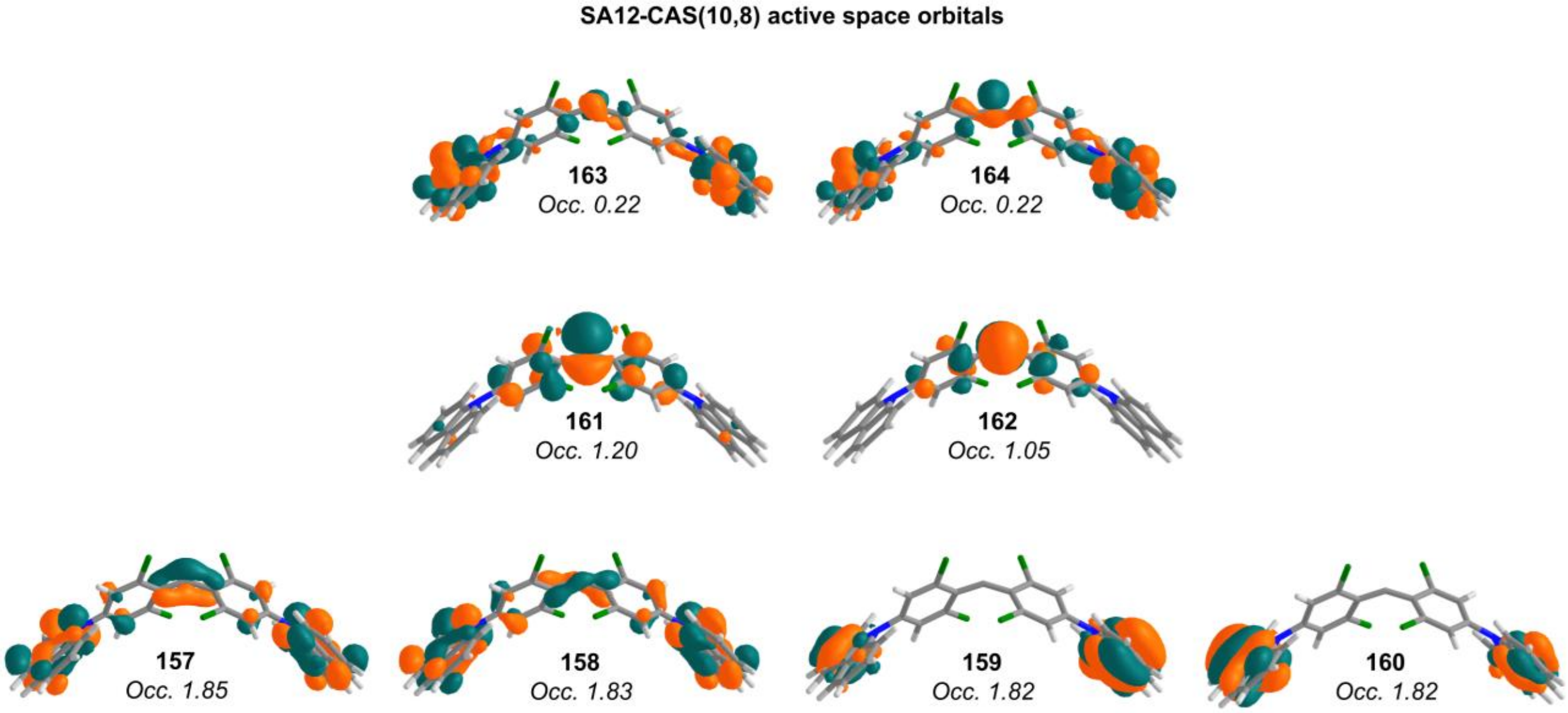

**Fig. S14.** Active space orbitals (iso value = 0.03) of BTC-$Cz_2$ computed within the SA12-CAS(10,8)/def2-TZVPP framework together with their occupancies.

**Table S7.** State structure obtained from a SA12-CAS(10,8)/QD-SC-NEVPT2/def2-TZVPP calculation including the energies and relative contributions of single configurations of the first three triplet and first four singlet roots. Configurations with contributions of less than 5% are omitted for clarity.

**CAS-SCF triplet states**

| | | | |
|---|---|---|---|
| ROOT 0: | E= -3367.05422785281962 Eh | | |
| | 0.89647 | [ 727]: | 22221100 |
| ROOT 1: | E= -3366.95058173406642 Eh (DE = 2.820 eV, 22747.7 $cm^{-1}$) | | |
| | 0.49428 | [ 606]: | 21222100 |
| | 0.14190 | [ 401]: | 12221110 |
| | 0.11090 | [ 402]: | 12221200 |
| | 0.10404 | [ 601]: | 21221101 |
| ROOT 2: | E= -3366.94542227674401 Eh (DE = 2.961 eV, 23880.1 $cm^{-1}$) | | |
| | 0.40391 | [ 405]: | 12222100 |
| | 0.15710 | [ 602]: | 21221110 |
| | 0.13102 | [ 603]: | 21221200 |
| | 0.10785 | [ 400]: | 12221101 |

**CAS-SCF singlet states**

| | | | |
|---|---|---|---|
| ROOT 0: | E= -3367.02756525156519 Eh (DE = 0.726 eV, 5851.8 $cm^{-1}$) | | |
| | 0.61296 | [ 783]: | 22222000 |
| | 0.26813 | [ 779]: | 22220200 |
| | 0.05129 | [ 780]: | 22221001 |
| ROOT 1: | E= -3367.01892997801770 Eh (DE = 0.961 eV, 7747.0 $cm^{-1}$) | | |
| | 0.89785 | [ 782]: | 22221100 |
| ROOT 2: | E= -3366.99185388732622 Eh (DE = 1.697 eV, 13689.5 $cm^{-1}$) | | |
| | 0.67154 | [ 779]: | 22220200 |
| | 0.25837 | [ 783]: | 22222000 |
| ROOT 3: | E= -3366.94853971390057 Eh (DE = 2.876 eV, 23195.9 $cm^{-1}$) | | |
| | 0.39440 | [ 426]: | 12222100 |
| | 0.15846 | [ 638]: | 21221110 |
| | 0.14406 | [ 639]: | 21221200 |
| | 0.10123 | [ 421]: | 12221101 |
| | 0.08618 | [ 777]: | 22220101 |

**Table S8.** Calculated absorption spectrum of $BTC\text{-}Cz_2$ (SA12-CAS(10,8)/QD-SC-NEVPT2/def2-TZVPP).

ABSORPTION SPECTRUM VIA TRANSITION ELECTRIC DIPOLE MOMENTS

| Transition | Energy (eV) | Energy (cm-1) | Wavelength (nm) | fosc(D2) | D2 (au**2) | DX (au) | DY (au) | DZ (au) |
|---|---|---|---|---|---|---|---|---|
| 0-3A -> 1-3A | 2.820354 | 22747.7 | 439.6 | 0.140462659 | 2.03282 | -1.42426 | -0.06483 | -0.01042 |
| 0-3A -> 2-3A | 2.960750 | 23880.1 | 418.8 | 0.017108327 | 0.23586 | 0.01887 | 0.00117 | -0.48528 |
| 0-3A -> 3-3A | 3.596451 | 29007.3 | 344.7 | 0.008337055 | 0.09462 | -0.09485 | -0.29191 | 0.02030 |
| 0-3A -> 4-3A | 3.602041 | 29052.4 | 344.2 | 0.001530928 | 0.01735 | -0.03882 | -0.11590 | -0.04906 |

## Zero Field Splitting

The Zero Field Splitting (ZFS) parameters for the triplet ground state $T_0$ and the first excited triplet state $T_1$ were calculated including contributions from both spin-spin coupling (SSC) and spin-orbit coupling (SOC) using the following spin Hamiltonian (Tab. S9):

$$\hat{H}_{ZFS} = D_x\hat{S}_x^2 + D_y\hat{S}_y^2 + D_z\hat{S}_z^2 = D\left(\hat{S}_z^2 - 1/3 \cdot S^2\right) + E\left(\hat{S}_x^2 - \hat{S}_y^2\right)$$

Following the standard traceless convention for the D tensor, the convention $|D_z| > |D_x| \geq |D_y|$ is assumed. The energies of the triplet sublevels are given by

$$E(T_x) = \frac{1}{3} \cdot D - E;\ E(T_y) = \frac{1}{3} \cdot D + E \text{ and } E(T_z) = -\frac{2}{3} \cdot D$$

The resulting ZFS tensor principal axes were transformed into the molecular coordinate frame of the BTC-$Cz_2$ geometry to visualize the orientation of the $D_x$, $D_y$ and $D_z$ tensor axes relative to the molecular structure.

**Table S9.** Calculated ZFS parameters of BTC-$Cz_2$ in the triplet ground state $T_0$ and first excited state $T_1$.

| **ZFS parameter** | $\mathbf{T_0}$ (MHz) | $\mathbf{T_1}$ (MHz) |
| --- | --- | --- |
| *D* | 16520 | -6919 |
| *E* | -526 | 320 |

## Intersystem Crossing Pathways due to Spin-Orbit Coupling

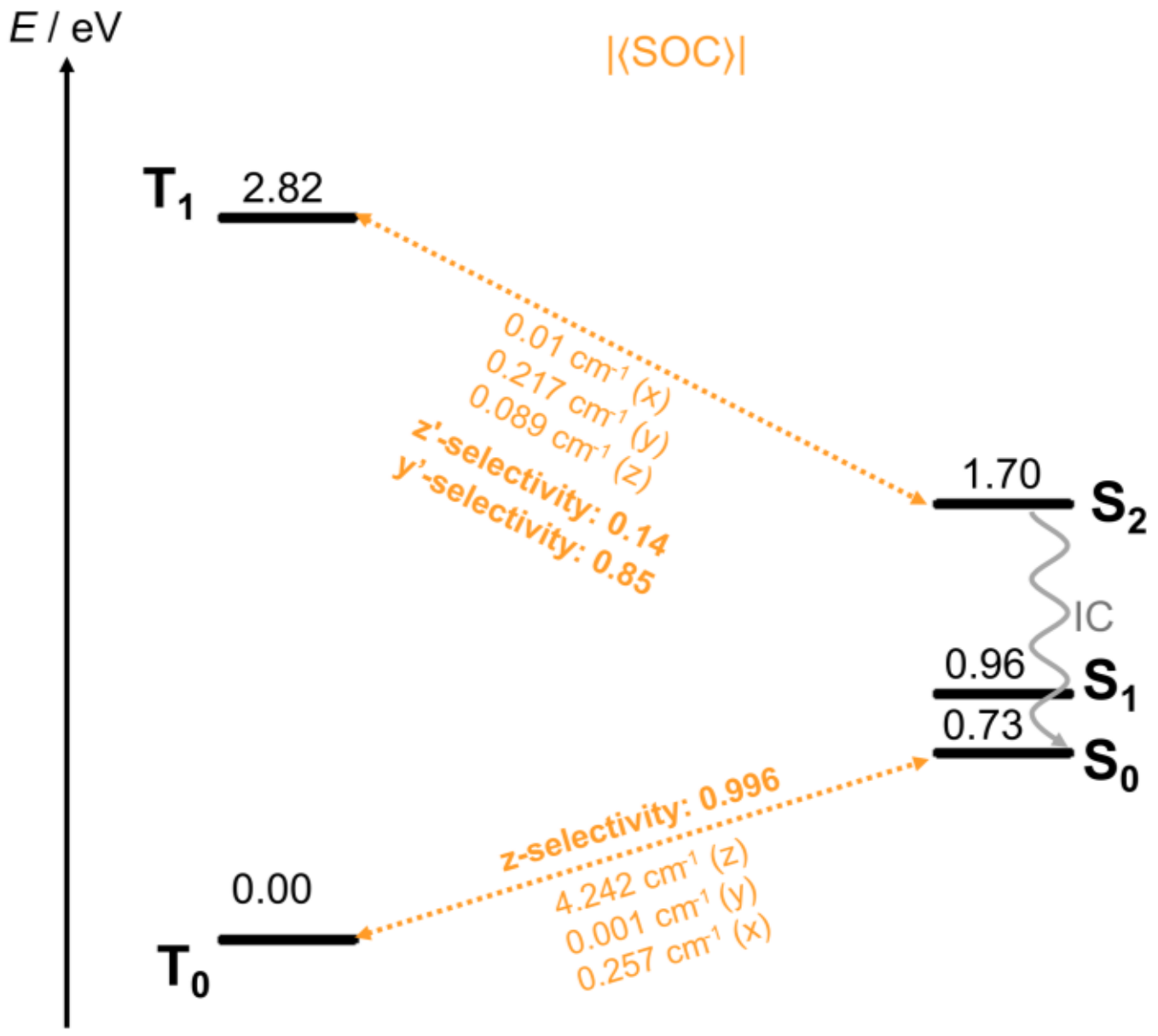

**Fig. S15.** Excited-state electronic structure and all SOC matrix elements amplitudes between energetically close lying states, i.e. T1/S2 and S0/T0, computed using SA12-CAS(10,8)/QD-SC-NEVPT2/def2-TZVPP.

Relaxation pathways of the zero-field-splitting (ZFS) triplet states for intersystem crossing (ISC) to and from singlet states are determined from calculated spin-orbit-coupling matrix elements (SOCMEs). Here, only the states that are closest in energy are considered (energy-gap law, (*58*)), that is, $T_1 \rightarrow S_2$ and $S_0 \rightarrow T_0$. In Fig. S15, the SOCMEs are first calculated in the zero-field splitting basis (x, y, z) of the electron spin. The ISC selectivity of a spin state is then given by the ratio of its squared SOCME in respect to the sum of all squared SOCMEs. These numbers are proportional to the ISC crossing rates from and to the spin states at zero field.

# Microscopy

The morphology of crystals, the photoactivation-induced absorption of carbenes in the visible and the orientation of the absorption axis were observed under a microscope using transmitted polarized light.

Crystals typically appear as needles with four distinct facets. Using 1 mol% doping levels, the photoactivation with white light of a halogen lamp results in a red coloration through absorption of the otherwise transparent crystal with a maximum opaqueness using polarized light orthogonally aligned with the long axis of the crystal (see Fig. S16). The absorption is observed through both distinct facets. This aligns well with the theoretical prediction of the carbene transition dipole moment (TDM) within the crystal ac-plane forming a ~45° angle with both axes (see Fig. S17).

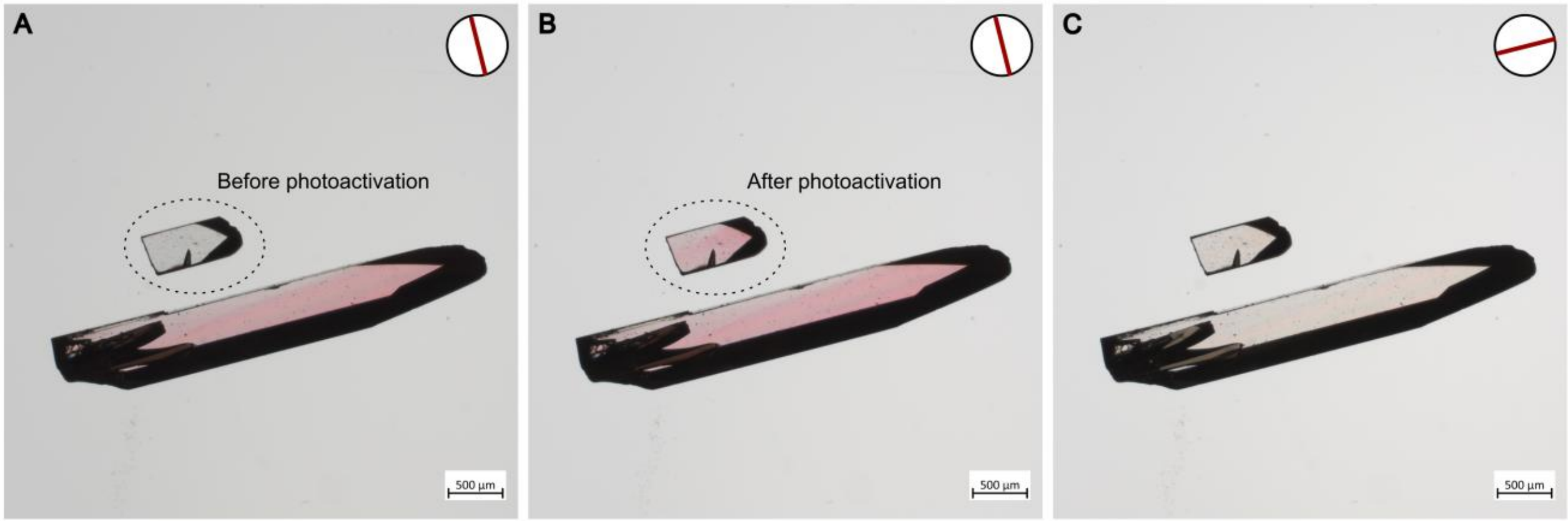

**Fig. S16.** Microscopy images of 1 mol% $N_2$-BTC-$Cz_2$ doped into the ketone host. (**A**) Comparison of a small, doped crystal before photoactivation (top) and a previously photoactivated doped crystal (bottom). (**B**) The same crystals after photoactivation. Upon activation, the color changes from transparent to red, confirming the generation of the carbene ($\lambda_{abs}$ = 547 nm) within the crystal**.** (**C**) Same crystals as in (**B**), light polarization axis rotated by 90°.

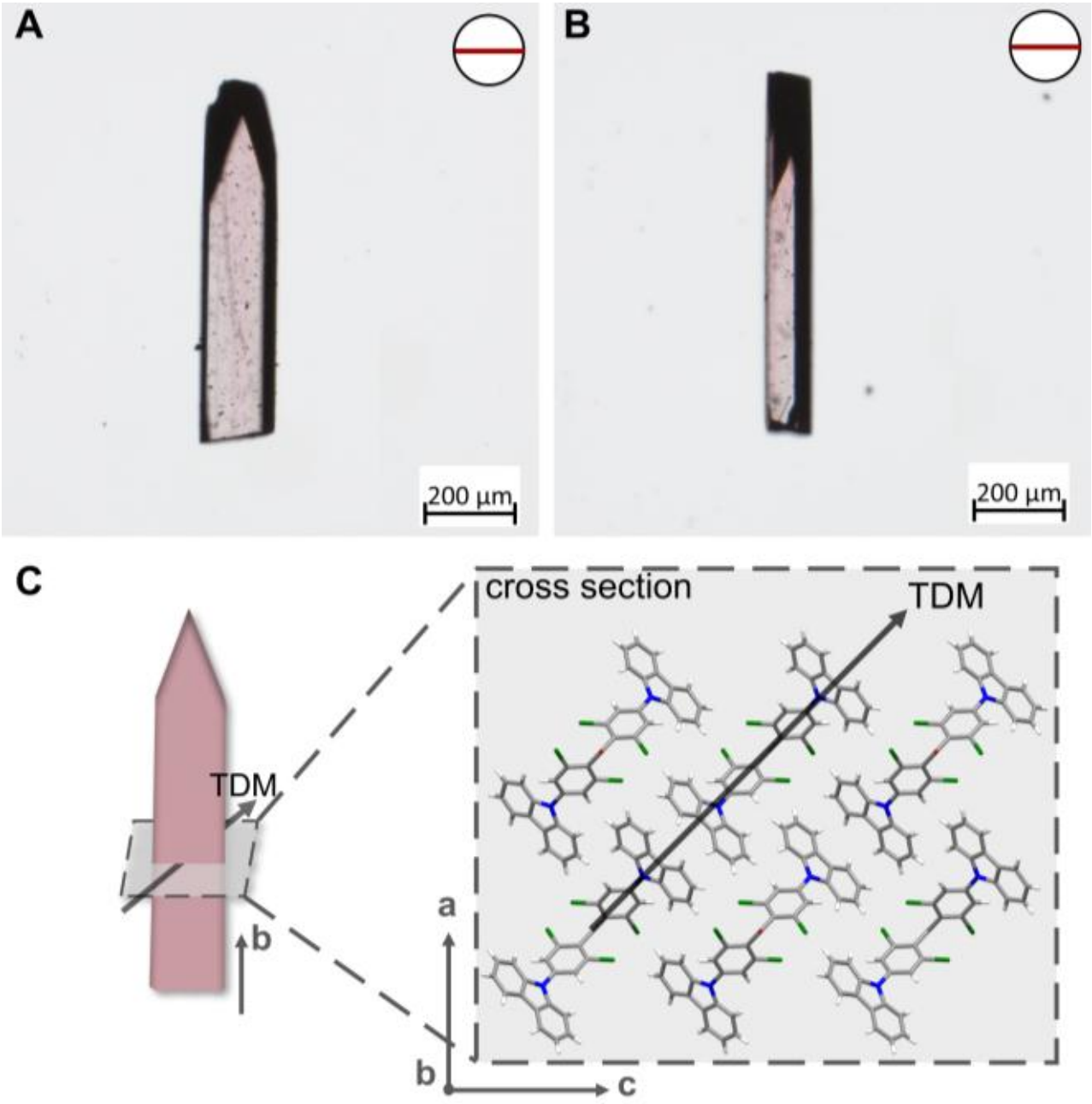

**Fig. S17.** (**A**) Front-view and (**B**) side-view (90° rotation along *b*-axis) of a 1 mol% $BTC\text{-}Cz_2$ crystal under linearly polarized light to investigate the orientation of the transition dipole moment (TDM) of $\mathbf{BTC\text{-}Cz_2}$ within the host crystal. As the coloration is preserved upon rotating the crystal along its long growth axis (*b*), the TDM is deduced to be oriented within the *ac*-plane, as illustrated in (**C**).

# Electron Paramagnetic Resonance Spectroscopy

## Continuous-Wave EPR Spectroscopy

A millimeter-sized single crystal of BTC-$Cz_2$ doped at 1 mol% into the ketone host or was mounted in a glass EPR tube. Photoactivation was conducted at 25 K through the optical window of the cryostat using a 395 nm UV lamp (Jupitertech NSP1, max. intensity of 12 W $cm^{-2}$) for a total duration of 30 seconds.

To map the angular dependence of the ZFS tensor, the crystal was rotated using a manual goniometer along its longitudinal growth axis, which aligns parallel to the intrinsic $D_y$ principal axis of the ZFS tensor. The rotation axis was oriented perpendicular to the external magnetic field ($B_0$) (see Fig. 2C). CW-spectra were recorded at 25 K in 10° steps for both the nascent and thermally annealed carbene sample. Annealing was performed at 140 K before the sample was re-cooled to 25 K. All spectroscopic acquisitions were performed at a microwave power of 15 µW (attenuations of 25 dB and 40 dB for the for nascent and the annealed sample, respectively), combined with a magnetic field modulation amplitude of 5 G at a modulation frequency of 100 kHz. The spectral positions of the angular-dependent spectra of both the nascent and the annealed sample are simulated with EasySpin (Fig. S18 and Fig. 2A) (*44*). The annealed sample can be accurately simulated using $(D, E)^{\text{annealed}}$ = (12500, -500) MHz. In contrast, the larger number of resonance lines in the nascent sample limits the accuracy of the determination of the ZFS parameters. Nevertheless, simulations using a range of $D$ and $E$ values indicate that the ZFS parameters differ only slightly from those of the annealed sample. Strikingly, thermal annealing leads to a significant reduction in the number of observed resonance lines, accompanied by a narrowing of the spectral linewidths. These observations are consistent with a matrix-assisted structural relaxation in which the nascent carbenes undergo local reorientation toward a thermodynamic minimum while remaining embedded in the host lattice. This demonstrates that, despite the single crystalline ketone matrix being more rigid and restrictive toward carbene relaxation than a solvent glass, thermal annealing still enables some degree of structural relaxation as reported for other carbenes before (*21*, *23*, *59*).

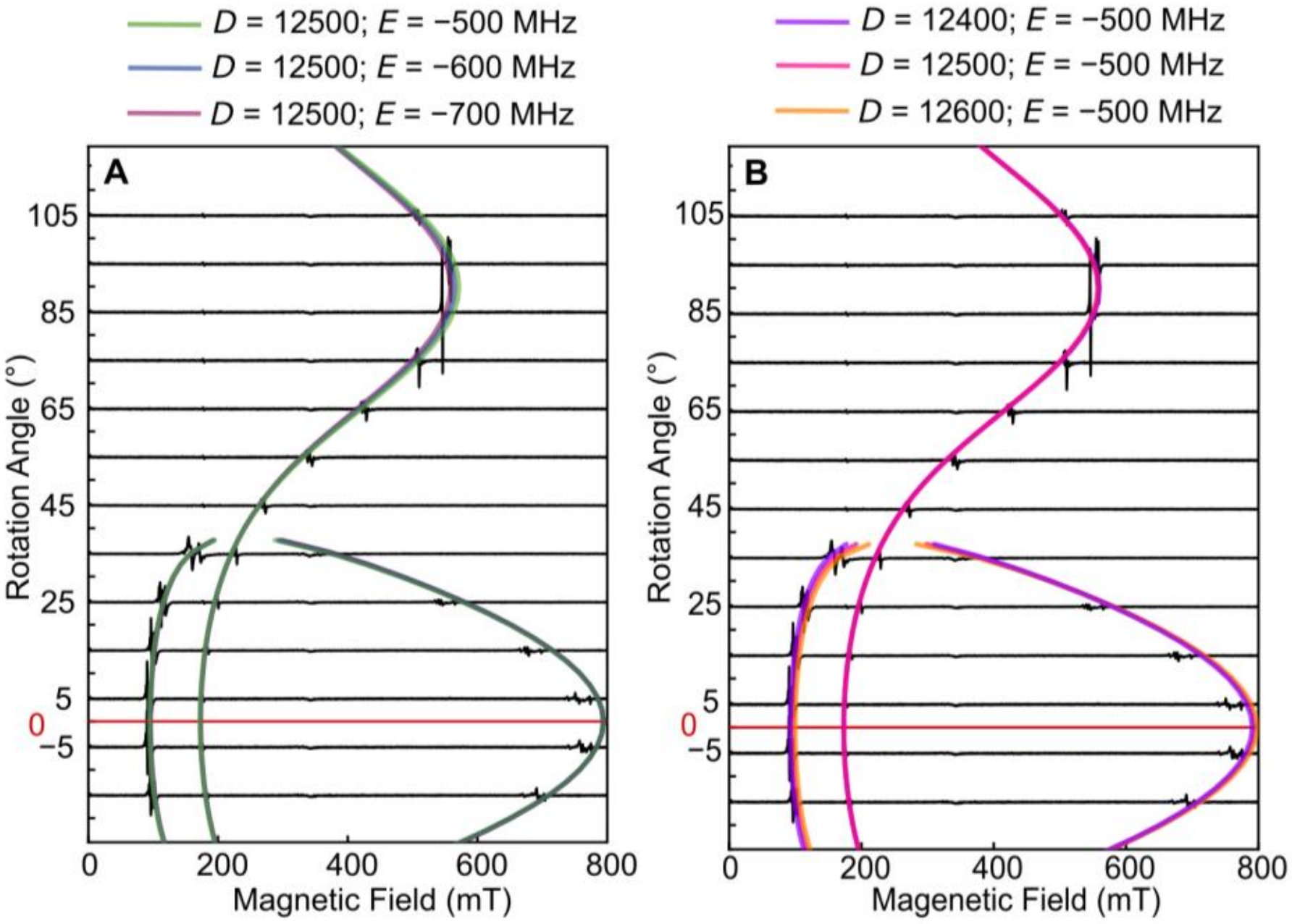

**Fig. S18.** Angular-dependent X-band CW-EPR spectra of the nascent single-crystal of 1 mol% BTC-$Cz_2$ doped into the ketone host, rotated about its $D_y$ axis, showing pronounced ZFS anisotropy and multiple resonances. The simulated plots show the simulation of the resonance transitions with different $D$ and $E$ values (left: variation of $E$; right: variation of $D$).

For comparative structural validation, a field-swept CW-EPR spectra were recorded of $BTC\text{-}Cz_2$ within a frozen matrix of methylcyclohexane/toluene (1:1, Fig. S19). A degassed solution of the precursor $N_2\text{-}BTC\text{-}Cz_2$ (200 µM) was cooled to 80 K and subjected to photoactivation through the optical window of the cryostat using a 395 nm UV lamp (Jupitertech NSP1, maximum intensity of 12 W $cm^{-2}$) for a total duration of 30 seconds. Field-swept EPR spectra were recorded at 80 K after photoactivation (nascent state) and again at 80 K after thermal annealing at 115 K for 10 minutes. All acquisitions were performed at a microwave power of 75 µW (33 dB attenuation) combined with a magnetic field modulation amplitude of 5 G at a modulation frequency of 100 kHz. Similar to the annealing process of the doped crystal sample, thermal annealing of $BTC\text{-}Cz_2$ in frozen solution induces an irreversible shift of the resonances indicating a structural change of the carbene. In analogy to other sterically congested carbenes (*60, 61*), the $z$-component exhibits a downfield shift accompanied by a pronounced change in line shape upon warming, while the $x$-and $y$-components converge, reflecting a reduction in the rhombic ZFS parameter $|E|$. The experimental spectra were fitted using EasySpin, yielding $(|D|, |E|)^{\text{nascent}} = (11487, 408)$ MHz and $(|D|, |E|)^{\text{annealed}} = (10242, 219)$ MHz. The axial ZFS parameter $|D|$ reflects dipolar interaction between the two unpaired electrons. A decrease in $|D|$ upon annealing therefore suggests a reduced spin-spin coupling, consistent with enhanced spin delocalization within the conjugated scaffold. The rhombic parameter $|E|$ describes deviation from axial symmetry and correlates with the central carbene bond angle $\theta$, where $|E|$ approaches 0 for linear carbene geometries. Thus, the decrease in $|E|$ indicates an expansion of the carbene angle. Together, the changes in $|D|$ and $|E|$ suggest structural relaxation of $BTC\text{-}Cz_2$ from a geometry initially dictated by the diazo precursor (central bond angle 126.4°, from SCXRD data) to a more carbene-like geometry (central bond angle 153.6°, from vacuum geometry predictions).

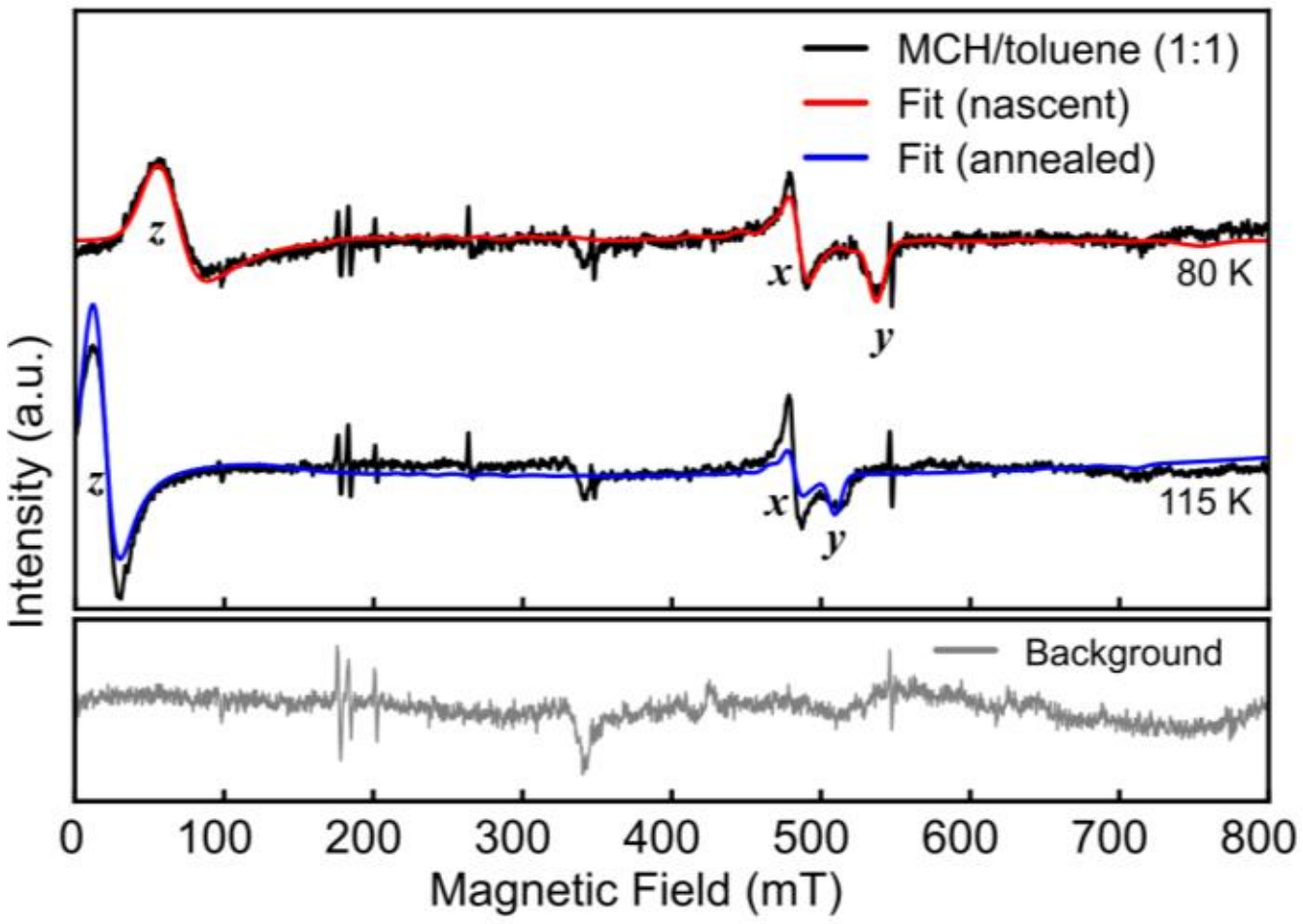

**Fig. S19.** CW-EPR spectra of $BTC\text{-}Cz_2$ in frozen MCH/toluene (1:1) recorded at 80 K before and after annealing (at 115 K for 10 min). ZFS parameters: $(|D|, |E|)^{\text{nascent}} = (11487, 408)$ MHz; $(|D|, |E|)^{\text{annealed}} = (10242, 219)$ MHz. A background spectrum was recorded to assign background signals.

## Stability Under Dark Conditions at Room Temperature Monitored by CW-EPR

A single crystal doped with 1 mol% of BTC-Cz$_2$ in the ketone host (or di([1,1’-biphenyl]-4-yl)carbene doped with 1 mol% into di([1,1’-biphenyl]-4-yl)ketone) was mounted in an encapsulation of polyvinyl alcohol (PVA) in an EPR tube, together with a P1 center enriched diamond, serving as a stable reference to correct any instrumental variations. The resonator was critically coupled to a quality factor of ~10’000 prior to each measurement. The microwave power saturation of the carbene and P1 center spectra were measured individually to determine the linear regime of absorption used for comparative measurements. As a result, the carbene spectra were recorded at a microwave power of 1.5 mW (20 dB attenuation) combined with a magnetic field modulation amplitude of 10 G at a modulation frequency of 100 kHz. The P1 spectra were recorded at a microwave power of 1.5 µW (50 dB attenuation) combined with a magnetic field modulation amplitude of 1 G at a modulation frequency of 100 kHz. The sample was stored at room temperature in the dark between measurements.

For BTC-Cz$_2$ in the ketone host, the double integral (DI) of the resonance transition at $B_0 \parallel D_x$ (at ~556 mT) was monitored over a period of 225 days. In parallel, the double integral of the transition of the P1 center was recorded (at ~347–356 mT), which remained constant throughout the measurement. All signals were measured in triplicates to determine the measurement error. The decay of the carbene signal is then given as the ratio of the mean of the DI of the carbene resonance signal to the mean of the DI of the sum of the P1 resonance signals, normalized by the first recorded ratio. The decay of the normalized signal fitted with a stretched exponential function using zero offset and weighted least squares.

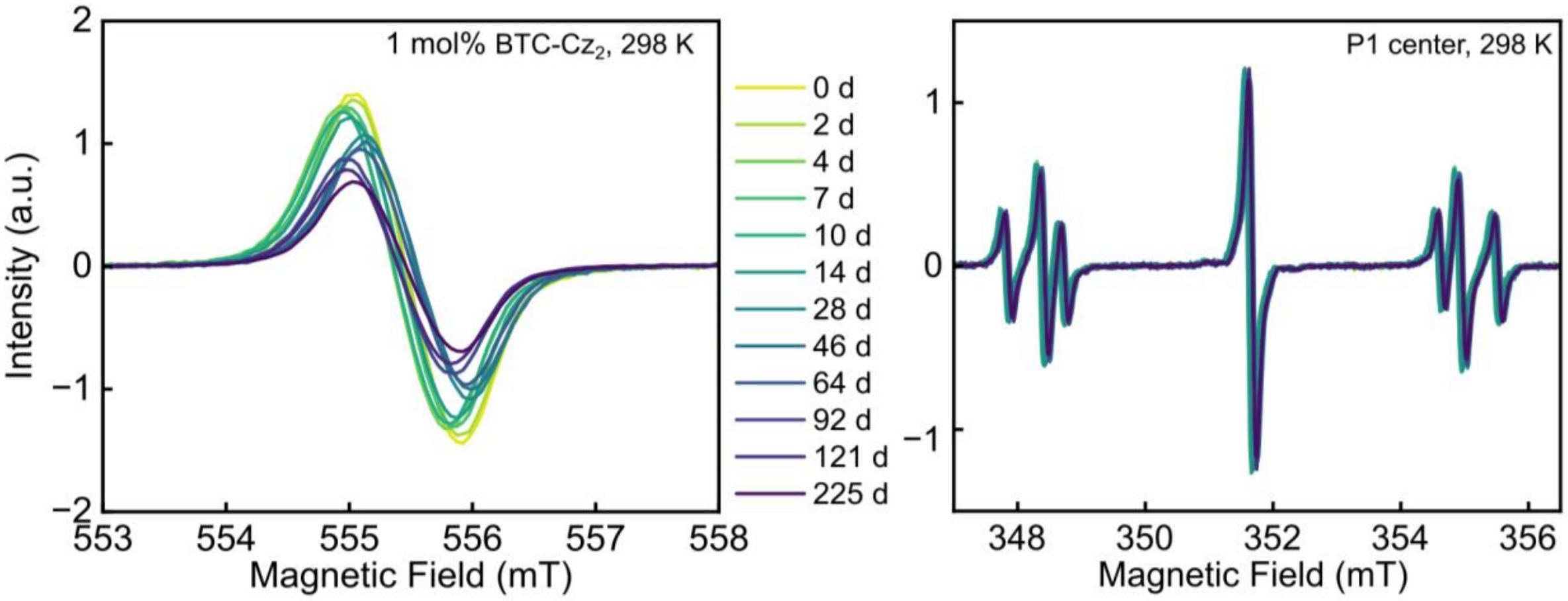

**Fig. S20.** Evolution of the signal intensity of BTC-Cz$_2$ (1 mol% in ketone host) (**A**) and a P1 center in diamond (**B**) over a period of 225 days.

Similarly, we evaluated the thermal stability of di([1,1’-biphenyl]-4-yl)carbene doped at 1 mol% into di([1,1’-biphenyl]-4-yl)ketone following photoactivation at room temperature. The DI of the resonance transition at $B_0 \parallel D_x$ (~505 mT) was monitored over a 12-day period, using the DI of the P1 center transition (~347–356 mT) as a reference (Fig. S21). After 19 hours, the initial signal intensity decreased to 67% due to thermal decomposition, whereas in the photobleaching study the signal dropped to ca. 5% over the same timeframe (see Section ‘Photostability’).

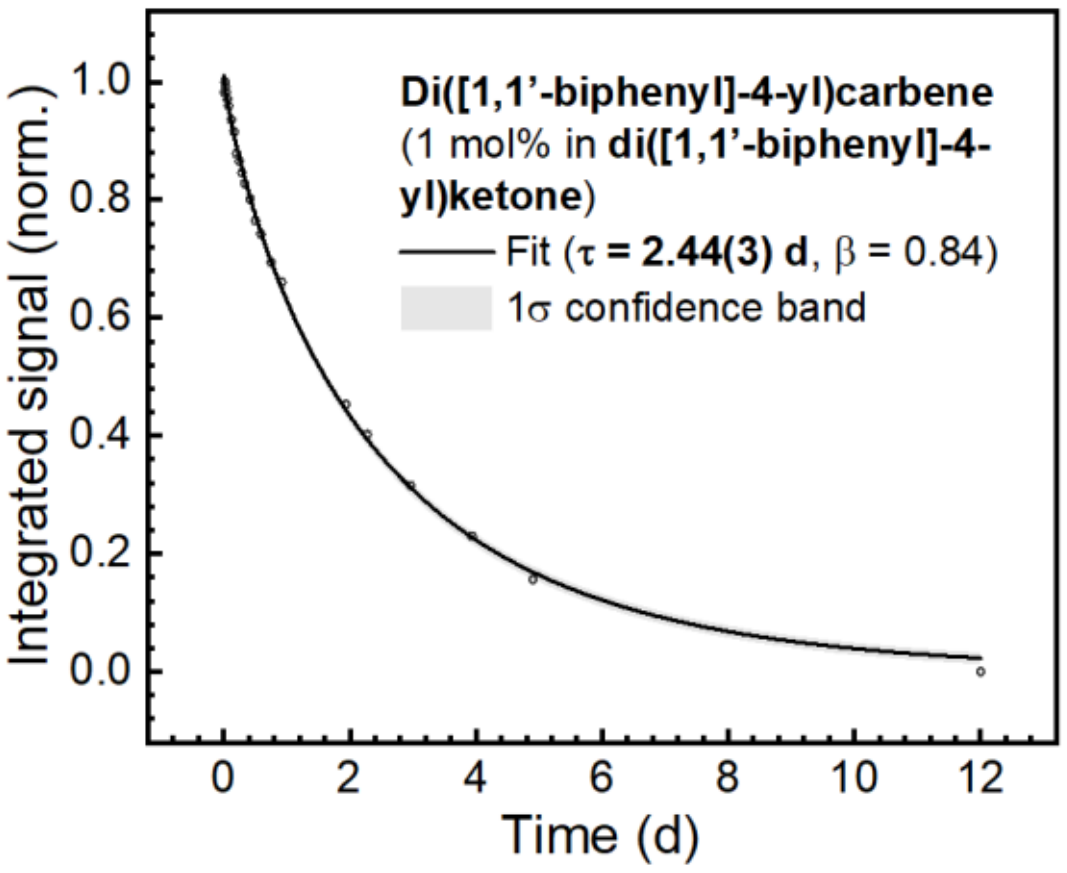

**Fig. S21.** Evolution of the DI of di([1,1’-biphenyl]-4-yl)carbene (1 mol% in di([1,1’-biphenyl]-4-yl)ketone) and a P1 center in diamond over a period of 12 days together with the stretched exponential fit and the 1σ confidence band.

# Pulsed EPR Spectroscopy

For the spin lifetime measurements, we oriented the annealed 1 mol% BTC-$Cz_2$ crystal sample closely to $B_0 \parallel D_x$ at a field of ~550 mT. A Hahn echo $T_2$ measurement at 25 K and Hahn-echo-detected inversion recovery $T_1$ measurements in a temperature range between 5 K and 50 K were performed (Fig. S22). The Hahn-echo experiment exhibits a large electron spin echo envelope modulation (ESEEM) due to the nuclear spins in proximity, which can be estimated with a $T_2$ of ~2 μs . The $T_1$ relaxation curves are found to be best fit with stretched exponential functions indicating inhomogeneity of the spin environment, and the $T_1$ increases up to 31 ms at a temperature of 5 K.

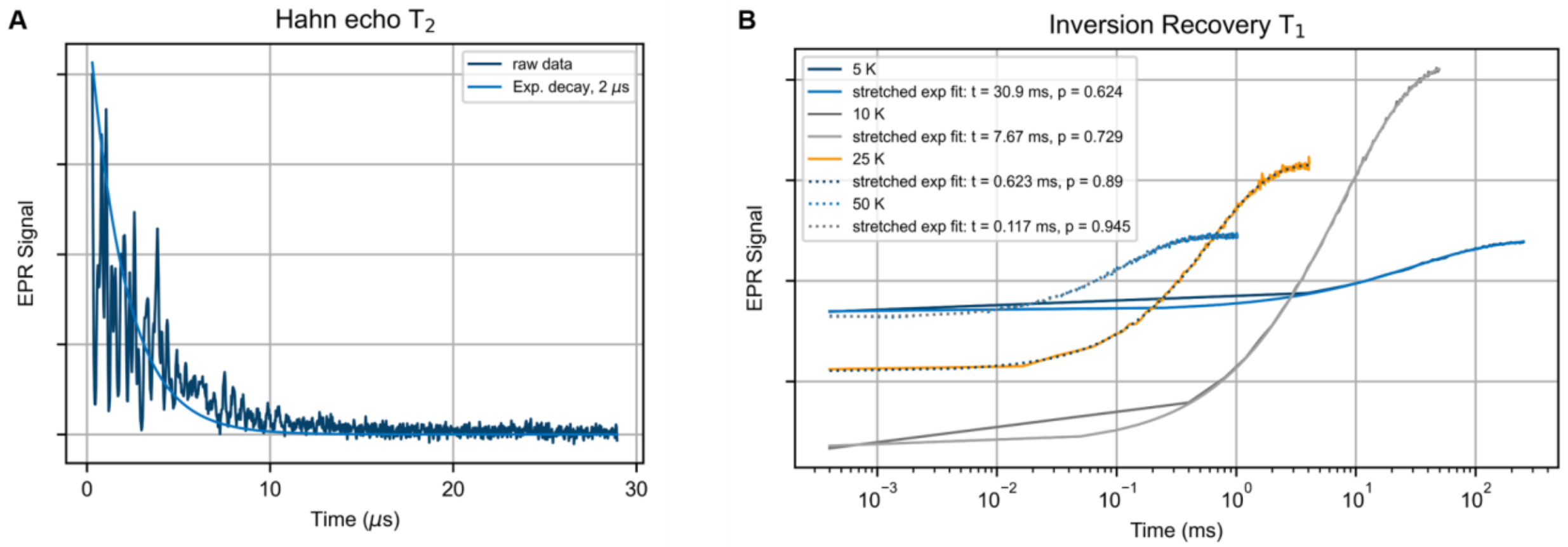

**Fig. S22.** Pulsed EPR experiments, using an annealed, 1 mol% BTC-$Cz_2$ crystal oriented with $B_0 \parallel D_x$. (**A**) The Hahn-echo $T_2$ measurement was performed at 25 K and gives a roughly estimated exponential lifetime of 2 μs. (**B**) Hahn-echo-detected inversion recovery measurements at various temperatures with a $T_1$ of 31 ms at 5 K. Fits are performed with a stretched exponential function and one can observe a temperature dependence of the exponent, which reduces from ~1 (single exponential) at 50 K to ~0.6 at 5 K.

## Confocal Microscopy and ODMR

The crystalline sample is glued onto a printed circuit board (PCB) with polyvinyl alcohol (PVA). A coplanar waveguide is printed on the PCB with a gap in its transmission line. A 25 µm thick copper wire connects the two ends of the signal line across the gap. The crystalline sample is placed right underneath the wire (see Figs. 3A, B and C). Underneath the PCB an assembly of permanent magnets can be positioned such that magnetic fields of almost any orientation and strengths of up to more than ~300 mT can be applied. A high NA microscope objective approaches the PCB from top and focuses linearly polarized light of a 520 nm laser diode onto the crystal.

For 0.5 mol% doped samples a 0.75 NA air objective is used and in the case of diluted samples for single emitter detection an oil immersion objective with NA 1.42 was used. In the latter case the whole crystal was covered with PVA to prevent any interaction of the immersion oil with the crystalline matrix, the $\text{BTC-Cz}_2$ molecules or their precursors. Fluorescence light is collected by the same objective and then separated from laser light by a dichroic mirror that transmits light with wavelengths longer than 550 nm and reflects otherwise. Fluorescence is further focused through a pinhole to reject any light not originating from the laser focus. The remaining fluorescence can then be either detected by a spectrometer after filtering any residual laser light with a 550 nm longpass or it can be directed onto a single photon counting module (SPCM) after being filtered by linear polarization and wavelength. Two different spectral filters have been applied. For the 0.5 mol% doped samples a 550 nm longpass was used and for single emitter detection (1 ppb dopant rate) a 600/50 nm bandpass was used.

The laser power entering the microscope objective ranged from 2 µW to 200 µW. For highly doped samples (0.5 mol%) and laser powers of more than about 2 µW additional neutral density filters were placed in front of the SPCM to avoid saturation or damage. The light intensity in the laser focus using the 0.75 NA objective and 2 µW of laser power is on the order of 1 kW $\text{cm}^{-2}$.

For image acquisition the objective, and hence the laser focus, is scanned across the sample in the range of 0 to 200 µm in both lateral axes by a piezo scanner. At each focus location the fluorescence intensity is recorded and can be displayed as in Figs. 3C and 4D, E. The linear polarization of the excitation laser is set perpendicular to the long axis of the crystal “needle” displayed in Fig. 3B. The same polarization is transmitted by the linear polarizer in the detection path. With this setting maximum fluorescence intensity is achieved because in this case the projection of the optical transition dipole moment (TDM) into the imaging plane is parallel to the polarizers’ settings (see Fig. S17).

In optically detected magnetic resonance (ODMR) experiments microwave signals in a frequency range from a few MHz up to almost 13 GHz are amplified and sent through the coplanar waveguide and wire on the PCB, where the associated oscillating currents create oscillating magnetic fields ($B_1$) at the location of the carbene molecules. The closer the investigated spins are to the wire, the stronger the $B_1$ fields are. For amplification three different amplifiers were used depending on the exact frequency range (5–500 MHz (“Amplifier 1” in Fig. 4A), 0.6–4.2 GHz (“Amplifier 2” in Fig. 4A), 2–18 GHz for spectra in Fig. 3D). Microwave and laser can be pulsed down to ns timescales and fluorescence photons are captured on the same timescale.

The permanent magnet displayed in Fig. 3A can be translated using manual micrometer screws and rotated using a motorized rotation stage. For the measurement displayed in Fig. 3F the magnet was shifted close to the setup (z-direction) reaching a field strength of about 300 mT. Next, the fluorescence was maximized by rotating the magnet and slightly adjusting x-position. Starting from this setting three full rotations of the magnet were performed while recording the fluorescence level. The breakdown of fluorescence occurs due to mixing of spin states mainly in the excited state triplet. The mixing induces transitions between long-lived (small ISC rate) and short-lived (fast ISC rate) spin states, therefore, offering additional non-radiative decay channels in particular for the long-lived states and reducing the overall fluorescence.

For the fluorescence time trace in Fig. 3G the magnet was rotated such that the field direction is roughly perpendicular to the long axis of the crystal “needle”, hence, in the x-z-plane of the molecules’

ZFS tensor. Shifting the magnet in x-direction then allows alignment of the field with the z-axis of the ZFS tensor. In an iterative process the magnet is slowly moved closer to the PCB and the fluorescence is maximized by slightly adjusting rotation and x-position of the magnet. At some point a small scan of the magnet in z-direction yields a dip in fluorescence, which is the dip in Fig. 3G. Eventually, for preparing the time trace the magnet is first retracted to position 0 mm. Then the time trace is started, and the magnet is manually moved towards the PCB by 10 mm and in the end the time trace is stopped. Afterwards, the magnet is retracted step by step down to −2.5mm and at each step an excited-state ODMR spectrum is recorded (see Fig. 4B and descriptions below). Each spectrum is displayed as $\Delta PL/PL$, hence all fluorescence values of the spectrum are divided by the baseline value and finally 1 is subtracted. Therefore, the dip in the fluorescence timetrace of Fig. 3G cannot be visible in Fig. 4B.

# Photoactivation and Photostability

The following study is performed with a highly doped crystal (0.5 mol%). In confocal microscopy experiments the 520 nm laser light is used for photoactivation of $BTC\text{-}Cz_2$ molecules and for fluorescence excitation. Hence, when parking the laser focus on a pristine spot of the crystal, the fluorescence starts at a low level and with increasing amounts of photoactivated $BTC\text{-}Cz_2$ molecules the fluorescence level rises. When the reservoir of $BTC\text{-}Cz_2$ precursors at a certain location depletes the fluorescence level reaches a maximum and eventually photobleaching leads to a decrease of the fluorescence level. Fig. S23A shows such fluorescence time traces for different laser powers. For each trace the laser focus is moved to a new location on the sample. Fig. S23B shows the dependence of maximum fluorescence level of each time trace for different laser powers. Where possible the rise, maximum and fall times ($t_{rise}$, $t_{max}$, $t_{fall}$) of the fluorescence time traces are extracted and in Fig. S23C their inverse values are plotted vs. laser power ($L$). A power law ($1/t = a \cdot L^p$) is fit to the data.

For the rise time related curve, we find an exponent $p_{rise}=1.3(1)$ and for maximum and fall times we find values of $p_{max}=1.8(2)$ and $p_{fall}=1.7(1)$. While $p_{rise}$ is closer to 1, which suggests a single-photon process for activation, $p_{max}$ and $p_{fall}$ are much closer to 2, suggesting a two-photon process. Hence, a reduction of laser intensity by a factor of two reduces the fluorescence likewise but increases the lifetime of $BTC\text{-}Cz_2$ under illumination by a factor of 4 etc.

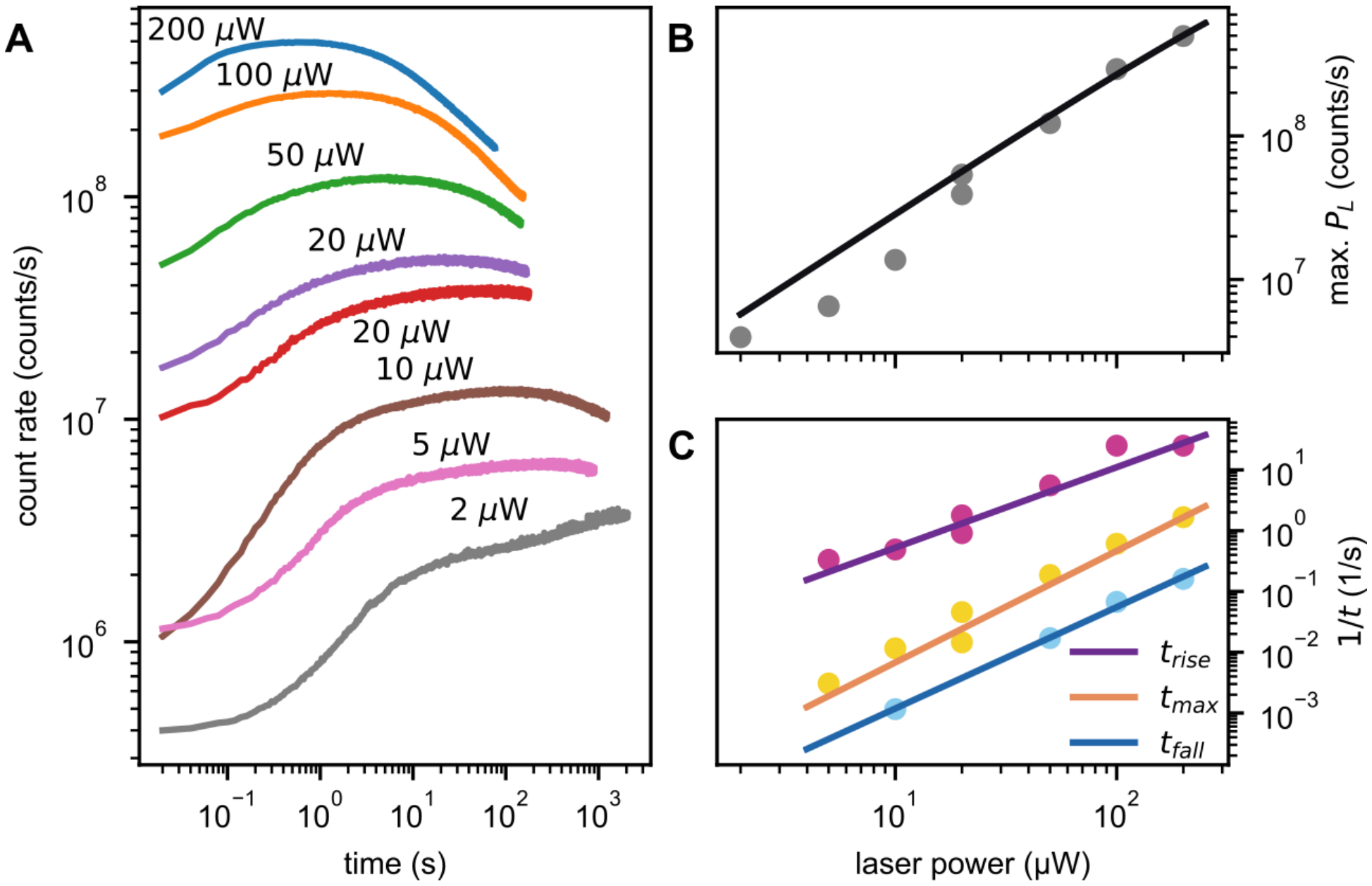

**Fig. S23.** (**A**) Fluorescence time traces for illumination of pristine spots of the sample showing rise and fall of fluorescence count rates due to photoactivation and bleaching of $BTC\text{-}Cz_2$ molecules. The applied laser power is indicated at each curve. (**B**) Extracted maximum count rate from **A** plotted vs. applied laser power. The fit of a saturation curve shows a linear increase of count rate with laser power. (**C**) Inverse values of extracted rise, maximum and fall times of the fluorescence time traces in **A** plotted vs. applied laser power. Power law curves ($1/t = a \cdot L^p$) are fit to the data. For the rates of rise, maximum and fall the powers are $p$ = 1.3(1), 1.8(2) and 1.7(1), respectively.

After many such experiments at multiple locations of the crystalline sample a laser-scanning confocal fluorescence microscopy scan has been acquired (see Fig. 3C). Many donut-like features are observable where fluorescence is high except for the center of the donut. While the carbene molecules have already been bleached due to the high laser intensity and long dwell time at the laser focus, in the outskirts of the laser beam the intensity has just been high enough to photoactivate $BTC\text{-}Cz_2$ molecules but not to bleach them. Due to the fast photo-degradation at higher laser illumination intensities, the acquisition of saturation curves for single emitters was not possible.

## Optically Detected Magnetic Resonance Measurements

To measure ODMR microwave and laser can be switched on either simultaneously or in an interleaved fashion. When aiming at purely ground-state spin manipulation, the latter method is used. After a laser pulse and a waiting time of 100 ns a microwave (mw) sequence comprising one or multiple pulses is switched on. Once the microwave sequence is finished, a laser pulse starts and the invoked fluorescence is recorded. The fluorescence response then depends on the action of the preceding microwave sequence. In Fig. 3D three ODMR resonances are visible. For the two lower frequency resonances a single mw $\pi$-pulse per mw sequence is applied. The frequency of that pulse is incremented to yield the spectral response. For the highest frequency resonance, the mw sequence comprises three pulses. The first and last pulses are $\pi$-pulses resonant to the spin transition at 11.664 GHz and the frequency of the central $\pi$-pulse is incremented in the spectral range around the 12.611 GHz resonance.

The inset of Fig. 3D shows the Rabi oscillation of the spin on transition XY. To this end the mw sequence is again a single mw pulse on resonance with the lowest resonance frequency and with variable duration to stop the spin rotation after varying times and thus sample the Rabi oscillation. From the Rabi oscillation the proper duration of a $\pi$-pulse can be derived.

Fig. 3E depicts measurements to determine spin lifetimes $T_1$, $T_2$ (Hahn echo) and $T_2^*$ (Ramsey oscillations). Each of the three measurements results from the difference of two data sets with inverted spin states. For example, the $T_1$ measurement consists of one dataset where the separation $\tau$ of two adjacent laser pulses is increased with no mw pulses and one set with a final $\pi$ pulse right before each laser pulse. For the Ramsey measurement the mw sequence consists of two $\pi/2$-pulses with separation $\tau$. The two associated datasets differ by the microwave phase (0° and 180°) of the final $\pi/2$-pulse. In an analogous fashion the Hahn echo measurement consists of the mw sequence $\pi/2 - \tau/2 - \pi - \tau/2 - \pi/2$. Again, the two associated datasets differ by the microwave phase (0° and 180°) of the final $\pi/2$-pulse.

## Laser Power Dependence of Ground State ODMR Contrast

A necessary condition to optically detect spin resonances in the ground state is the optical creation of spin polarization in the ground state and its swift optical detection before it decays. In between optical initialization and detection the spin polarization might then be altered, for example by means of suitable microwave fields yielding an optical response. Hence, two optical excitation events on the same molecule that initialize and readout the spin state need to happen on the timescale of $T_1$ or faster. Therefore, the contrast of ODMR signals should rise with increasing laser intensity until the above condition is well met.

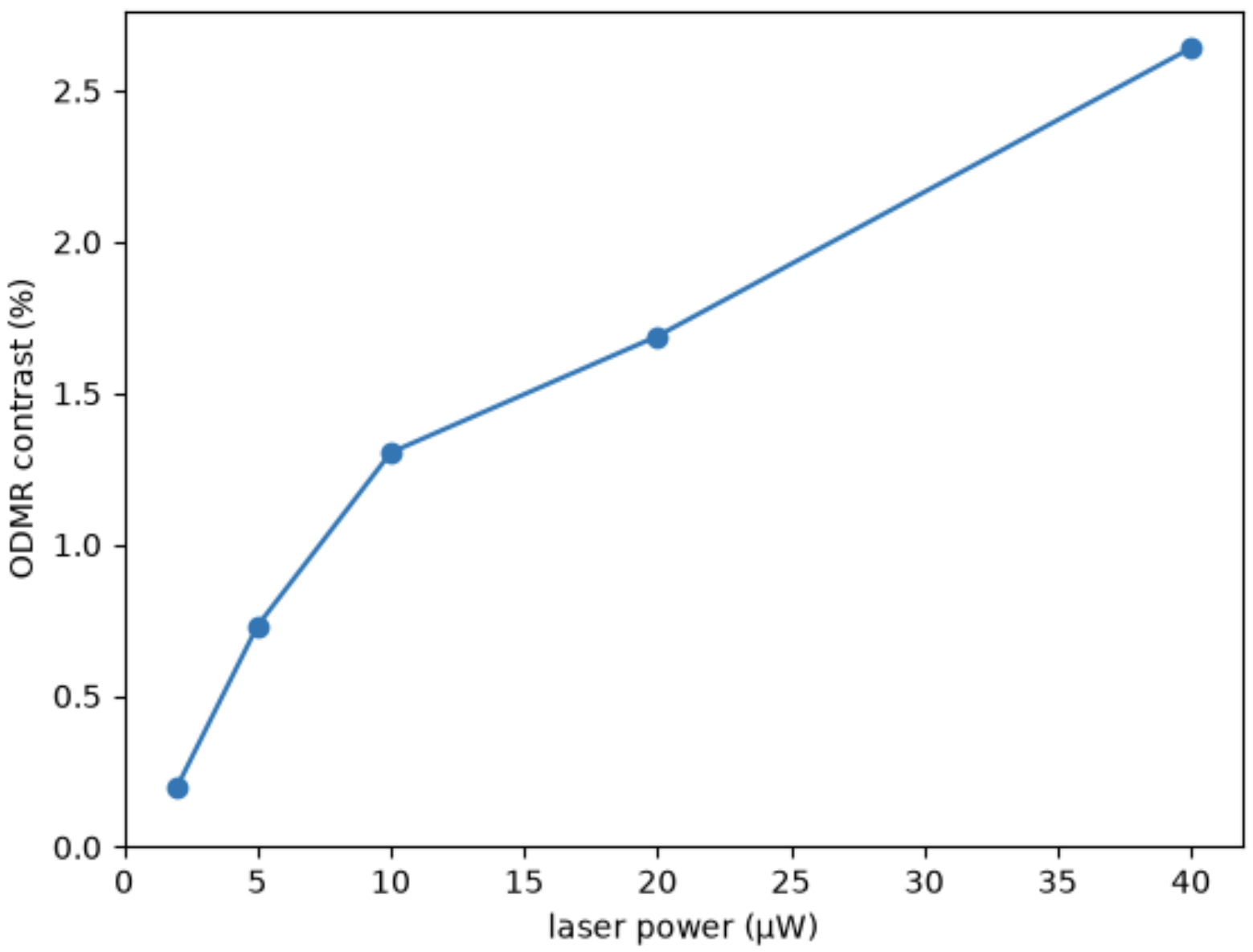

**Fig. S24.** ODMR contrast vs. laser power for ground-state spin transition XY. Rabi oscillations were performed on the XY transition for different laser powers. The oscillation was fitted with an exponentially decaying sine function and the double amplitude was extracted and plotted as ODMR contrast.

In Fig. S24 the dependence of ODMR contrast on laser power is depicted. Increasing laser power starting from small values (2 µW) the ODMR contrast quickly rises and then starts saturating around 40 µW. Most of the ground-state ODMR experiments of this study were conducted with laser powers around 40 µW because this seemed to be a good trade-off between decent ODMR contrast and not too fast bleaching of the molecules. At 40 µW of laser power the estimated optical excitation rate is at least on the order of $1/T_1$ where $T_1$ is the ground-state spin lifetime (i.e. 0.5 MHz). At these laser powers the emitters are far from saturation (see Fig. S23B), we conclude that at 2 µW, the power at which excited-state ODMR was performed, the optical excitation rate is at least on the order of 0.5 MHz / 20 = 25 kHz.

## Investigating Ground-State ODMR Effect

Here we describe a simple model to analyze the origin of the ODMR effect for the $BTC\text{-}Cz_2$ molecules. Their ground state triplet consists of states X, Y and Z that are almost equally populated in thermal equilibrium at room temperature. Optical spin polarization *a priori* leads to different populations $P_\mathrm{X}, P_\mathrm{Y}$ and $P_\mathrm{Z}$ with

$$0 \leq P_i \leq 1 \text{ and } \sum_{i=\mathrm{X,Y,Z}} P_i = 1. \tag{1}$$

Each of states X, Y, Z *a priori* is optically excited into a different combination of the first excited triplet states X’, Y’ and Z’ associated with different fluorescence rates $R_\mathrm{X}$, $R_\mathrm{Y}$ and $R_\mathrm{Z}$. According to quantum chemical calculations, optical transitions are spin-preserving like X→X’, Y→Y’, Z→Z’. The total fluorescence rate of the optically initialized spin state is then

$$r_0 = \sum_{i=\mathrm{X,Y,Z}} P_i \cdot R_i. \tag{2}$$

Using microwave $\pi$-pulses on spin transitions ZY and ZX all permutations $k$ of populations $P_\mathrm{X}, P_\mathrm{Y}$ and $P_\mathrm{Z}$ onto states X, Y and Z (and therefore fluorescence rates $R_\mathrm{X}$, $R_\mathrm{Y}$ and $R_\mathrm{Z}$, see Tab. S10) have been prepared and their fluorescence rates

$$r_k = \sum_{i=\mathrm{X,Y,Z}} A_{ki}\, P_i\, , k \in \{0, 1, .., 5\} \tag{3}$$

have been measured. The results are shown in Fig. S25.

**Table S10.** displays all permutations $k$ of redistribution of laser-induced spin state populations $P_\mathrm{X}$, $P_\mathrm{Y}$ and $P_\mathrm{Z}$ onto fluorescence rates $R_\mathrm{X}$, $R_\mathrm{Y}$ and $R_\mathrm{Z}$ by means of different pulse sequences consisting of an initial spin polarizing laser pulse L, up to three $\pi$-pulses on spin transitions ZX and ZY, and a final readout laser L that yields the fluorescence levels displayed in Fig. S25. The matrix $A_{ki}$ of equation (3) is displayed as the three rightmost columns in this table.

| **Permutation** $k$ | **Pulse Sequence** | $P_\mathrm{X}$ | $P_\mathrm{Y}$ | $P_\mathrm{Z}$ |
| --- | --- | --- | --- | --- |
| 0 | L - - - L | $R_\mathrm{X}$ | $R_\mathrm{Y}$ | $R_\mathrm{Z}$ |
| 1 | L $\pi_\mathrm{ZY}$ - - L | $R_\mathrm{X}$ | $R_\mathrm{Z}$ | $R_\mathrm{Y}$ |
| 2 | L $\pi_\mathrm{ZX}$ - - L | $R_\mathrm{Z}$ | $R_\mathrm{Y}$ | $R_\mathrm{X}$ |
| 3 | L $\pi_\mathrm{ZY}$ $\pi_\mathrm{ZX}$ - L | $R_\mathrm{Z}$ | $R_\mathrm{X}$ | $R_\mathrm{Y}$ |
| 4 | L $\pi_\mathrm{ZX}$ $\pi_\mathrm{ZY}$ - L | $R_\mathrm{Y}$ | $R_\mathrm{Z}$ | $R_\mathrm{X}$ |
| 5 | L $\pi_\mathrm{ZX}$ $\pi_\mathrm{ZY}$ $\pi_\mathrm{ZX}$ L | $R_\mathrm{Y}$ | $R_\mathrm{X}$ | $R_\mathrm{Z}$ |

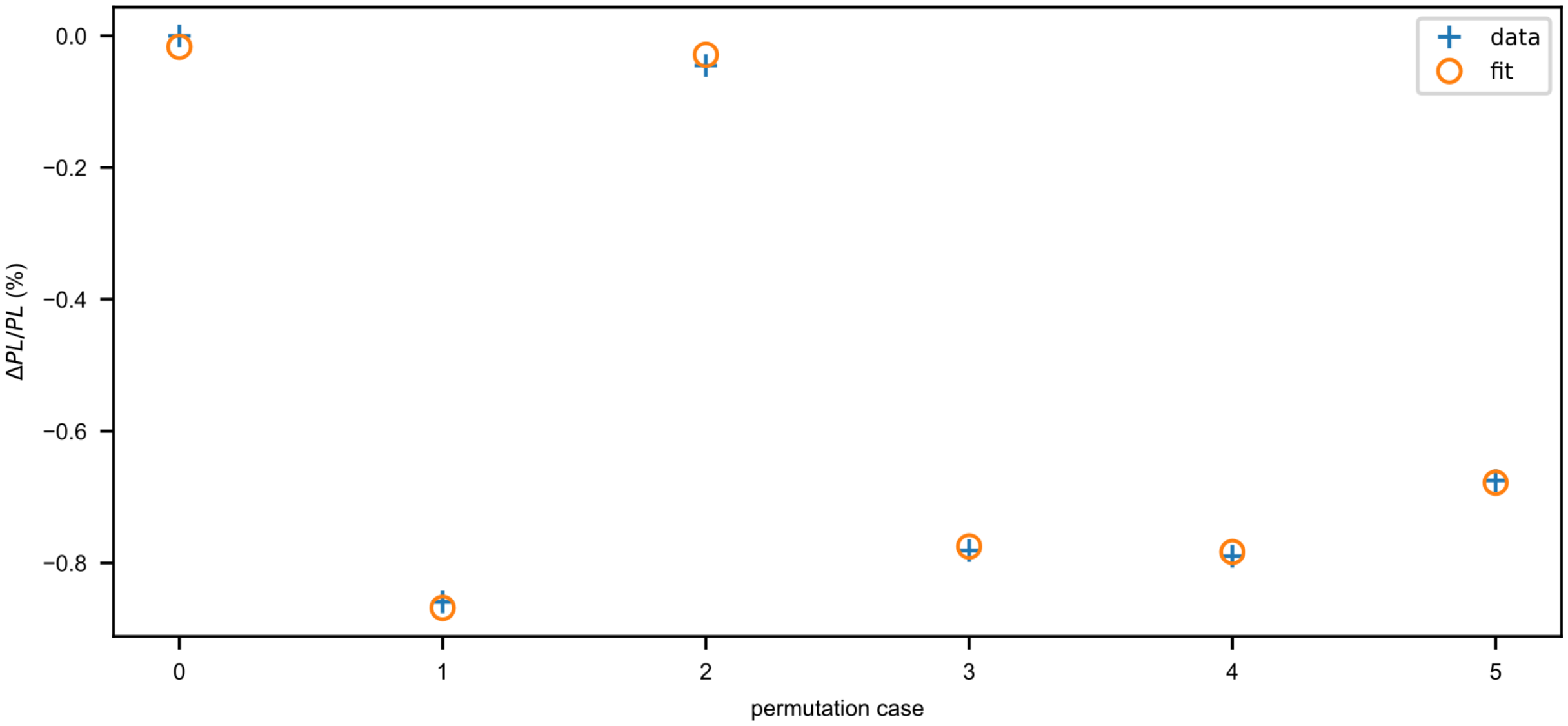

**Fig. S25.** Laser-induced spin polarization and its readout yields a reference level of fluorescence (permutation case 0). Different permutations (1..5) of the induced spin polarization onto spin states are achieved by microwave pulse sequences (see Tab. S10) and then read out by a laser pulse. The associated different fluorescence levels ($r_0..r_5$) are shown on the vertical axis. The fitted values result from best solutions to equations (1) and (3).

The fits to the data can be realized by many combinations of values for $P_X$, $P_Y$, $P_Z$ and $R_X$, $R_Y$, $R_Z$. For example, the populations have a dependence as displayed in Fig. S26, which suggests that $P_X$ and $P_Z$ each are less than equally populated if $P_Y$ is more populated than equal and vice versa. There is a gap around equal population where the measurement values $r_k$ cannot be reproduced well. The dependence of rates and populations is displayed in Fig. S27.

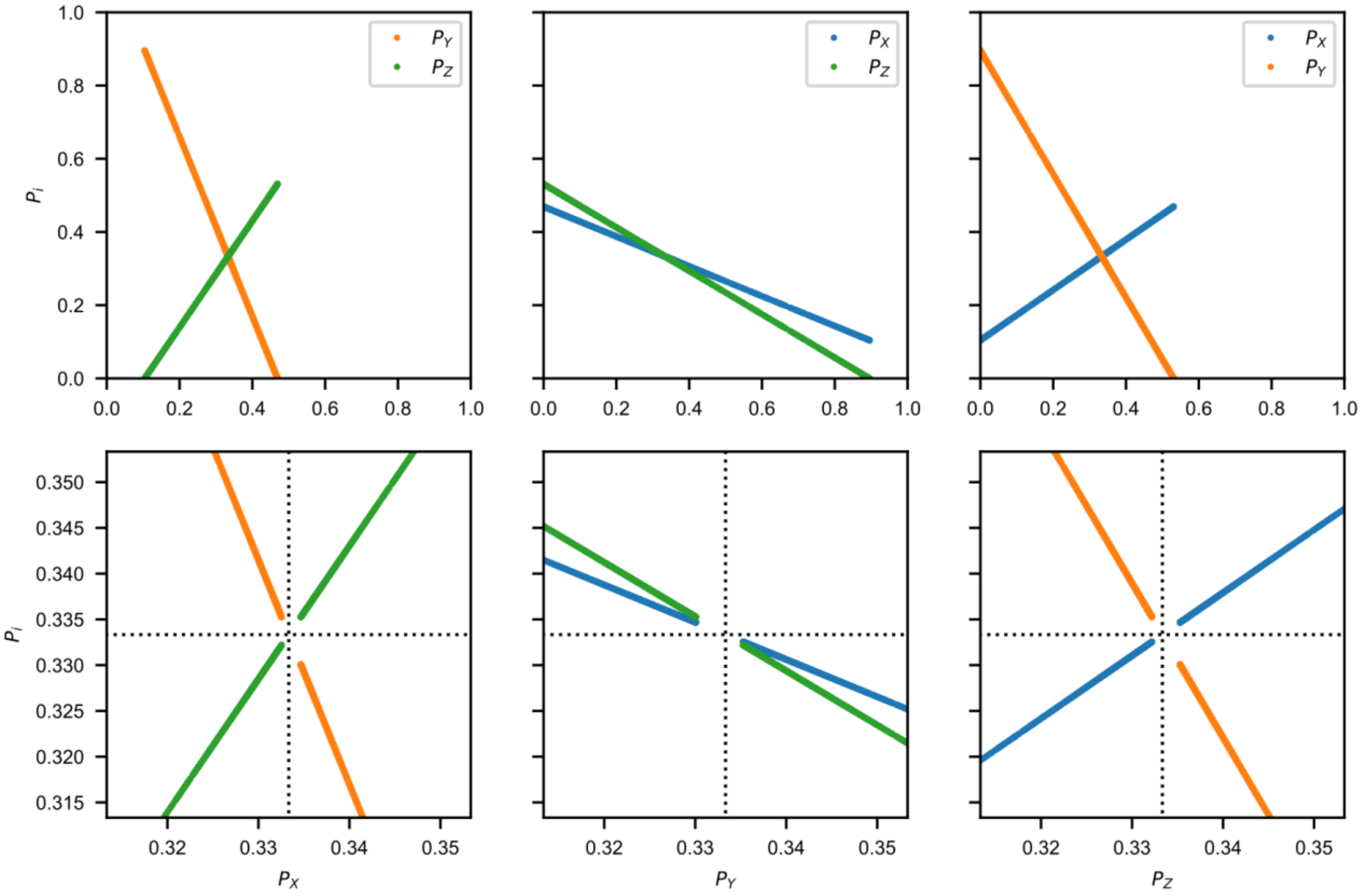

**Fig. S26.** These graphs show combinations of laser induced polarizations $P_i$ that obey equations (1) and (3) and yield the $r_k$ values displayed in Fig. S25.

It suggests that for populations closer to equilibrium the rates have to deviate stronger from 1, which is intuitive because then smaller population differences need to be compensated by larger variations of the rates $R_i$ to reproduce the same signal strengths. Also, we see that any population larger than equilibrium requires a larger fluorescence rate than if it were smaller than equilibrium. Combining the results shown in Fig. S26 and S27 one class of exemplary solutions is the preferential depletion of state Y (i.e. $P_Y < ⅓$), which yields $P_Z \gtrapprox P_X > ⅓$, $R_Y < 1$ and $R_Z \gtrapprox R_X > 1$. The other class of solutions is the preferential population of state Y (i.e. $P_Y > ⅓$), which yields $P_Z \lessapprox P_X < ⅓$, $R_Y > 1$ and $R_X \lessapprox R_Z < 1$. Also, in Fig. S27 the gap is visible and an explanation for it. Within the gap some of the rates would have to become negative.

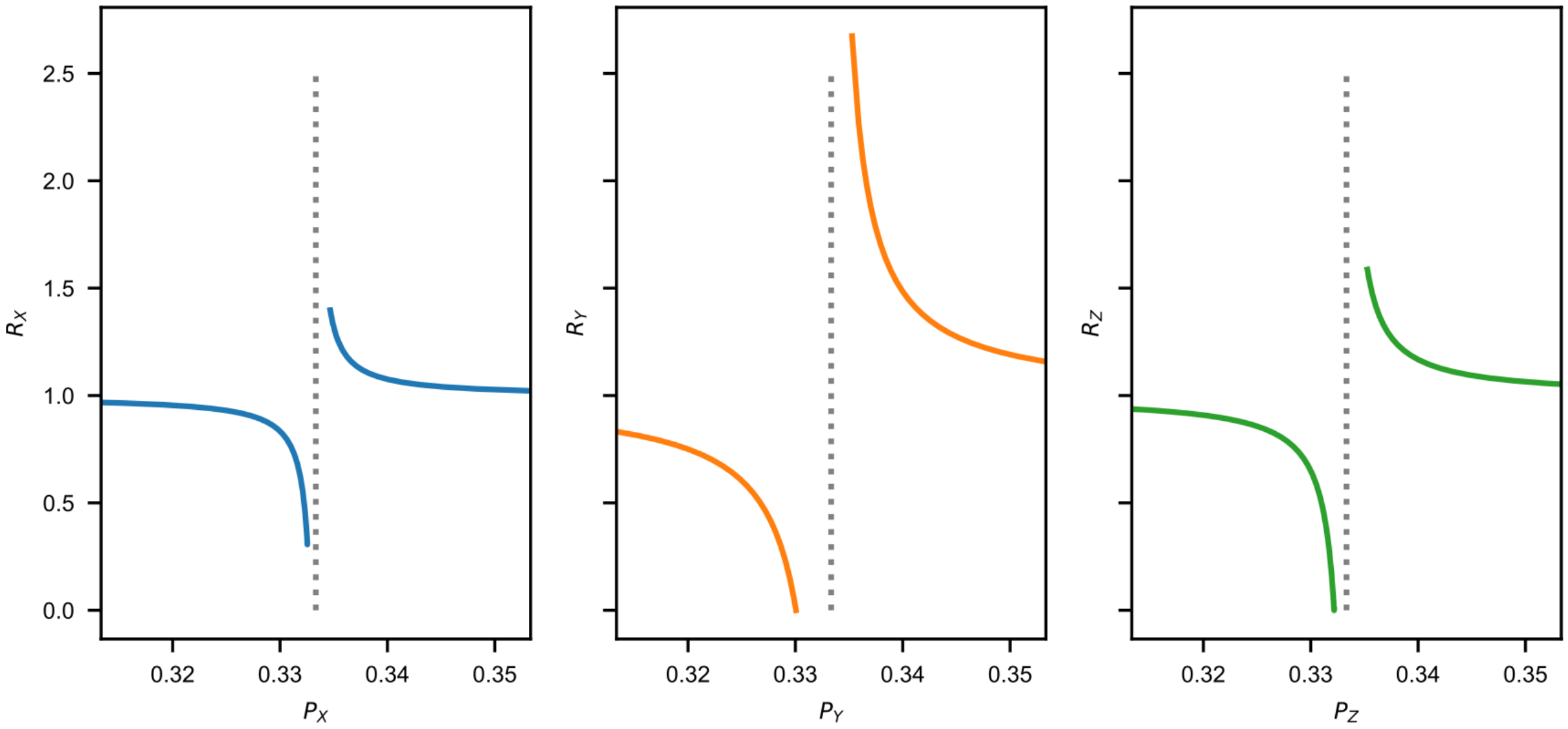

**Fig. S27.** These graphs show combinations of laser induced polarizations $P_i$ and fluorescence rates $R_i$ that obey equations (1) and (3) and yield the $r_k$ values displayed in Fig. S25.

Given the experimental values for excited-state lifetimes, we can try to narrow down the ratios of excited-state rates $R_i$. If we identify the rates $R_X$, $R_Y$ and $R_Z$ with excited states X’, Y’ and Z’, which is only true for spin preserving optical excitations, then the rates are associated with the excited state lifetimes like $R_i \propto \tau_i$. We have measured two main lifetimes (2.7 ns and 7.8 ns), where one of them might belong to two states with very similar lifetimes. The model derived here indeed suggests a similar lifetime for states X’ and Z’ and hence similar rates $R_X$ and $R_Z$. Fig. S28 plots the ratios of fluorescence rates $R_i/R_j$ vs. populations $P_l$ and a band where the ratios $R_i/R_j$ fit the measured values.

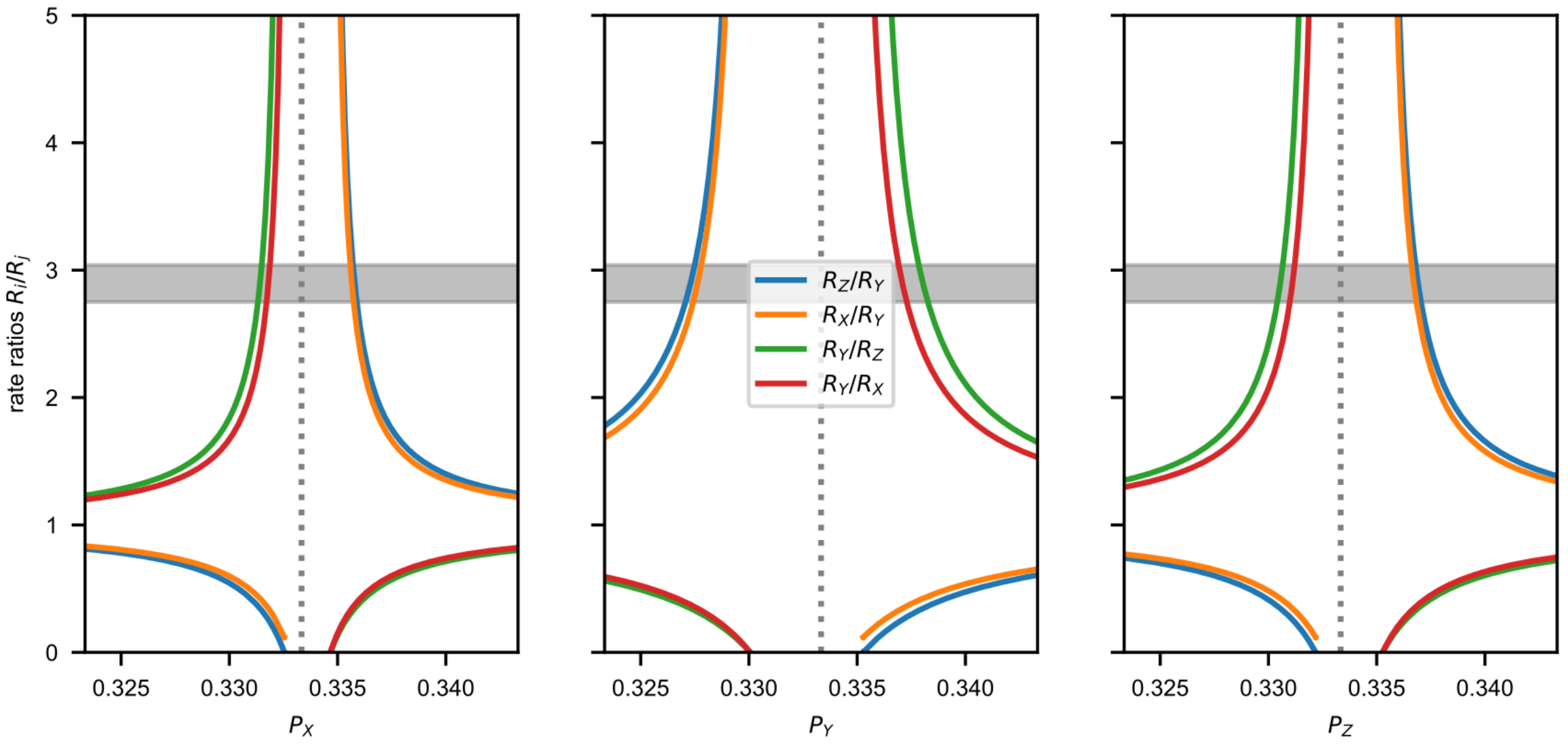

**Fig. S28.** These graphs show combinations of laser induced polarizations $P_l$ and ratios of fluorescence rates $R_i/R_j$ that obey equations (1) and (3) and yield the $r_k$ values displayed in Fig. S25. The measured excited state lifetimes suggest a ratio within the sketched grey band. It is therefore likely that either $R_Z/R_Y$ and $R_X/R_Y$ or $R_Y/R_Z$ and $R_Y/R_X$ lie in this band.

Quantum chemical calculations suggest spin-conserving optical transitions and the intersystem crossing rates displayed in Fig. 1I suggest an order of the ground-state triplet populations like $P_\mathrm{Y} < P_\mathrm{X} < P_\mathrm{Z}$. Furthermore, Y’ has by far the strongest ISC rate and X’ the smallest and therefore $R_\mathrm{Y} \ll R_\mathrm{Z} < R_\mathrm{X}$. This is largely consistent with the experimental findings and derivations displayed in Figures S25–S28, except for $R_\mathrm{X}$ and $R_\mathrm{Z}$, which are supposed to be very similar but in reversed order, i.e. $R_\mathrm{X} \lessapprox R_\mathrm{Z}$.

The fact that $R_\mathrm{X}$ and $R_\mathrm{Z}$ are similar as well as $P_\mathrm{X}$ and $P_\mathrm{Z}$ explains why no ODMR contrast is observed when exchanging populations on the ZX transition but a three-pulse sequence is required (see Fig. 3D).

## Excited-State ODMR Effect

Fig. 4 shows several excited-state ODMR experiments. During these experiments microwave pulses are switched on and off during laser illumination. At zero field, three resonances are visible (see Fig. 4A). The action of microwave pulses is demonstrated for the resonance around 1.21 GHz in Fig. 4C. During a 10 µs-long laser pulse 9 microwave pulses of duration 40 ns and with temporal separation of 1 µs are performed. For each of the consecutive pulses the microwave frequency is incremented by 50 MHz such that the central (5th) pulse is resonant with the excited-state Z’Y’ transition. The fast response to switching on and off the microwave pulses is characteristic for excited-state ODMR because time scales are governed by the excited-state lifetimes of the associated spin states (~3 to ~8 ns). In essence, a carbene molecule is excited into its triplet excited state, the population of the fastest decaying spin sublevels deplete mainly via ISC first and populations in other spin states can yield fluorescence photons. Note that the molecule can start in the ground state without spin state polarization. Polarization in the excited state is built up via state-selective ISC. The latter fluorescence is reduced if populations of longer-lived spin states are quickly flipped into other, shorter-lived spin states. As a consequence, this also requires Rabi frequencies of the excited-state spin transitions on the order of the inverse lifetime to yield a considerable fluorescence response (see Fig. S29). Moreover, the linewidths of the excited-state ODMR transitions are also limited by the inverse lifetime of the associated spin states (see Fig. S29).

Interestingly, contrast for excited-state ODMR does not require the high laser intensities needed for ground-state ODMR. In the latter case optical excitation events have to happen fast on the timescale of ground-state spin $T_1$ (see above). At least two photons are required within $T_1$ such that one excitation prepares spin polarization and the next probes it. In excited-state ODMR only one photon is required for spin polarization and spin state dependent fluorescence. One photon excites a carbene molecule, then spin-state-dependent ISC creates spin polarization and finally, after a potential spin state manipulation, a photon is emitted with a probability that depends on the population of the spin states. This allowed recording the excited-state effects throughout this study with laser powers on the order of 2 µW whereas ground-state ODMR required laser powers of at least an order of magnitude more. For the current molecules excited-state ODMR is therefore advantageous with respect to photostability. At lower laser power molecules are much longer lived due to the observed two-photon-process for bleaching. Therefore, single carbene ODMR experiments have been performed in the excited state. For example, at 2 µW the estimated optical excitation rate is at least on the order of 25 kHz, whereas the time until bleaching appears to be on the order of 1 hour. Therefore, the estimated number of optical cycles before bleaching is around $10^8$ at 2 µW and potentially higher at even lower laser power values.

The Rabi frequency in the depicted setup does not only depend on the power of the utilized amplifier but also on the orientation of the microwave $B_1$ field and hence on distance and position with respect to the wire (see Fig. 3A). For the spectra in Fig. 4A a position close to the wire was chosen, which allowed the three positions to be observed simultaneously. For the microwave pulse response measurement in Fig. 4C a different location on the sample was chosen which had a more optimal $B_1$ orientation for the Z’Y’ transition and thus yielded higher ODMR contrasts of up to 16.8(2)%.

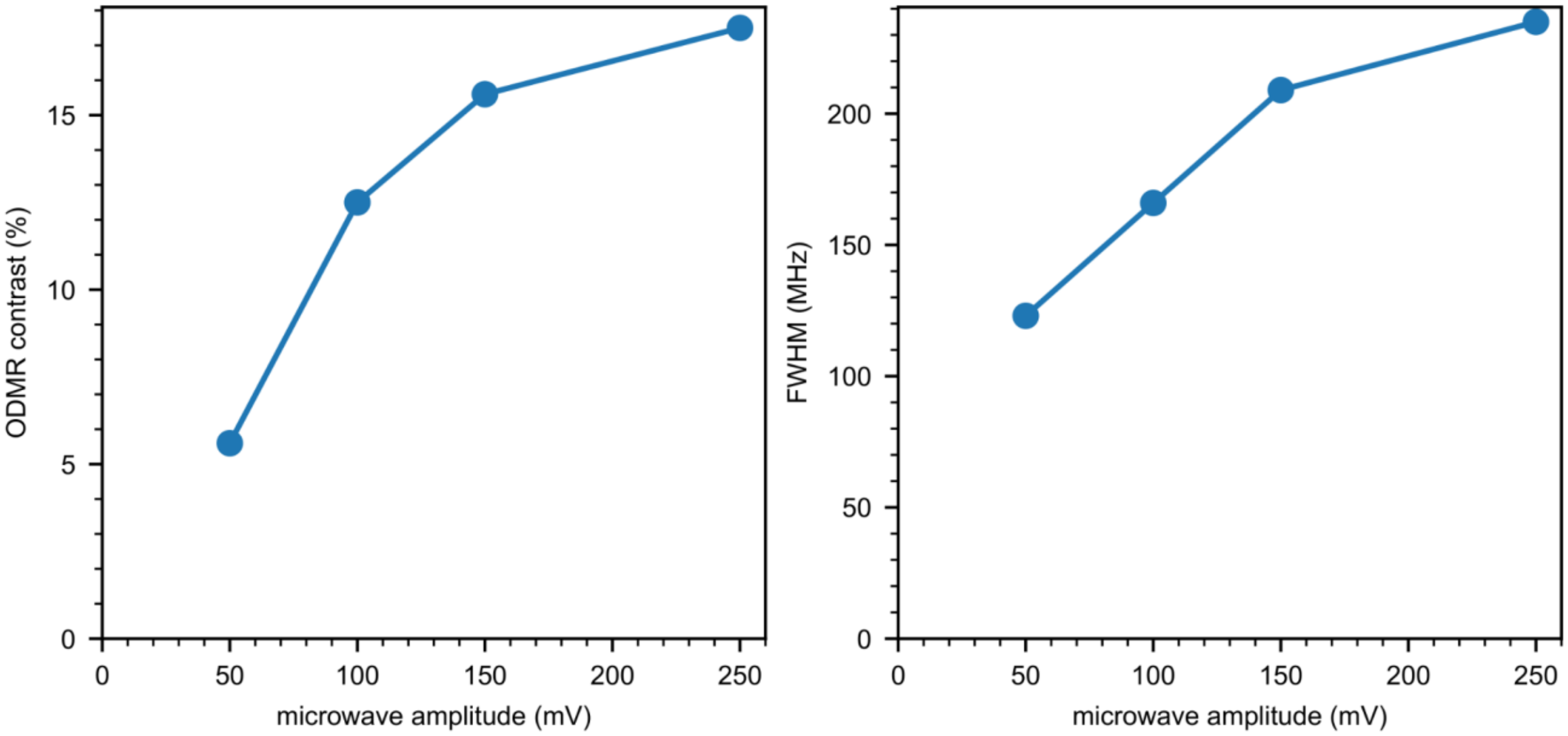

**Fig. S29.** Parameters for excited-state ODMR on transition Z’Y’. For different microwave signal amplitudes (prior to amplification) excited-state ODMR spectra have been recorded, a Lorentzian function $y_0 + A/(4(x - x_0)^2/FWHM^2 + 1)$ was fit to the data and the fit parameters are displayed here (left: ODMR contrast $A$; right: full width at half maximum (FWHM) of ODMR line).

# Fluorescence Lifetime Imaging Microscopy

## Excited State Lifetimes with and without Magnetic Field

The excited-state lifetimes were measured on the described FLIM setup. A two exponential model was used to extract the lifetime values shown in Fig. S30 since the long-lived third component did not improve the fit goodness significantly. The measured values of $\tau_1 = 3.16$ ns and $\tau_2 = 8.02$ ns with an approximate amplitude ratio of around 50:50 compare well to the excited-state lifetimes determined in Fig. S7 at room temperature. Upon applying a sufficiently strong arbitrary oriented external magnetic field, the second lifetime component $\tau_2$ reduces significantly.

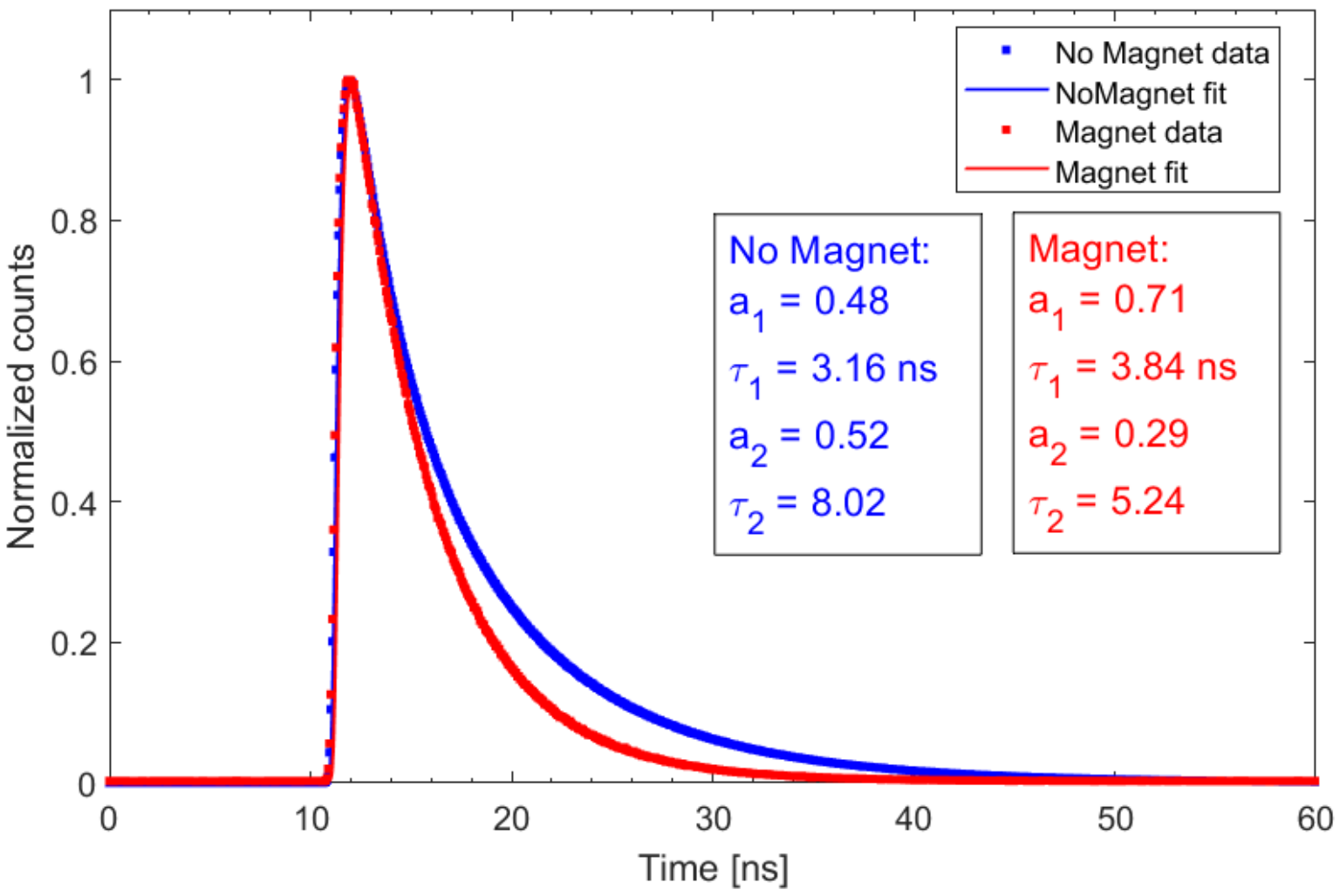

**Fig. S30.** Fluorescence lifetime data of a dense doped crystal (0.5 mol%) showing the reduction of the second excited-state lifetime component $\tau_2$ with applied external magnetic field.

**FLIM Results**

The FLIM images were recorded on the low doped crystal (1 ppb). The data was fitted using a two exponential decay model. The data obtained from the highly doped sample (0.5 mol%) (see section ‘Excited State Lifetimes with and without Magnetic Field’) shows that the long lifetime component (around 8 ns) is characteristic for $BTC-Cz_2$, due to their clear response on applied magnetic field. Fixing the short lifetime component $\tau_1$ to the value obtained from the fluorescence lifetime data, allows extraction of the second lifetime component $\tau_2$ as a function of position as depicted in Fig. S31. Therefore, spots with high countrates (Fig. S31 (left)) while also exhibiting a lifetime component $\tau_2$ of around 7–8 ns (Fig. S31 (center)), could be attributed to $BTC-Cz_2$. Note, that areas with a high absolute amplitude $a_2$ (Fig. S31 (right)) correlate with short lifetime values $\tau_2$.

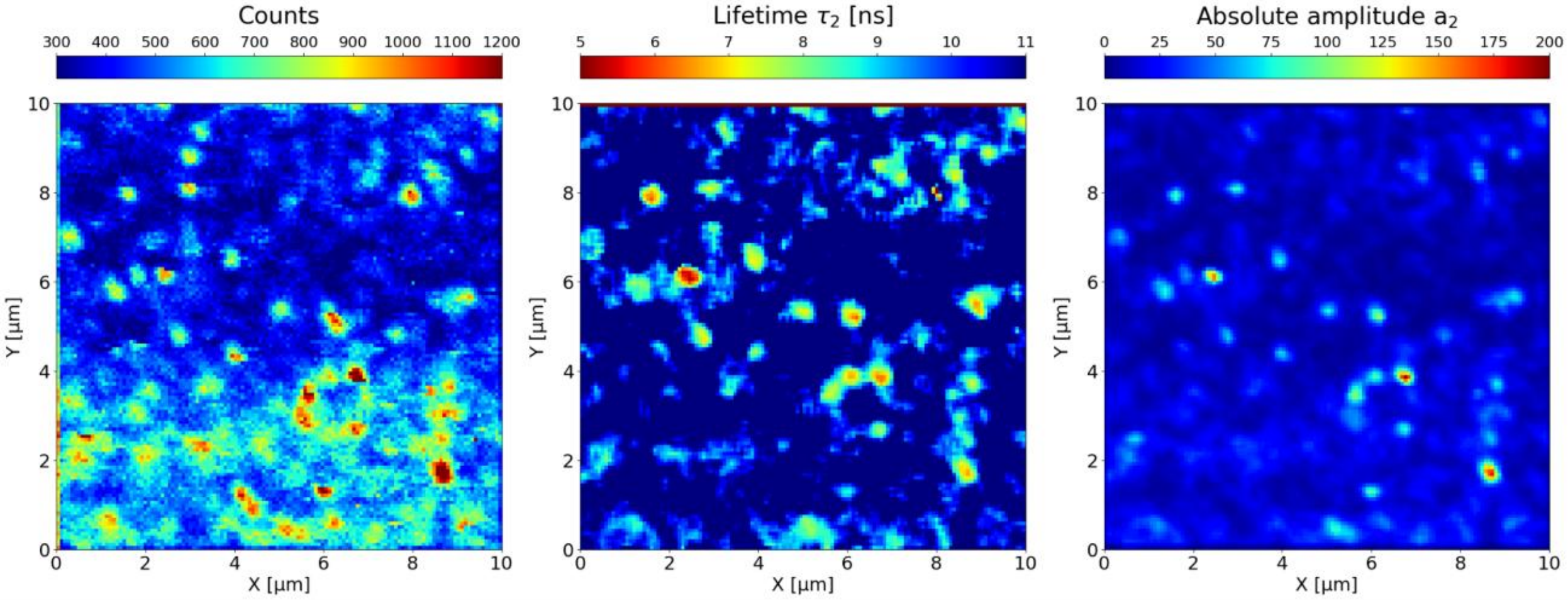

**Fig. S31.** FLIM image of 10×10 µm acquired from a low doped crystal (1 ppb) showing single emitters. (Left) Confocal image. (Center) FLIM image of the lifetime component $\tau_2$. (Right) Corresponding absolute amplitude $a_2$ map. Note the reversed colorbar for the center panel.

# Nuclear Magnetic Resonance Spectra

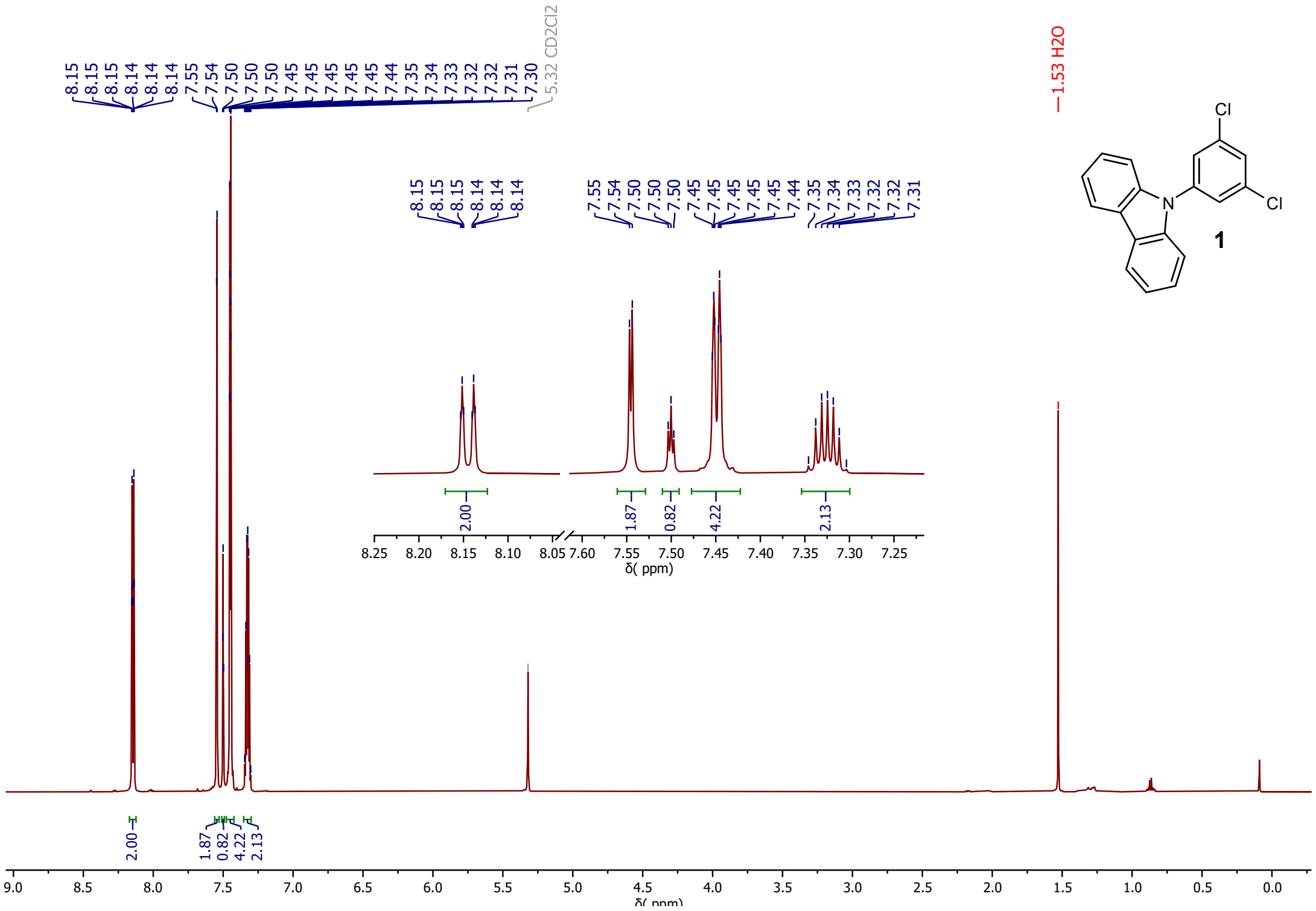

**Fig. S32.** $^1H$-NMR spectrum (600 MHz, $CD_2Cl_2$) of **1** at room temperature.

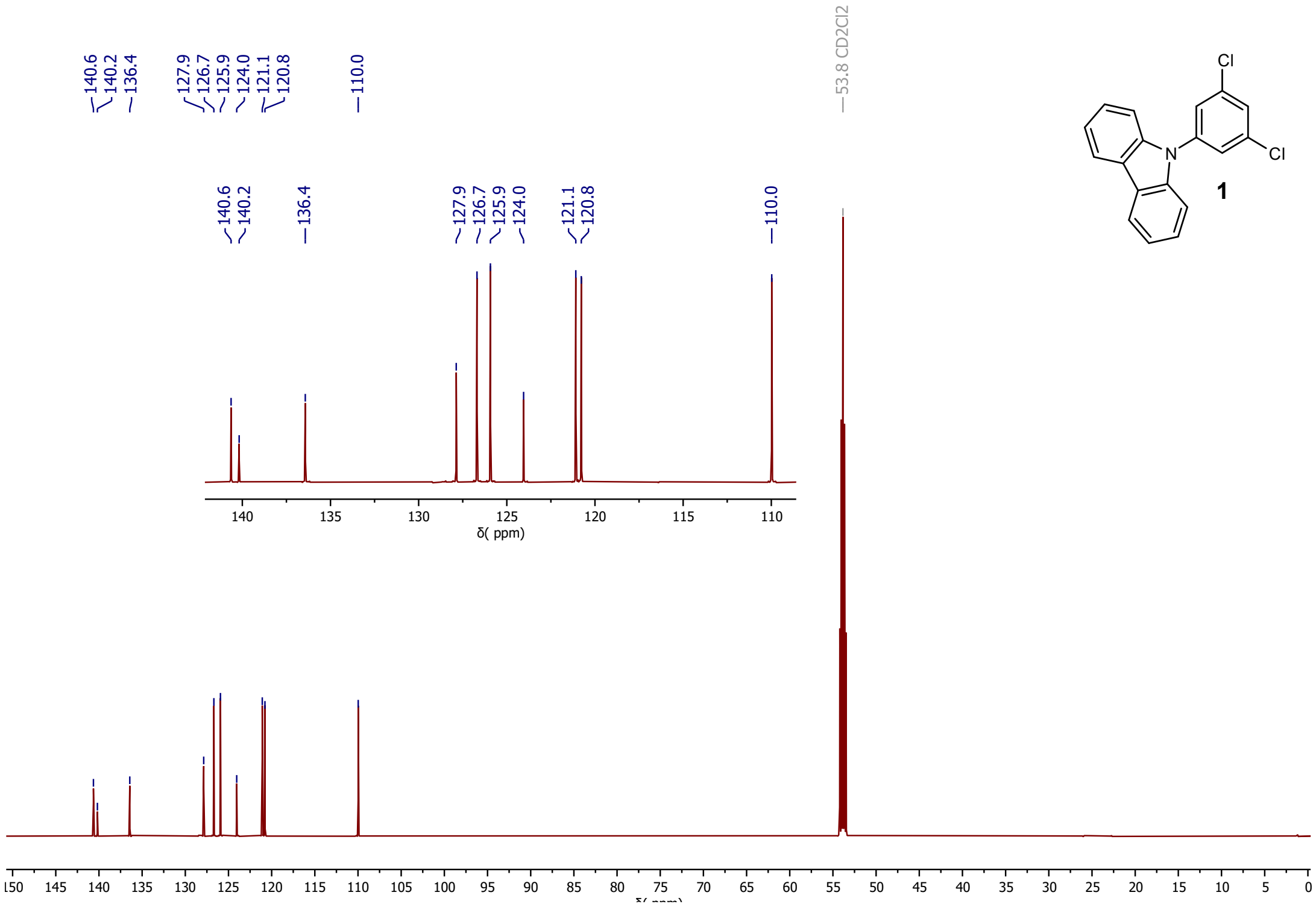

**Fig. S33.** $^{13}C$-NMR spectrum (151 MHz, $CD_2Cl_2$) of **1** at room temperature

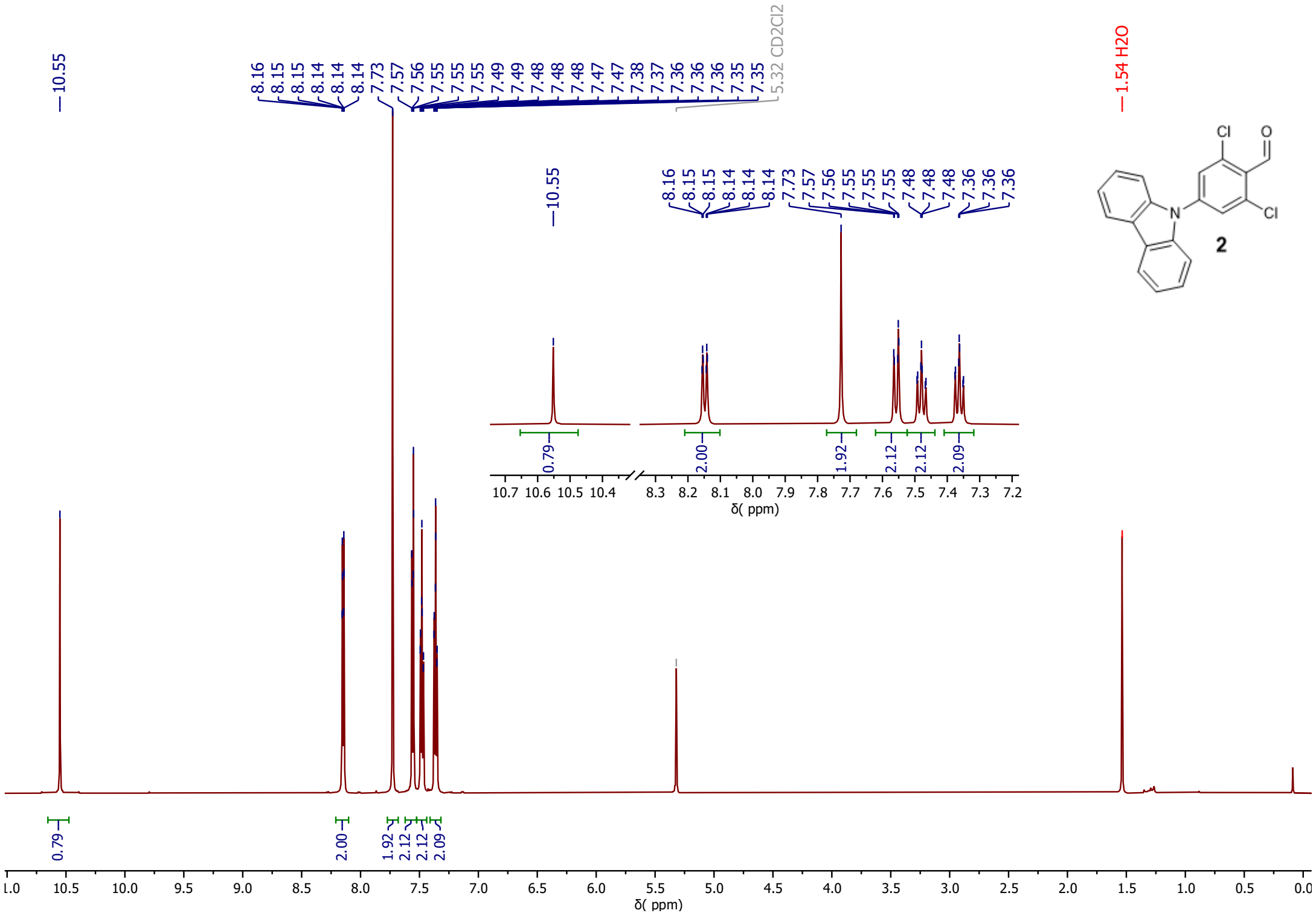

**Fig. S34.** $^1H$-NMR spectrum (600 MHz, $CD_2Cl_2$) of **2** at room temperature.

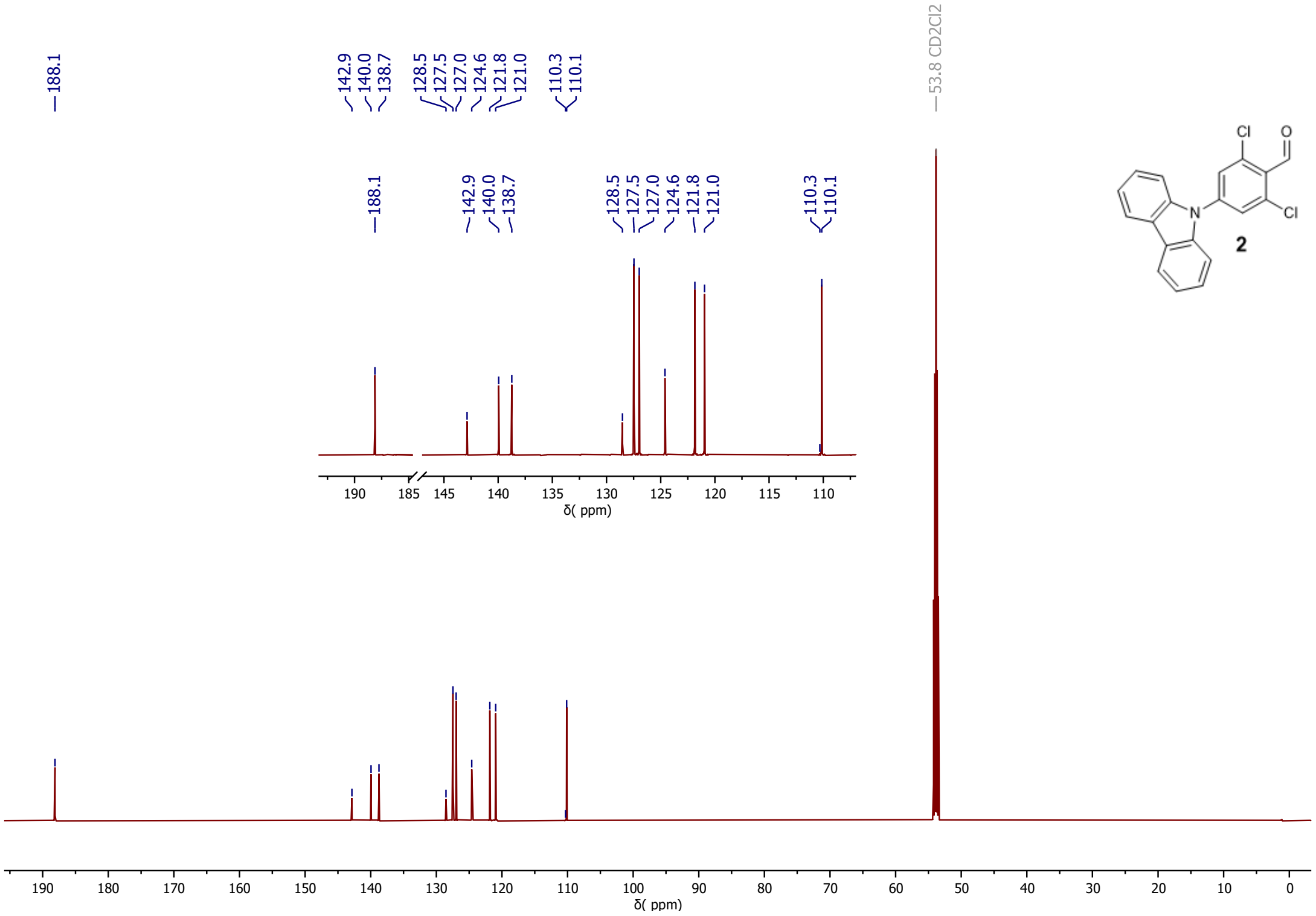

**Fig. S35.** $^{13}C$-NMR spectrum (151 MHz, $CD_2Cl_2$) of **2** at room temperature.

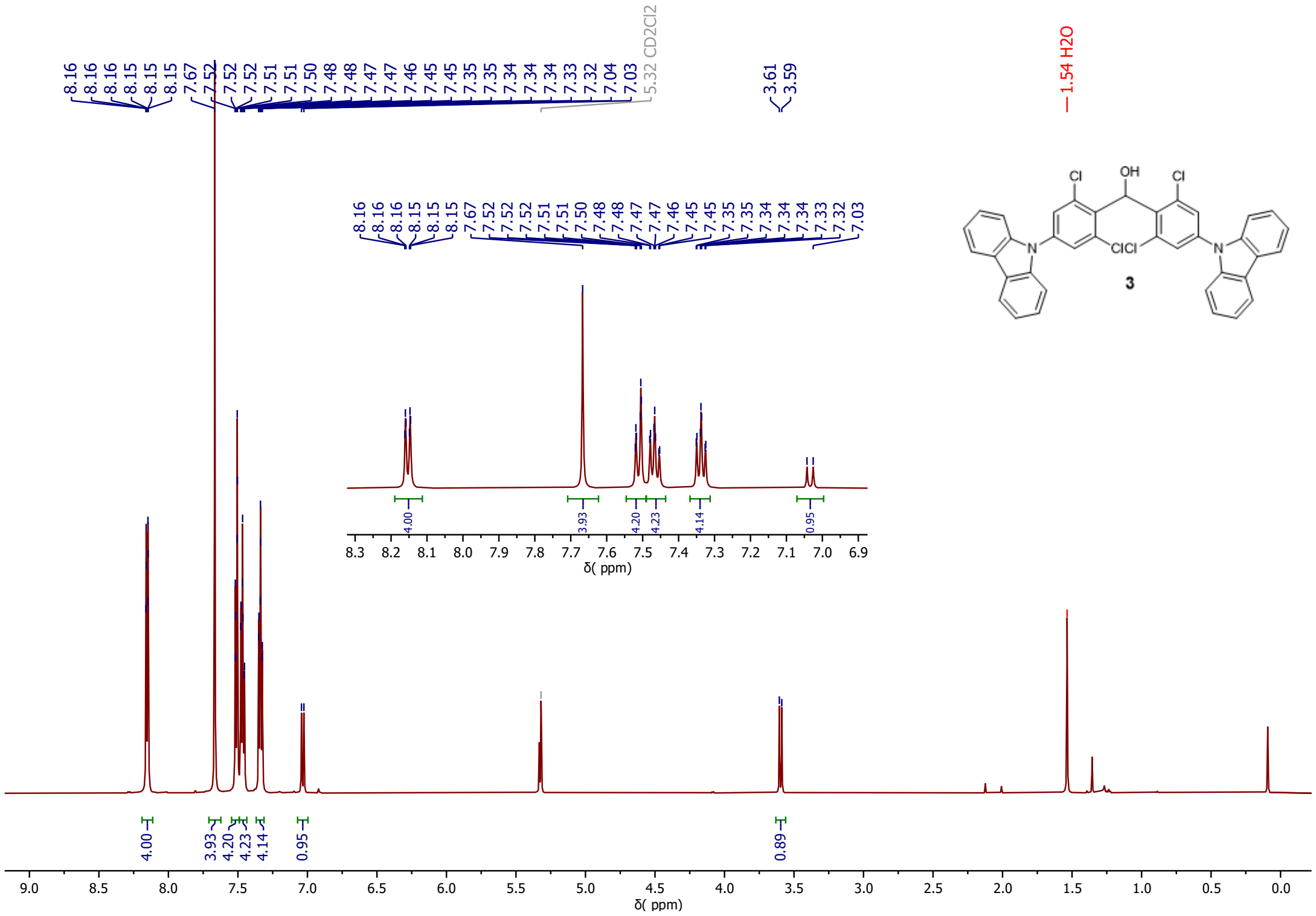

**Fig. S36.** $^{1}H$-NMR spectrum (600 MHz, $CD_2Cl_2$) of **3** at room temperature.

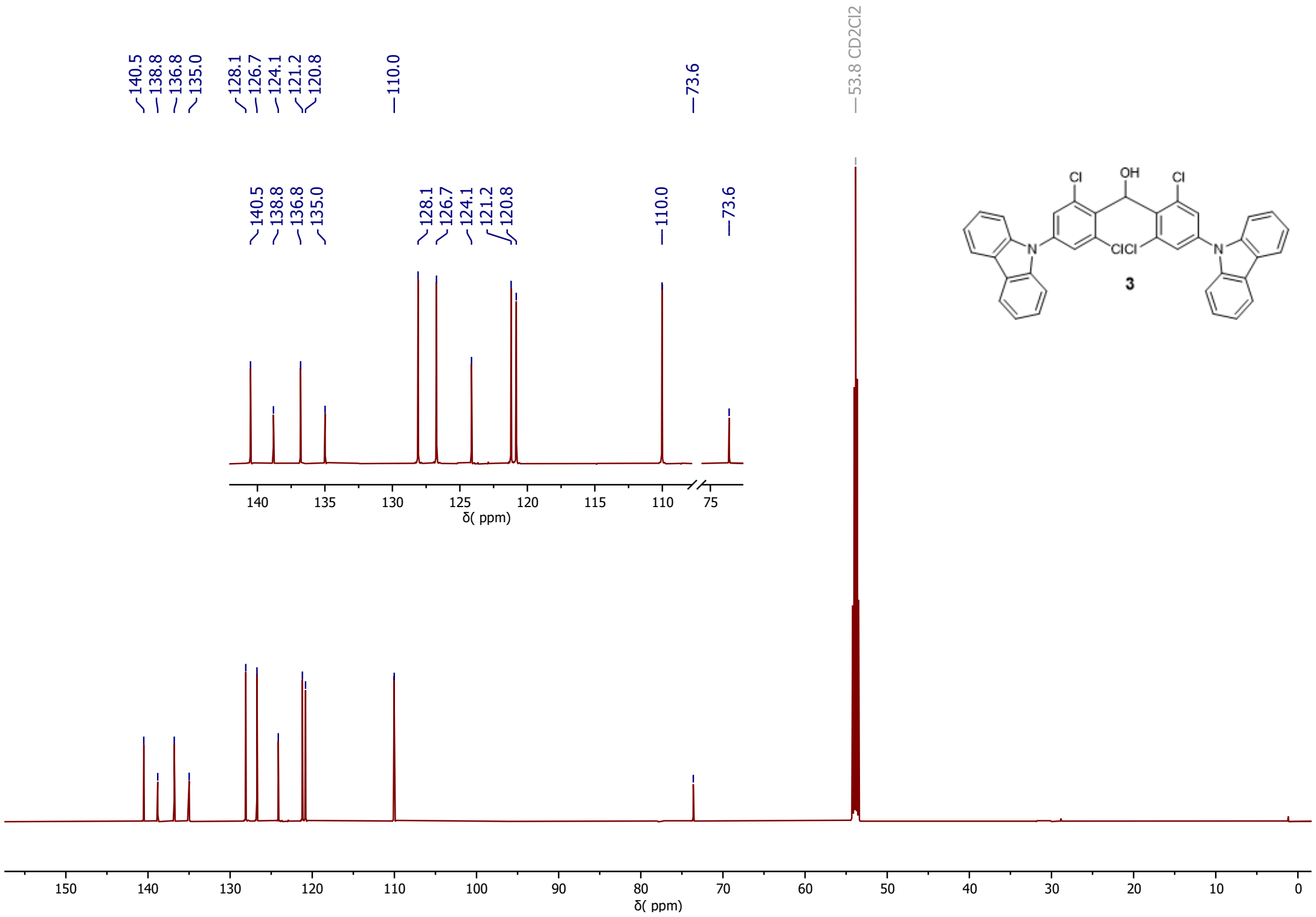

**Fig. S37.** $^{13}C$-NMR spectrum (151 MHz, $CD_2Cl_2$) of **3** at room temperature.

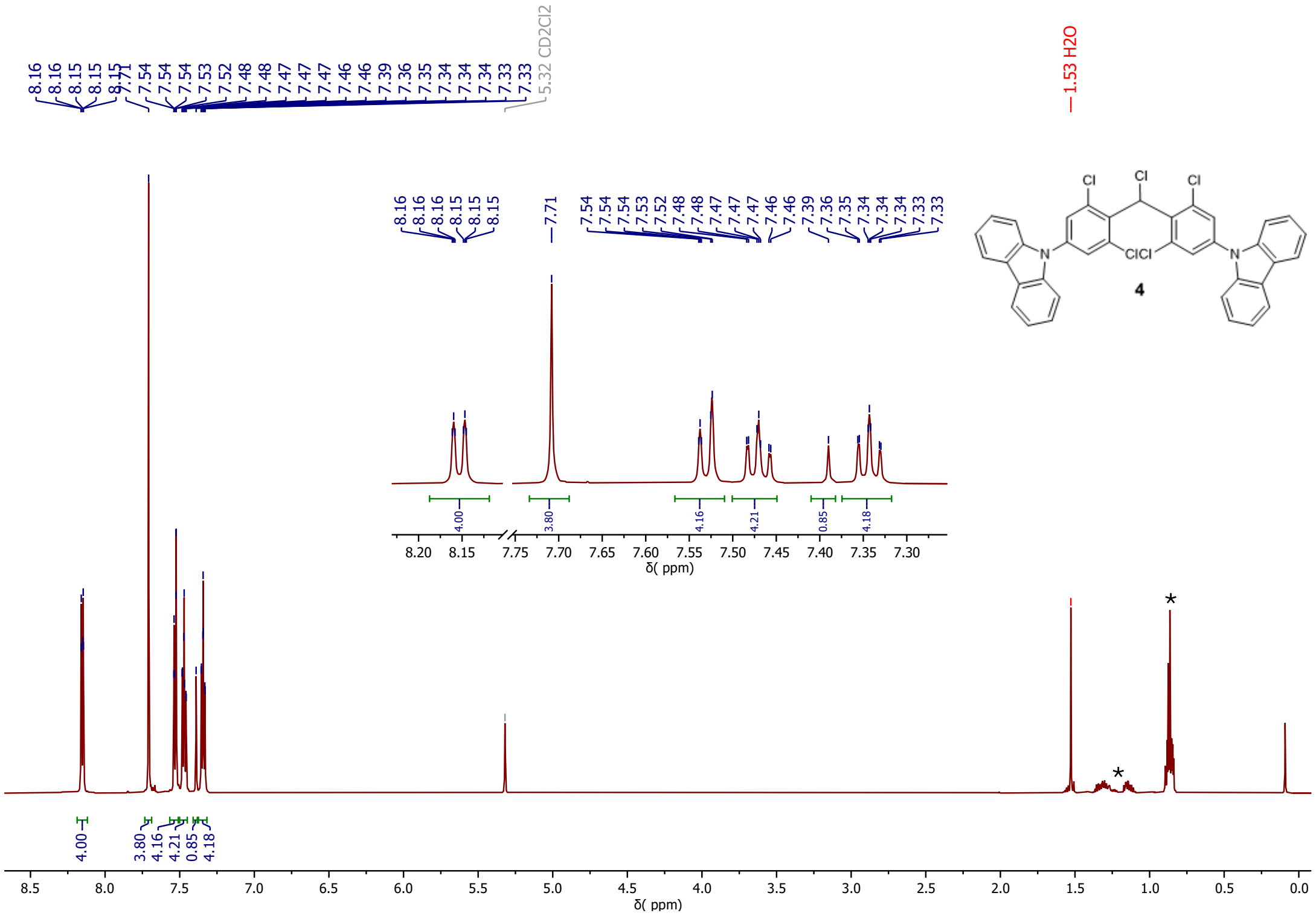

**Fig. S38.** $^{1}H$-NMR spectrum (600 MHz, $CD_2Cl_2$) of **4** at room temperature. Asterisks (*) denote impurities from petroleum ether.

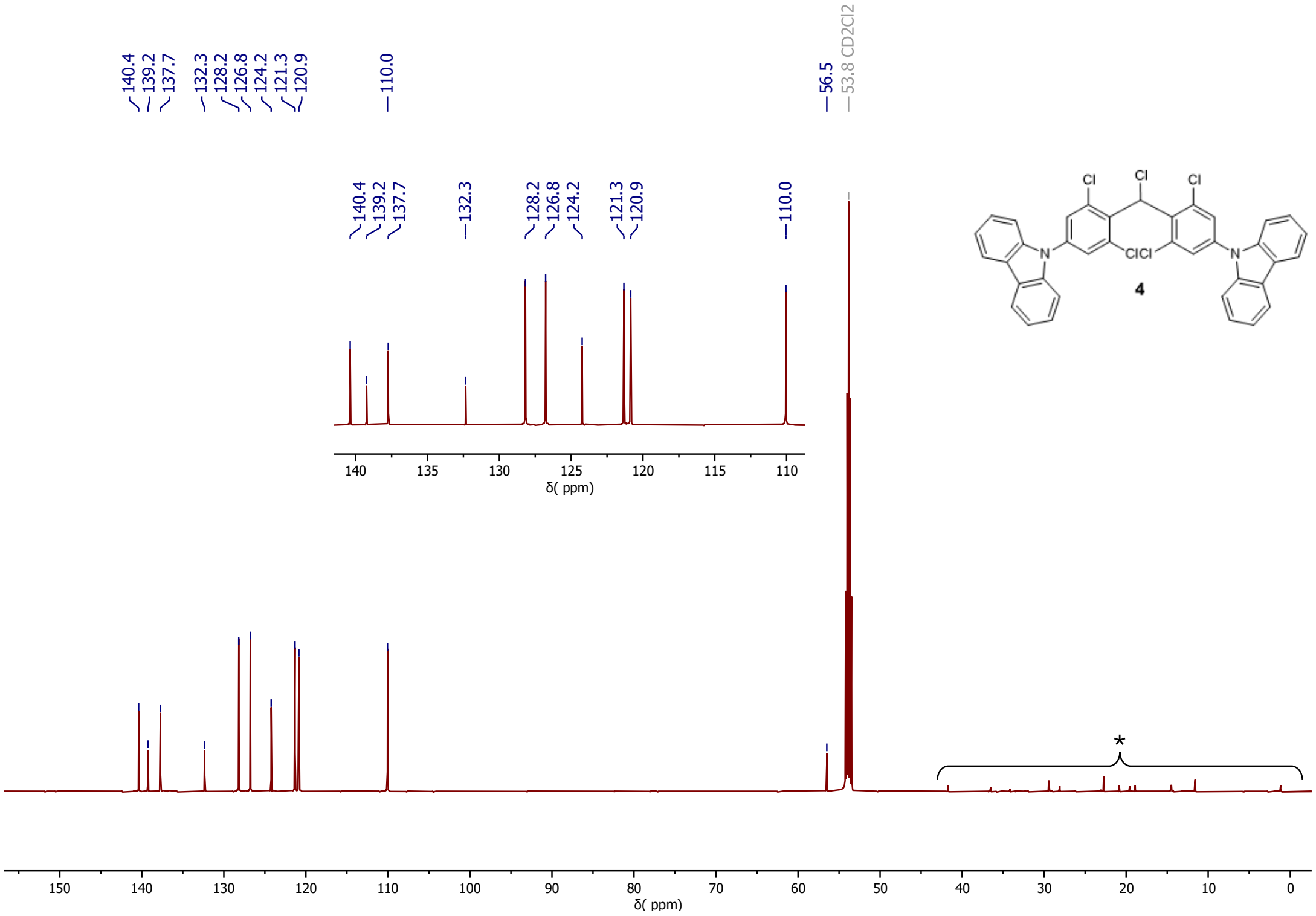

**Fig. S39.** $^{13}C$-NMR spectrum (151 MHz, $CD_2Cl_2$) of **4** at room temperature. Asterisk (*) denotes impurities from petroleum ether.

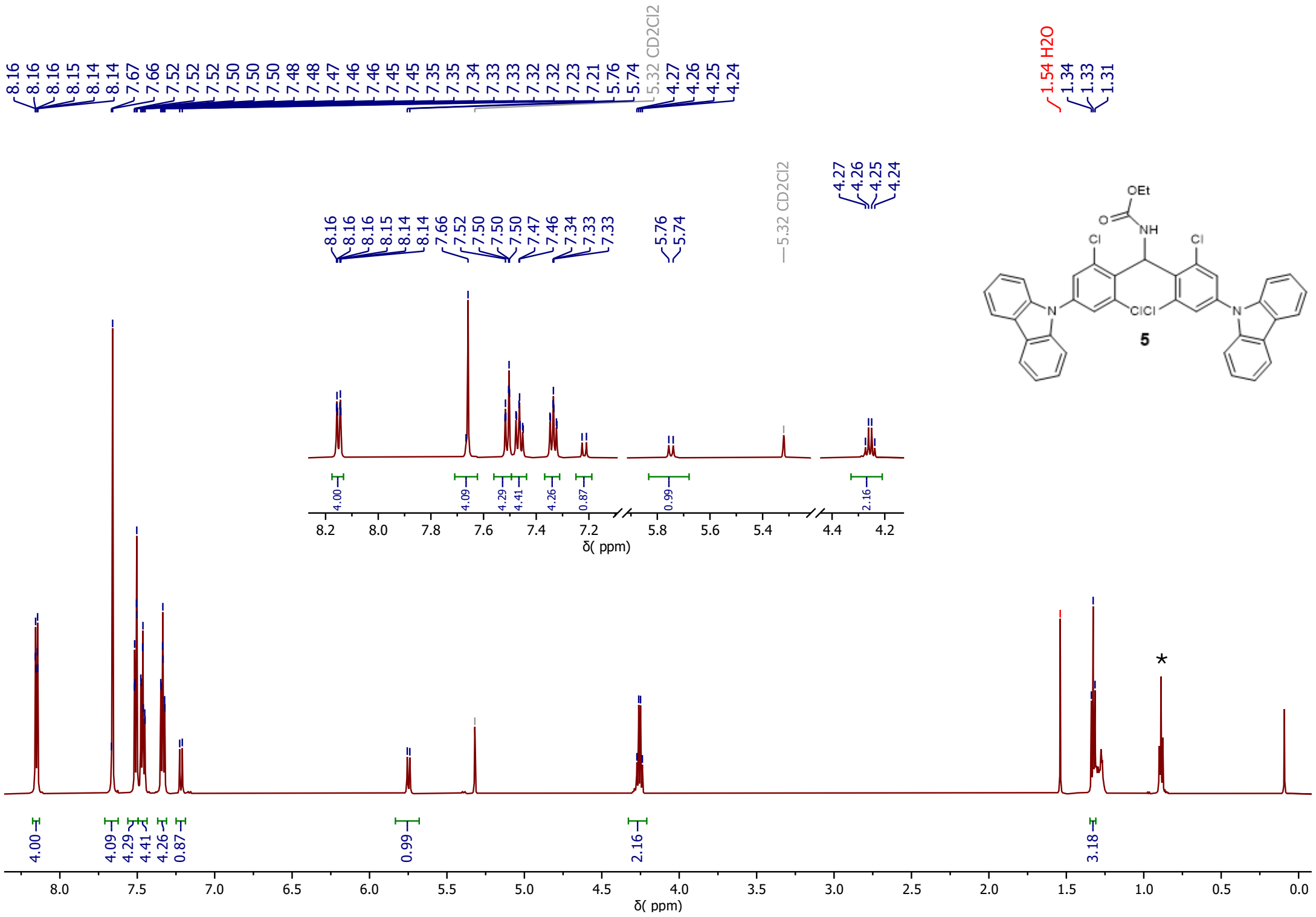

**Fig. S40.** $^{1}$H-NMR spectrum (600 MHz, $CD_2Cl_2$) of **5** at room temperature. Asterisk (*) denotes hexane impurity.

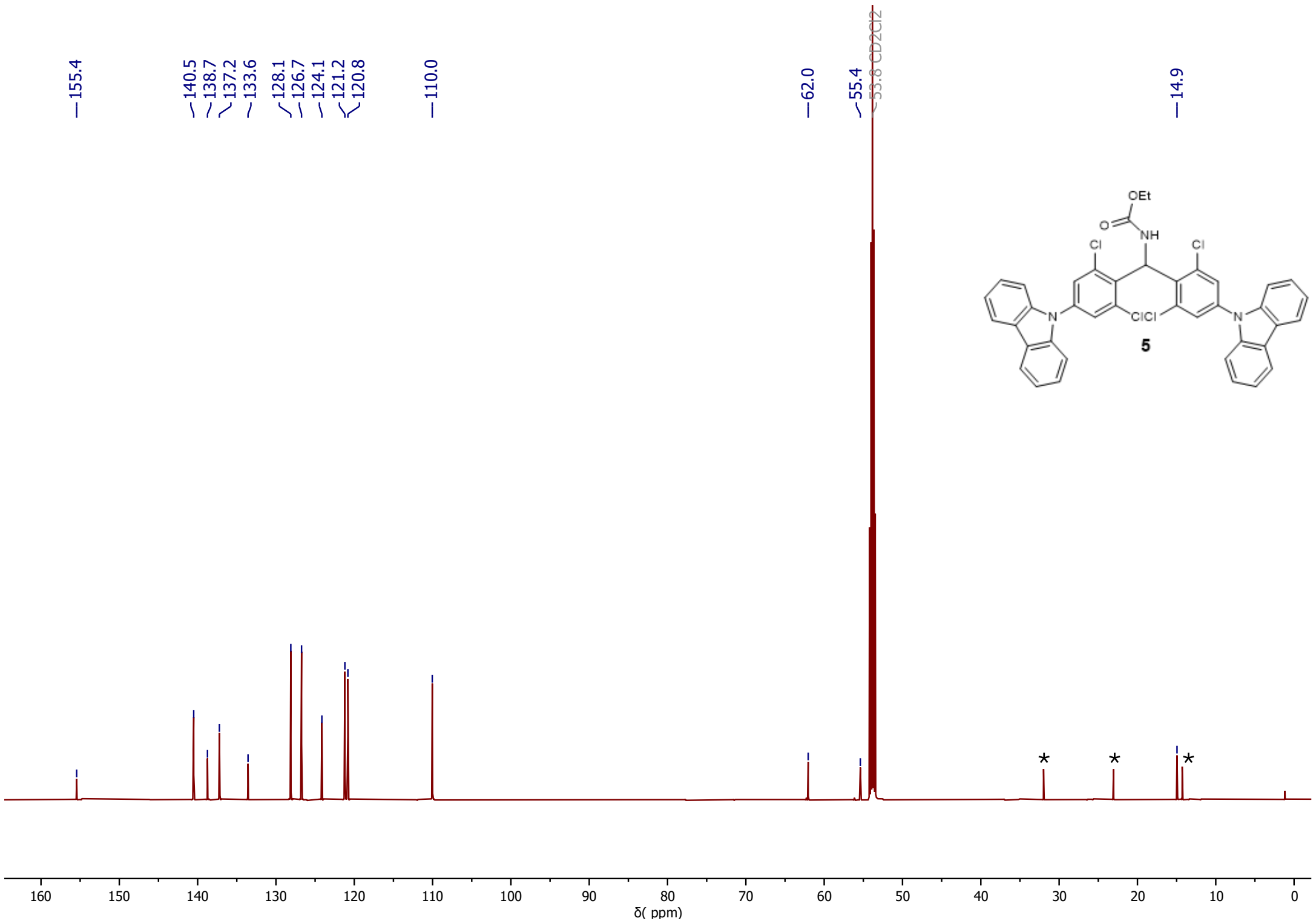

**Fig. S41.** $^{13}$C-NMR spectrum (151 MHz, $CD_2Cl_2$) of **5** at room temperature. Asterisk (*) denotes hexane impurity.

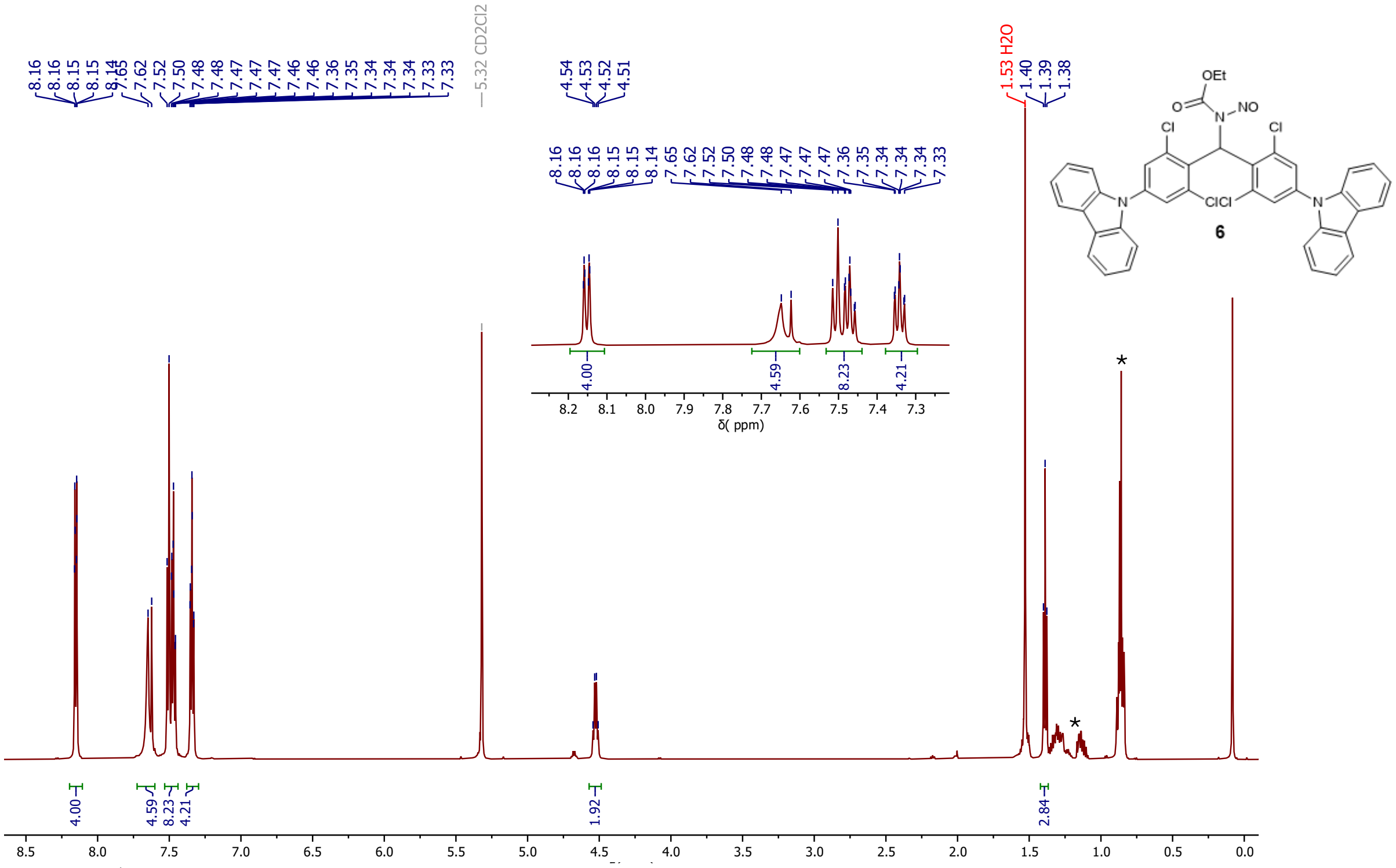

**Fig. S42:** $^{1}$H-NMR spectrum (600 MHz, $CD_2Cl_2$) of **6** at room temperature. Asterisks (*) denote petroleum ether impurities. Due to the heat-sensitivity**,** the solvent could not entirely be removed.

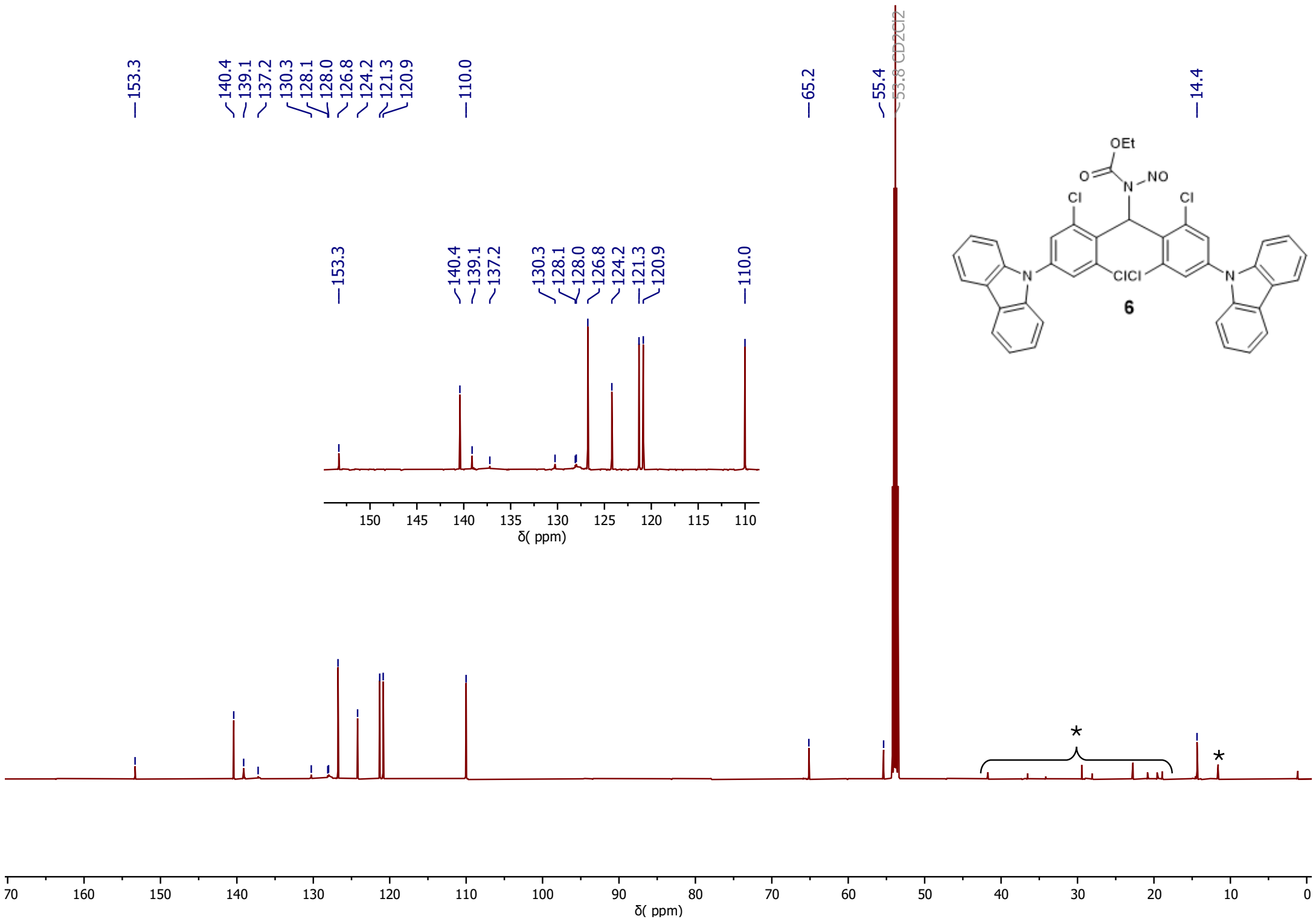

**Fig. S43.** $^{13}$C-NMR spectrum (151 MHz, $CD_2Cl_2$) of **6** at room temperature. Asterisks (*) denote petroleum ether impurities.

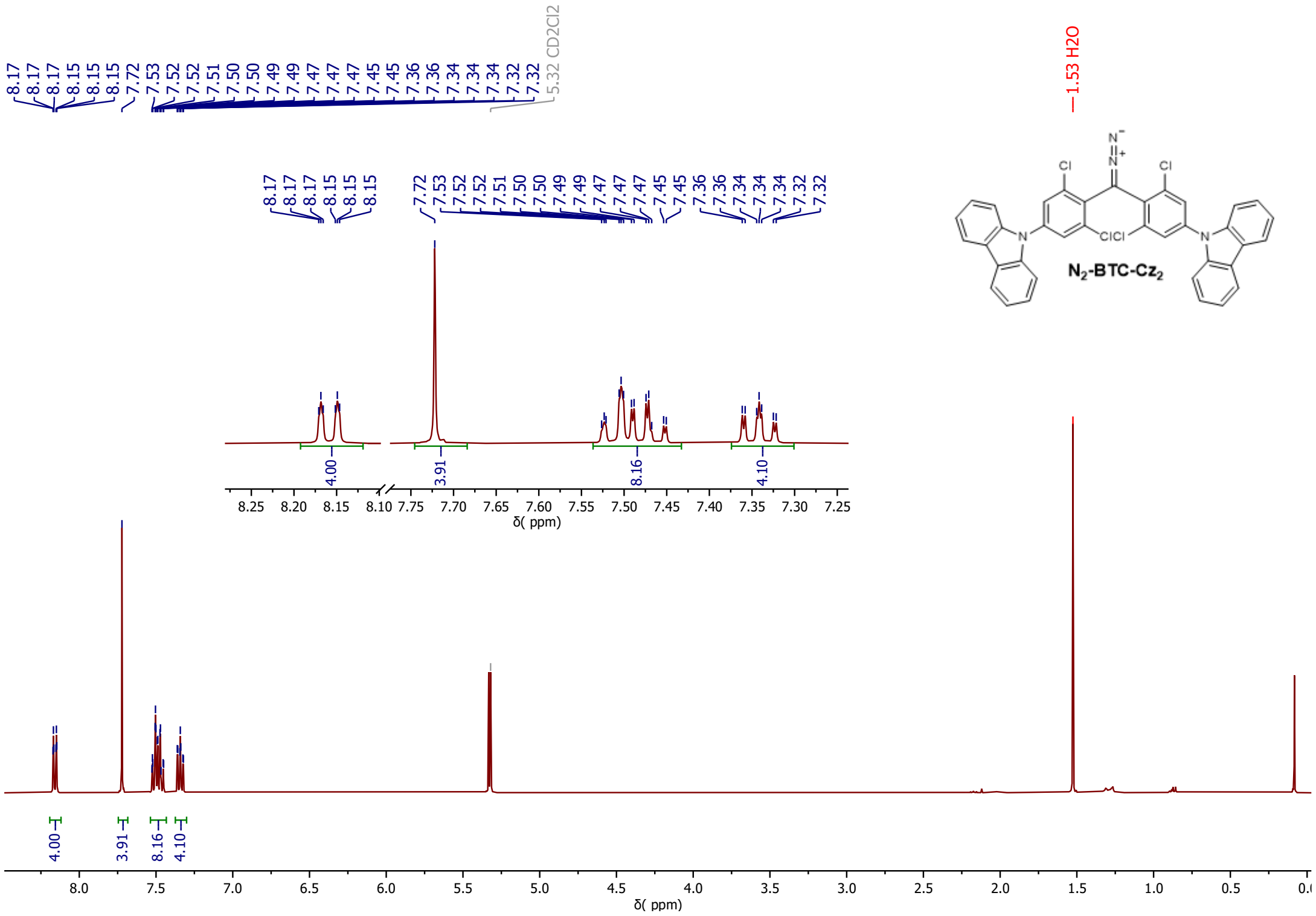

**Fig. S44.** $^1H$-NMR spectrum (600 MHz, $CD_2Cl_2$) of $N_2$-BTC-$Cz_2$ at room temperature.

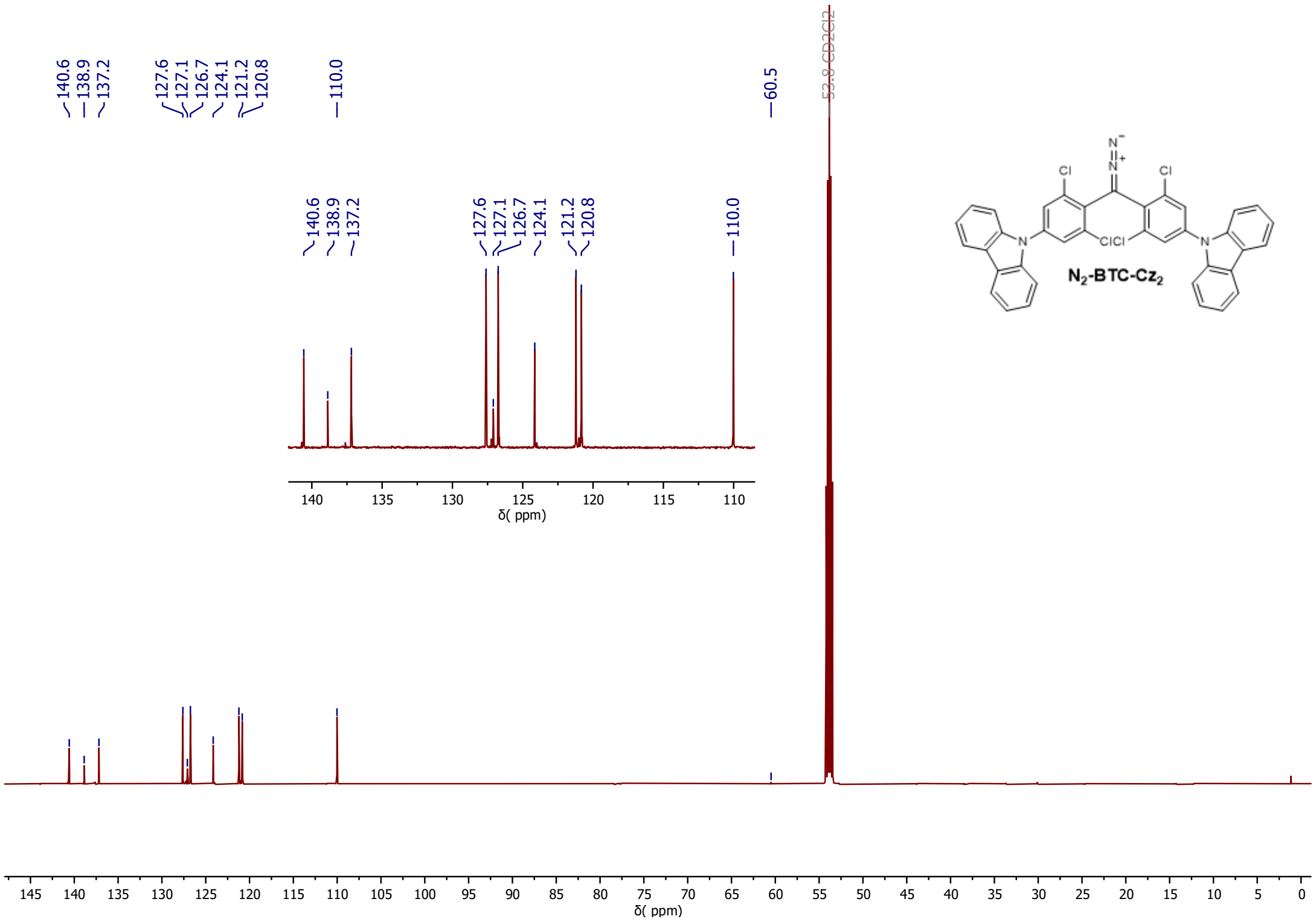

**Fig. S45.** $^{13}C$-NMR spectrum (151 MHz, $CD_2Cl_2$) of $N_2$-BTC-$Cz_2$ at room temperature.

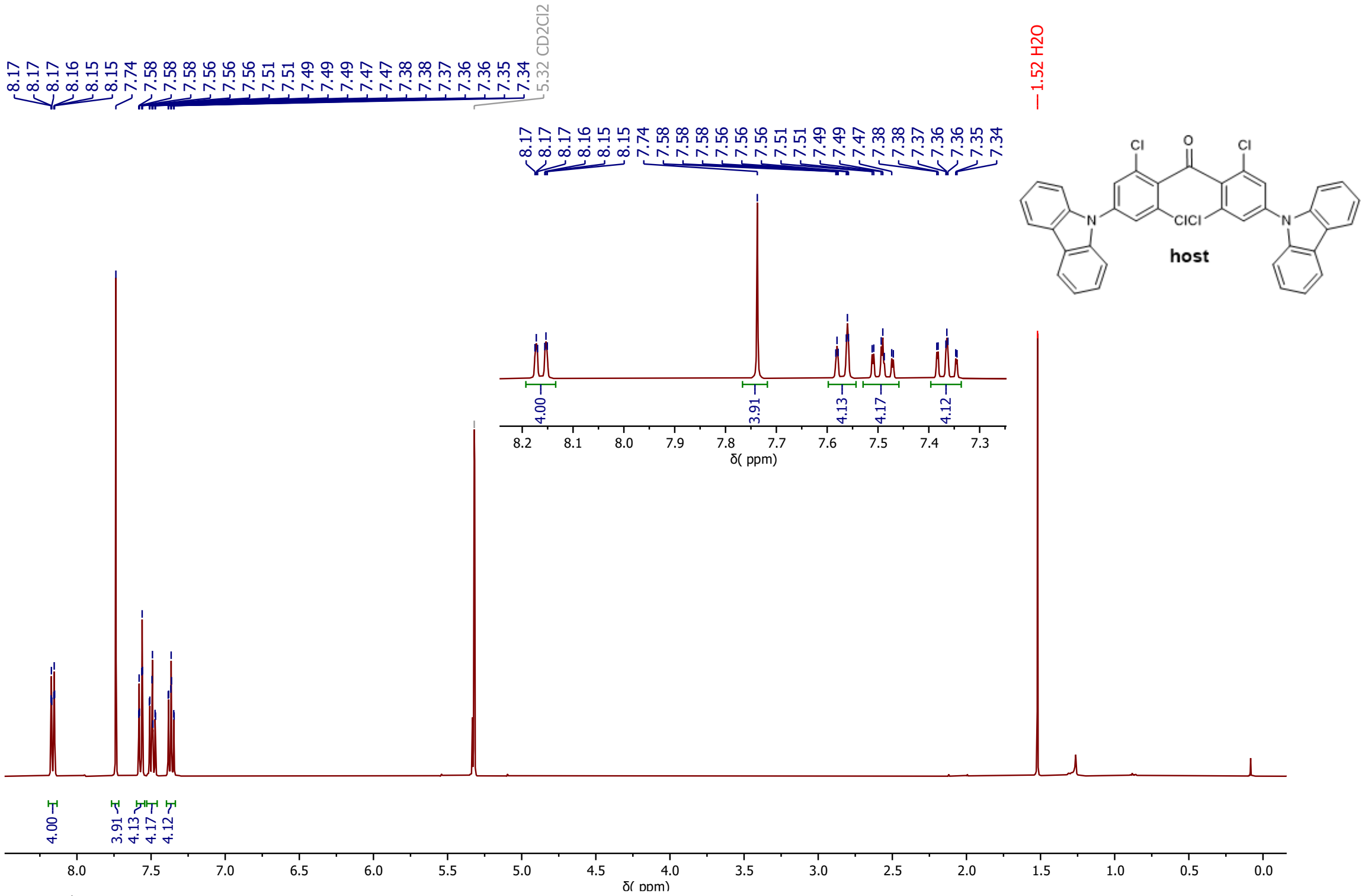

**Fig. S46.** $^1H$-NMR spectrum (400 MHz, $CD_2Cl_2$) of the host at room temperature.

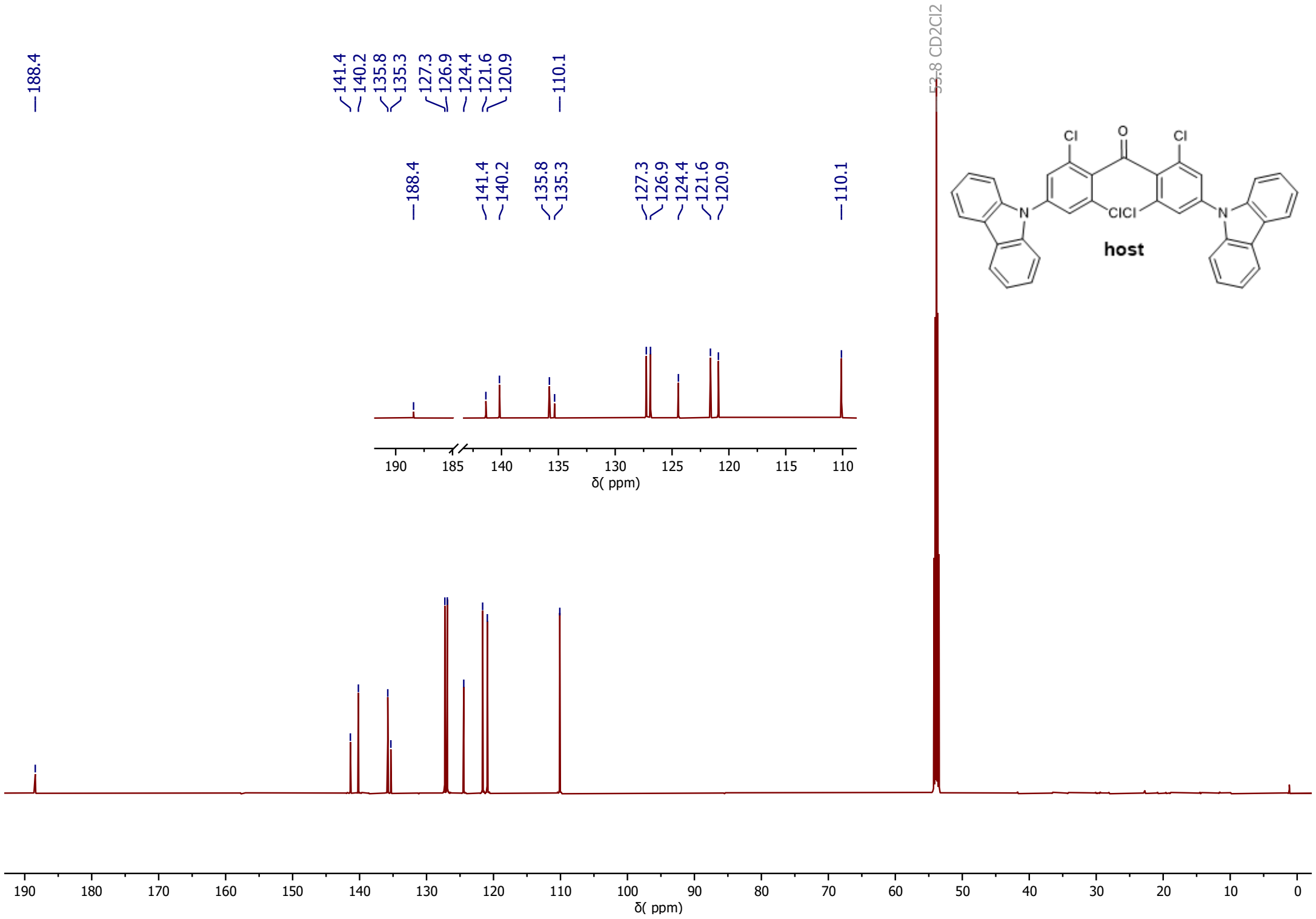

**Fig. S47.** $^{13}C$-NMR spectrum (151 MHz, $CD_2Cl_2$) of the host at room temperature.

# Mass spectra

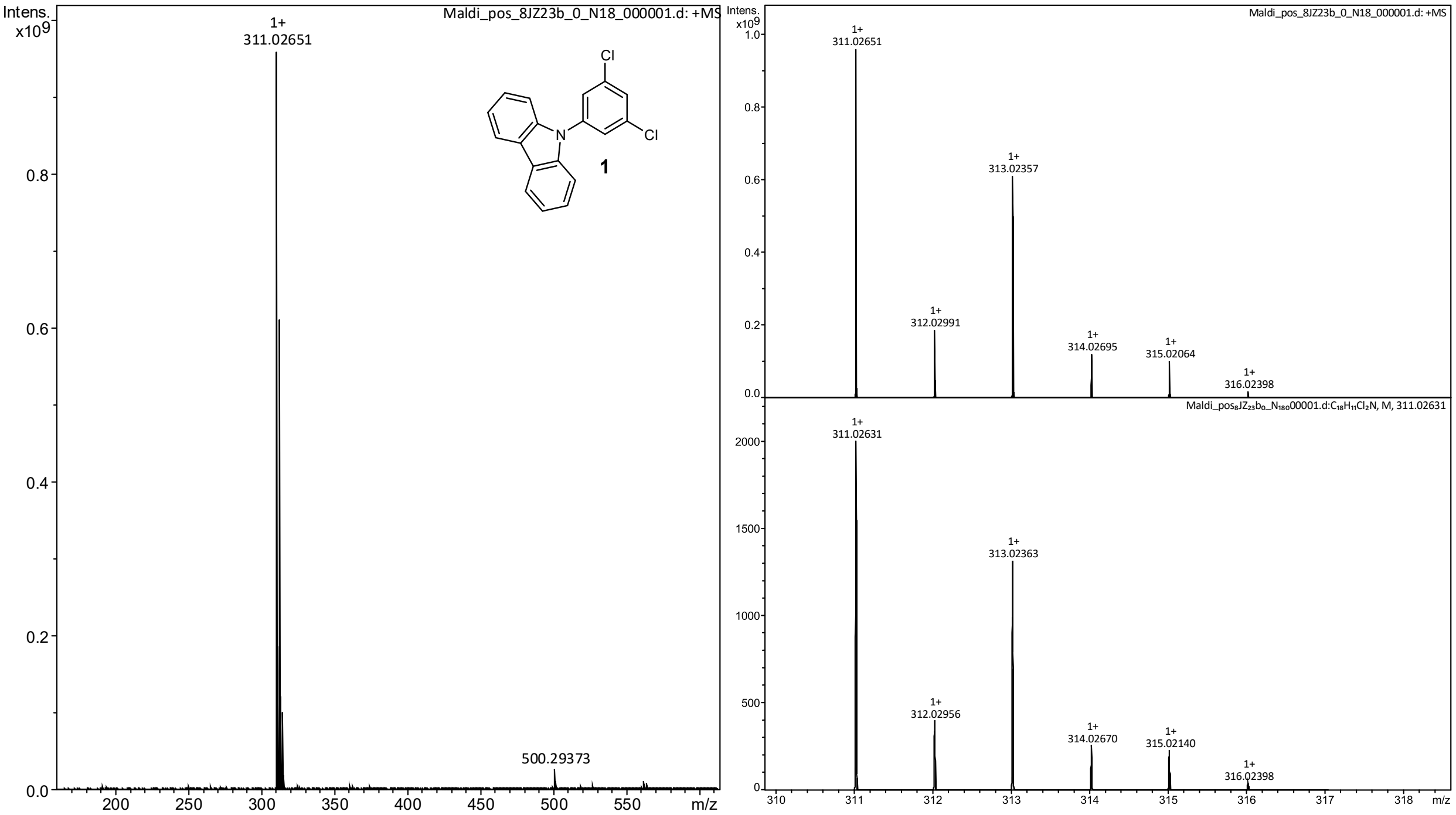

**Fig. S48.** Mass spectrum (MALDI-FTICR) and isotope pattern of **1**. Upper right: experimental spectrum, lower right: calculated spectrum.

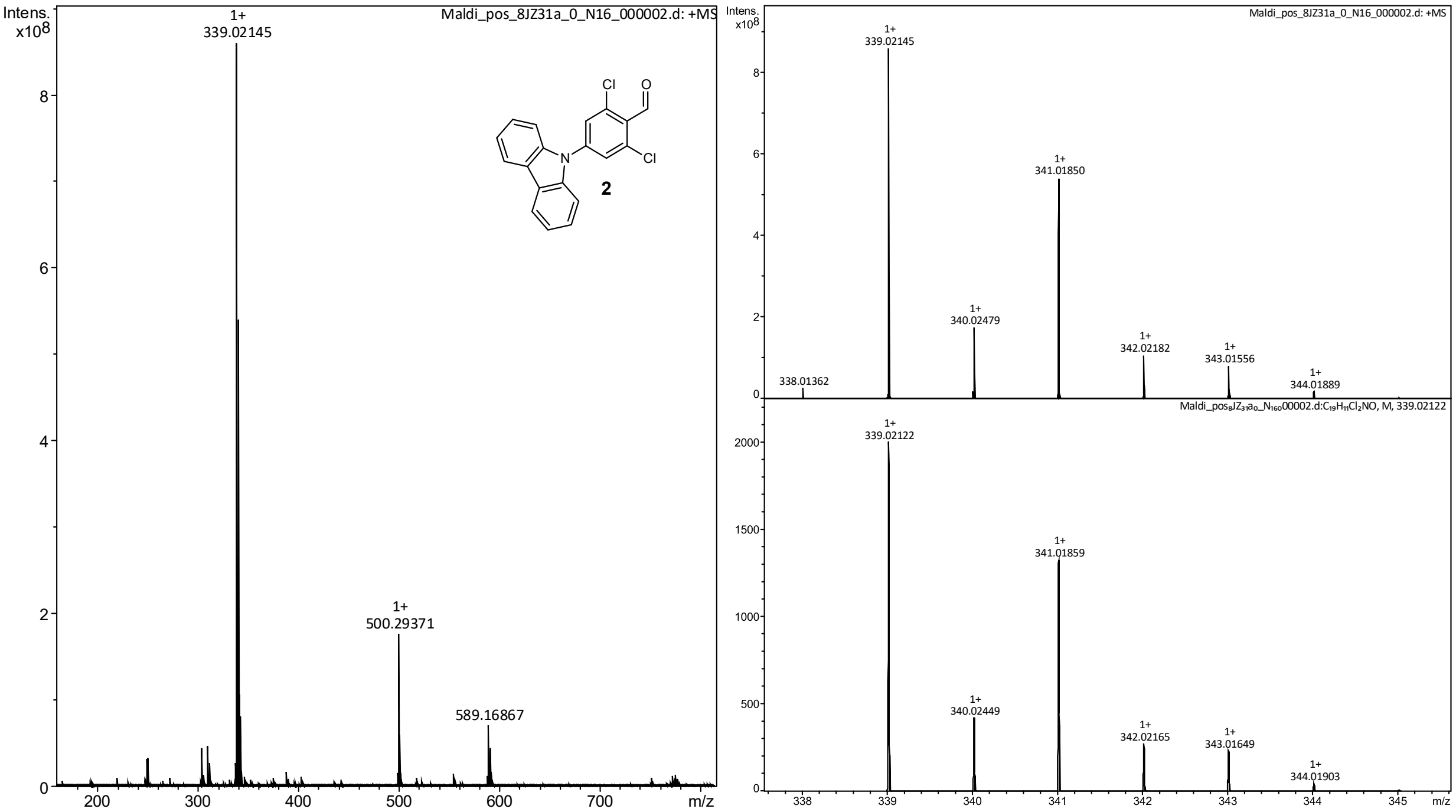

**Fig. S49.** Mass spectrum (MALDI-FTICR) and isotope pattern of **2**. Upper right: experimental spectrum, lower right: calculated spectrum.

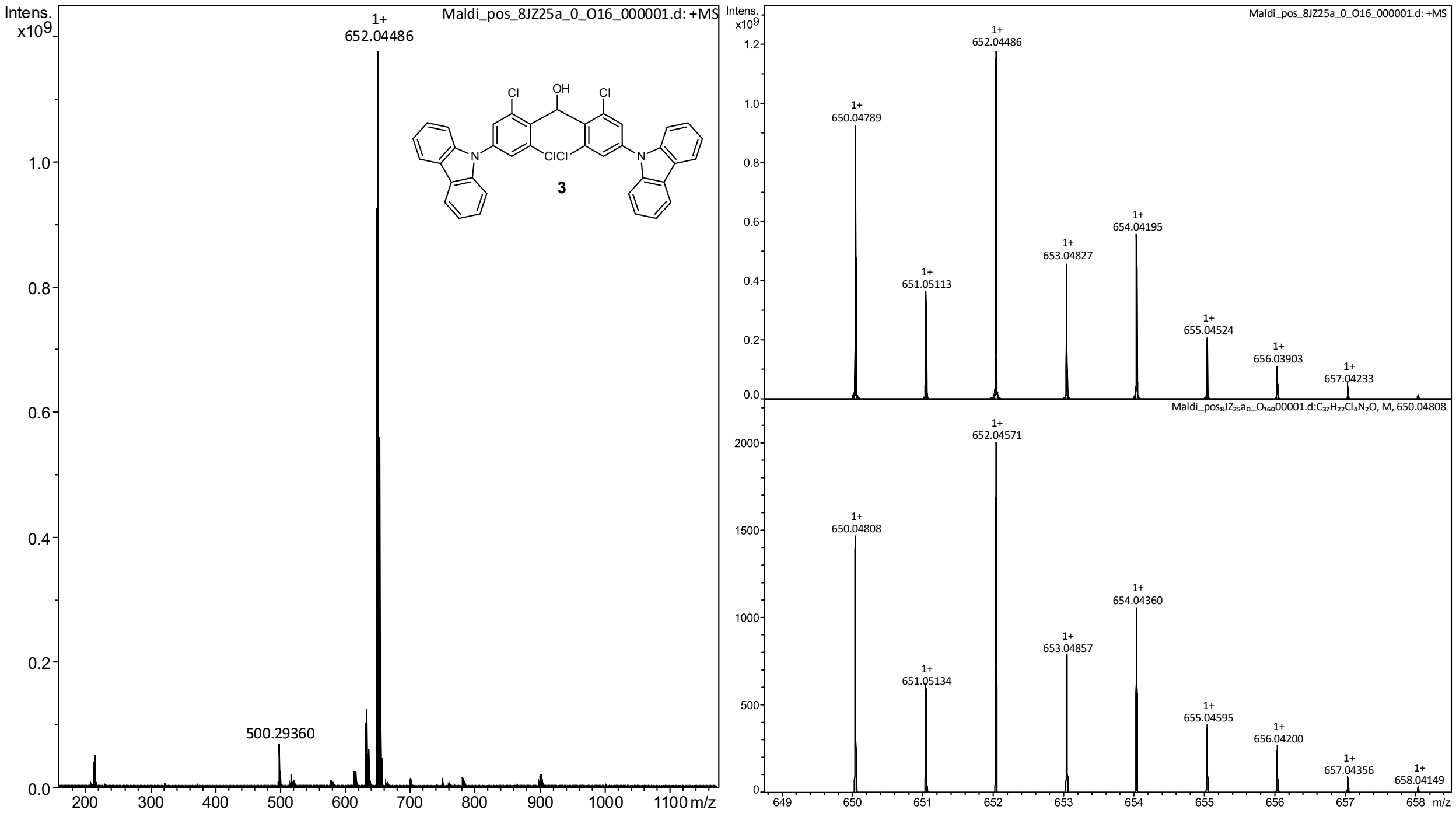

**Fig. S50.** Mass spectrum (MALDI-FTICR) and isotope pattern of **3**. Upper right: experimental spectrum, lower right: calculated spectrum.

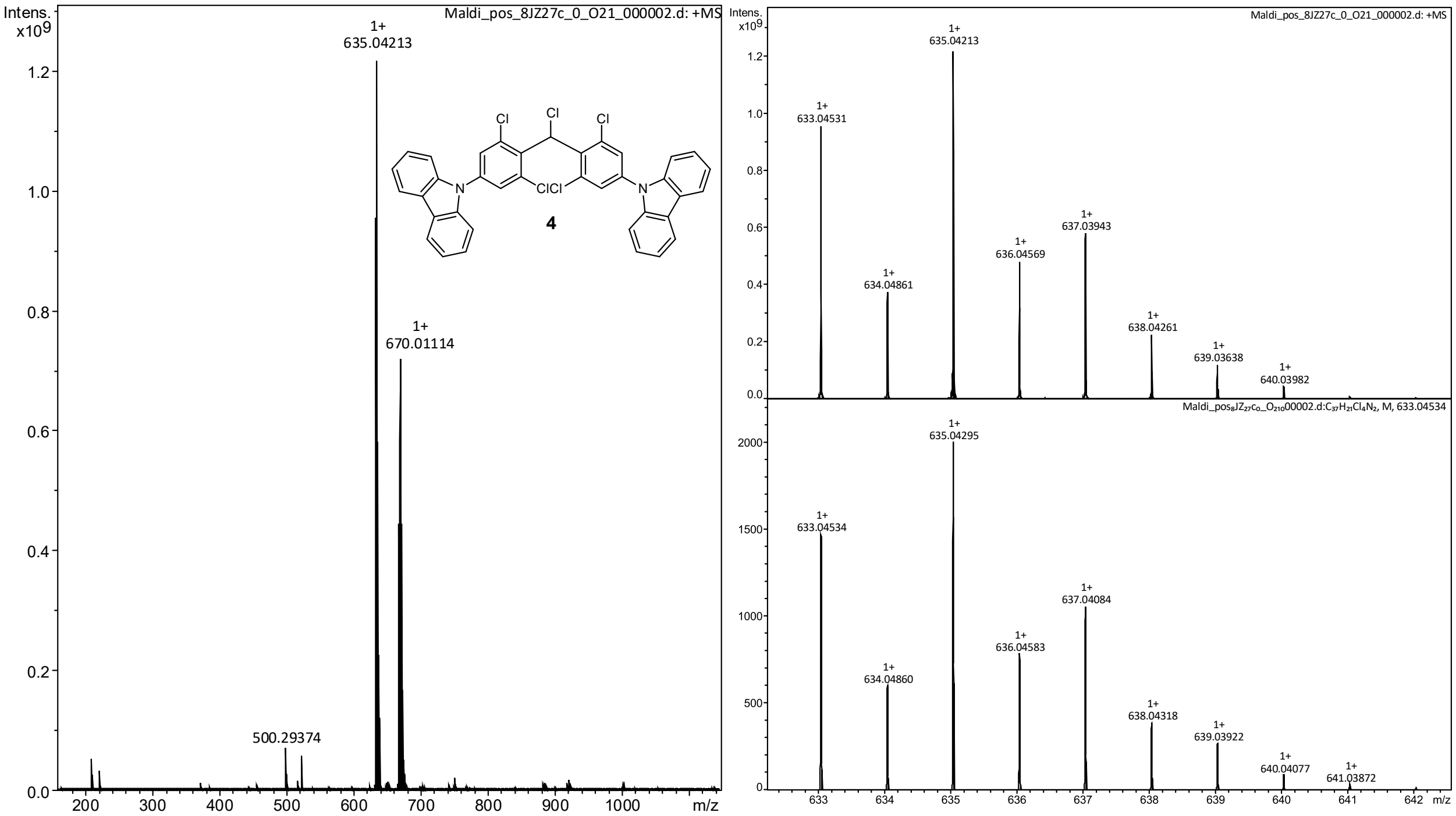

**Fig. S51.** Mass spectrum (MALDI-FTICR) and isotope pattern of **4**. Upper right: experimental spectrum, lower right: calculated spectrum.

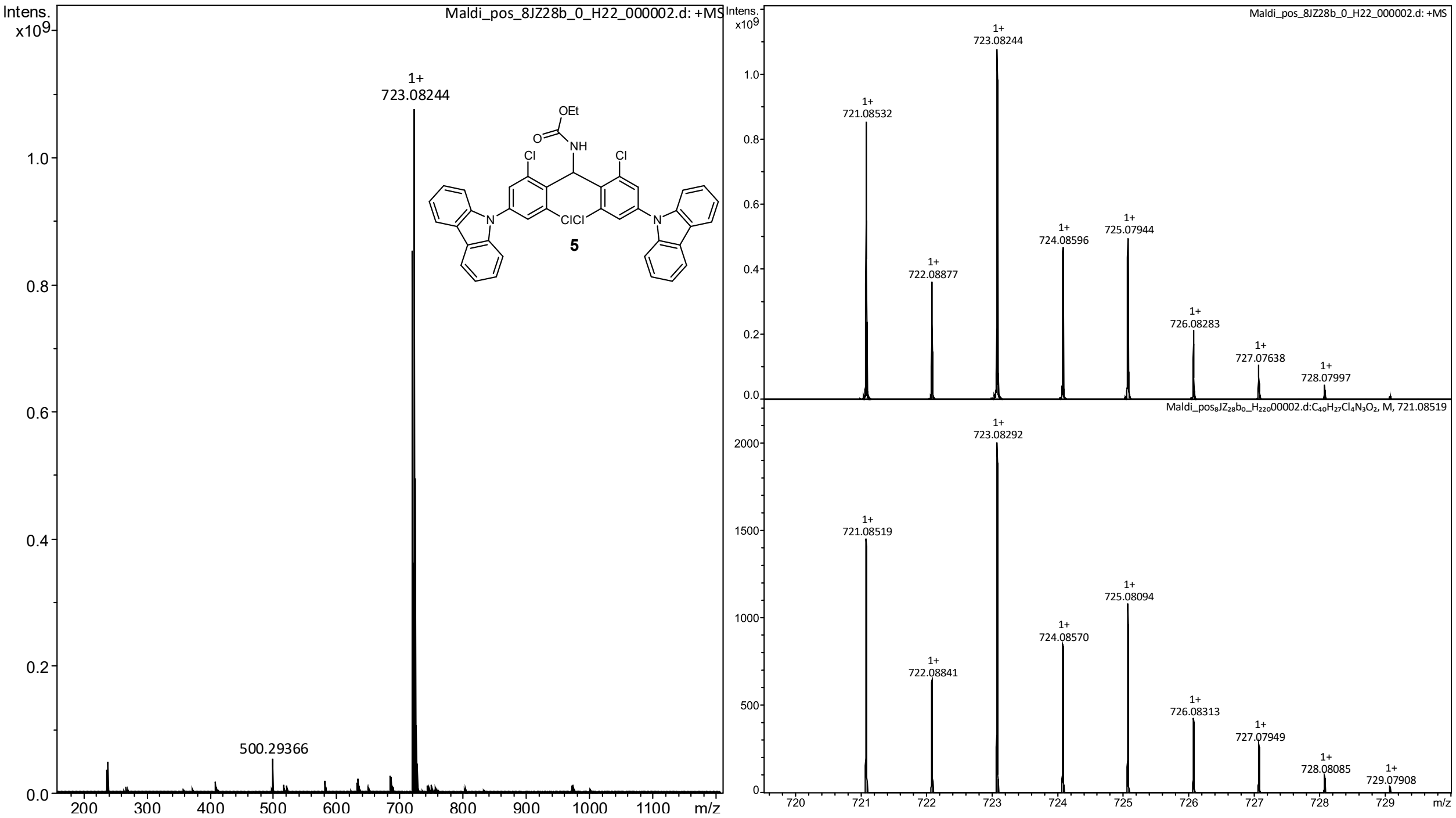

**Fig. S52.** Mass spectrum (MALDI-FTICR) and isotope pattern of **5**. Upper right: experimental spectrum, lower right: calculated spectrum.

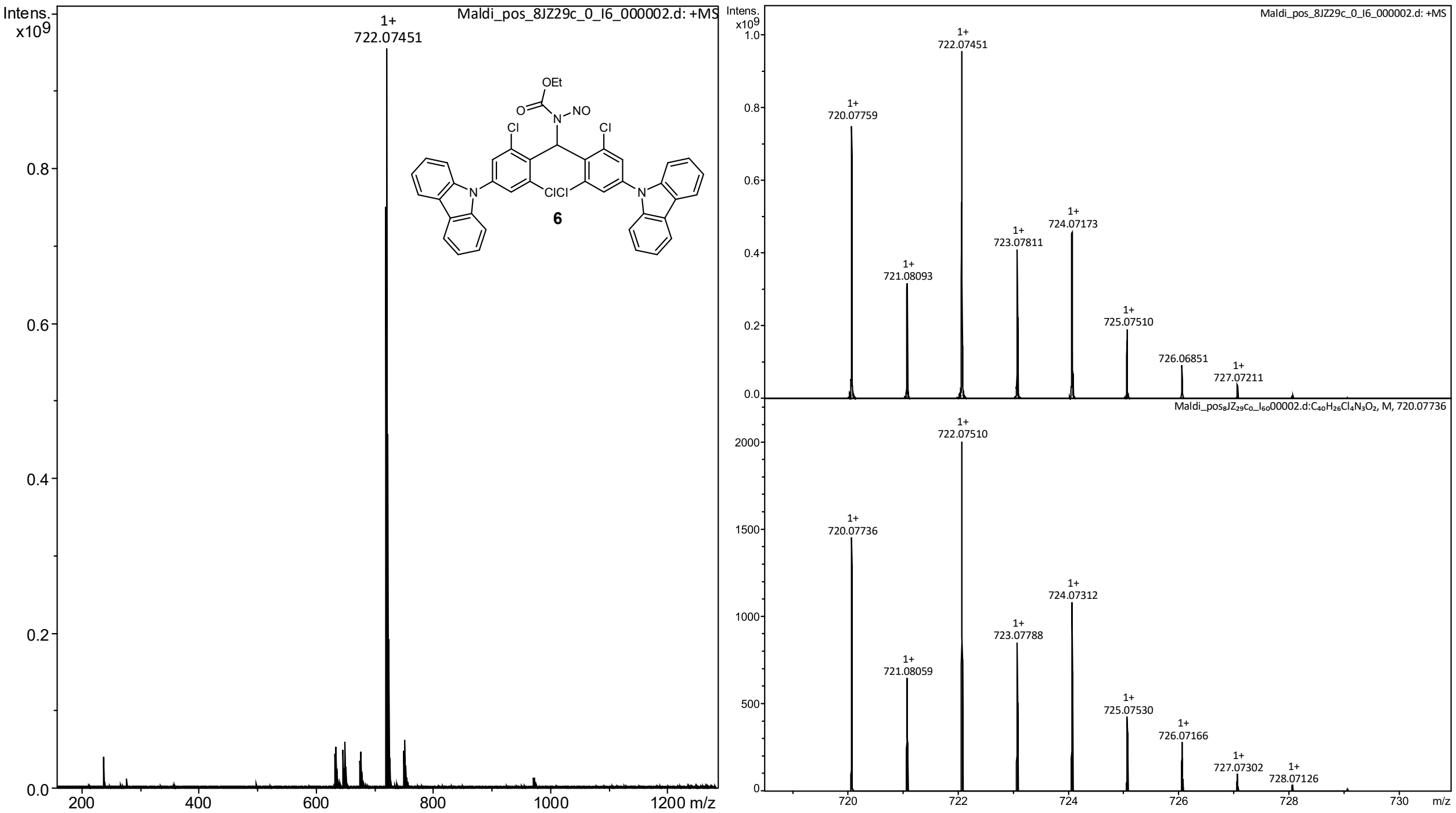

**Fig. S53.** Mass spectrum (MALDI-FTICR) and isotope pattern of **6**. Upper right: experimental spectrum, lower right: calculated spectrum.

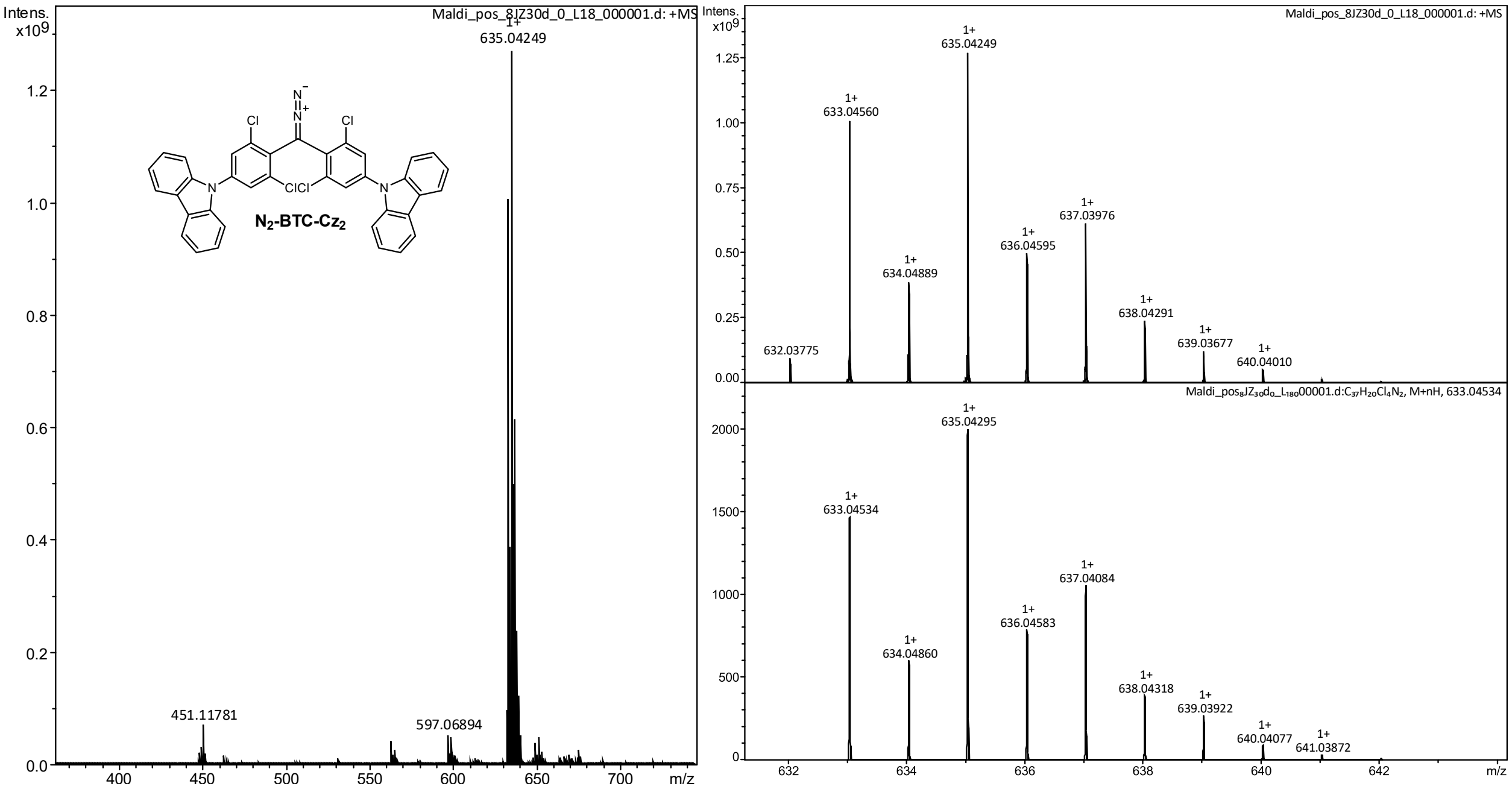

**Fig. S54.** Mass spectrum (MALDI-FTICR) and isotope pattern of $N_2$-BTC-$Cz_2$. Upper right: experimental spectrum, lower right: calculated spectrum.

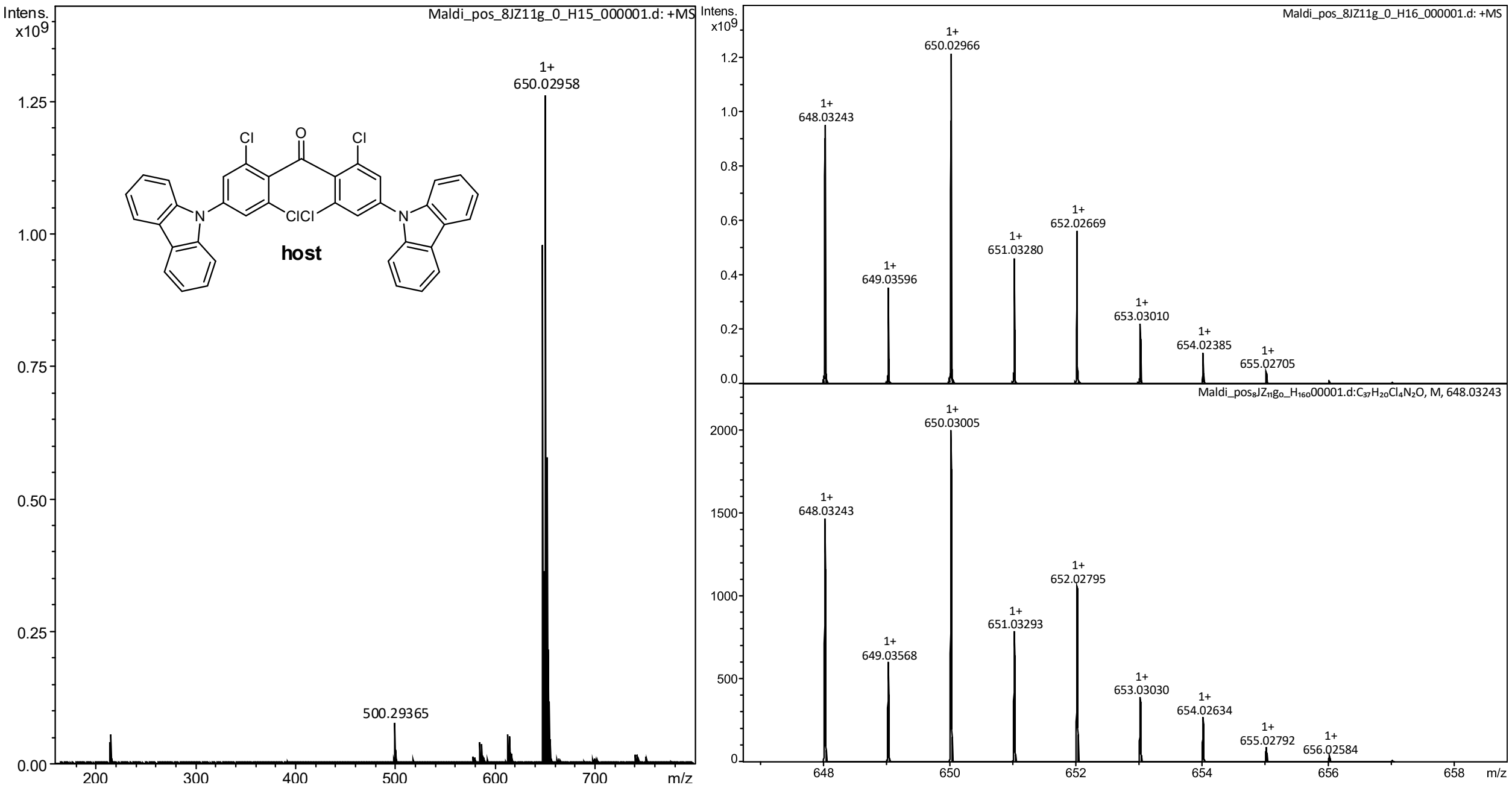

**Fig. S55.** Mass spectrum (MALDI-FTICR) and isotope pattern of the ketone host. Upper right: experimental spectrum, lower right: calculated spectrum.